%% file: manuscript.tex
\documentclass[journal=jctcce,manuscript=article]{achemso}
\setkeys{acs}{articletitle = true}

\usepackage[utf8]{inputenc}
\usepackage[version=3]{mhchem}
\usepackage{amsfonts,amsmath,amssymb}
\usepackage{bm}
\usepackage{mathptmx}
\usepackage{siunitx}
\usepackage[dvipsnames]{xcolor}
\usepackage{graphicx}
\usepackage{dcolumn}
\usepackage{multirow}
\usepackage{adjustbox}
\usepackage{wrapfig}
\usepackage{float}
\usepackage{fancyvrb}
\usepackage{subcaption}
\usepackage{tocloft}

\usepackage[hidelinks]{hyperref} 

\makeatletter
\@ifundefined{c@tocdepth}{\newcounter{tocdepth}}{}
\makeatother

\title{Short-range multipolar resolution of London dispersion without empirical damping}

\author{Jiwon Huh}
\email{jihuh@ucsd.edu}
\affiliation{Department of Chemistry, University of California San Diego, \\
La Jolla, California 92093, United States}

\usepackage[sectionbib]{bibunits}
\defaultbibliographystyle{achemso}
\mciteErrorOnUnknownfalse

\makeatletter
\@ifundefined{c@tocdepth}{\newcounter{tocdepth}}{}
\makeatother
\begin{document}
\addtocontents{toc}{\protect\setcounter{tocdepth}{-1}}
\begin{bibunit}

\begin{abstract}
\noindent
Standard pairwise London dispersion models rely on asymptotic multipole expansions that diverge at short range, requiring empirical damping functions with fitted parameters. Here, we introduce Koide--XDM, an analytic, parameter-free model of molecular London dispersion that combines atom-pair dispersion coefficients from the exchange-hole dipole moment (XDM) model with Koide's multipole-specific damping functions [\textit{J. Phys. B: At. Mol. Phys.} \textbf{1976}, \textit{9}, 3173]. By interpreting XDM coefficients as measures of atomic multipole fluctuations and applying Koide's treatment of the unexpanded Coulomb operator, Koide--XDM recovers the exact inverse power series at long range while remaining physically finite at short range without empirical fitting. 
We benchmark Koide--XDM against local energy decomposition (LED) dispersion energies from domain-based local pair natural orbital (DLPNO) coupled-cluster calculations across the S66 dataset, selected S66$\times$10 separation curves, and 31,012 formamide dimer configurations spanning different orientations and intramolecular distortions. 
Across dispersion-dominated and mixed S66 complexes as well as the formamide dimers, the damped $C_6 + C_8$ terms reproduce DLPNO-CCSD/LED dispersion energies (RMSE = 0.15~kcal~mol$^{-1}$ for formamide dimers), while including the damped $C_{10}$ term reproduces DLPNO-CCSD(T)/LED dispersion energies (RMSE = 0.21~kcal~mol$^{-1}$). 
Notably, despite its rapid asymptotic decay, the $C_{10}$ contribution remains substantial near equilibrium across both aromatic and aliphatic complexes. 
This empirical correspondence highlights the importance of higher-order multipoles near equilibrium and motivates multipole-resolved coupled-cluster studies to clarify how triple excitations affect individual dispersion terms.
Overall, Koide--XDM offers a physically grounded route to improving the description of London dispersion in machine-learned force fields, nonlocal density functionals, and dispersion-corrected DFT.
\end{abstract}

\section*{Introduction}
London dispersion is a central component of intermolecular interactions, arising from correlated fluctuations in the electron densities of molecular
fragments.
At long range, the dispersion energy\cite{stone2013theory} is described by an inverse-power expansion with terms $-C_\mathrm{n}/R^n$, where $R$ is the interfragment separation and $C_\mathrm{n}$ is the corresponding dispersion coefficient.
The best known of these terms is $-C_6/R^6$, arising from dipole–dipole fluctuations, yet higher-order multipole fluctuations also contribute: dipole–quadrupole fluctuations give rise to $-C_8/R^8$, while dipole–octupole and quadrupole–quadrupole fluctuations give rise to $-C_{10}/R^{10}$.

Conventionally, this long-range expansion is obtained using second-order perturbation theory, treating the interfragment Coulomb interaction as a perturbation\cite{dalgarno1966calculation,atkins2011molecular}. 
A key limitation of this derivation, however, is its reliance on the two-center multipole expansion of the interfragment Coulomb operator, which provides an asymptotic description at separations large compared to the spatial extent of the charge distributions (see Section~S2 of the Supporting Information).
At shorter separations, this inverse-power asymptotic expression becomes inadequate, and its individual attractive terms diverge to negative infinity as $R$ approaches zero.
To remedy this unphysical divergence, numerous dispersion damping functions, $f_\mathrm{n}(R)$, have been developed \cite{tang1984improved,wu2002empirical,ahlrichs1977intermolecular,mooij1999transferable,tkatchenko2009accurate} (Equation~\ref{eq:damped_dispersion}). 
These functions attenuate the individual inverse-power terms at short range while recovering the asymptotic expansion at long range.
\begin{equation} \label{eq:damped_dispersion}
    E_{\text{disp}}(R) = -f_6(R) \cdot \frac{C_6}{R^6} - f_8(R) \cdot \frac{C_8}{R^8} - f_{10}(R) \cdot \frac{C_{10}}{R^{10}} - \dots
\end{equation}
At short range, however, the magnitude of each damped term depends on how rapidly the damping function vanishes relative to the divergence of the inverse-power factor as $R$ approaches zero, making the resulting energy and its interpretation in terms of individual multipolar contributions sensitive to the chosen functional form and parameterization.
For example, the Tang–Toennies damping function\cite{tang1984improved}, widely used in classical and machine-learned force fields\cite{burnham2008vibrational,metz2020automatic,paesani2026potentials}, relies on a postulated functional form whose parameters can vary significantly depending on which inverse-power terms were included in the parameterization process\cite{tang2003van}.
A similar ambiguity arises for damping functions used in dispersion-corrected density functional theory (DFT), where damping parameters are optimized for each underlying exchange–correlation functional to reproduce reference interaction energies\cite{grimme2011effect,witte2017assessing}. 
Benchmark studies have shown that dispersion corrections can help reproduce total interaction energies accurately through error compensation with the underlying functional, obscuring deficiencies in the latter\cite{dasgupta2024balance}. 
For example, the DFT-D3 dispersion correction for a single complex was shown to range from $-8.8$ to $-18.7$ kcal/mol depending on the underlying functional, even when the predicted total interaction energies were similar\cite{bistoni2020finding}. 
This entanglement makes it difficult to determine whether accurate total interaction energies reflect the correct overall magnitude and multipolar decomposition of dispersion interactions.

An alternative derivation of dispersion interactions introduced by Koide five decades ago\cite{koide1976new} offers a physically grounded description at short range. 
Koide's formulation retains the second-order perturbative framework but starts from the Fourier transform of the full, unexpanded interatomic Coulomb operator rather than its two-center multipole expansion. 
A subsequent partial-wave expansion expresses the exchange-free second-order dispersion energy as a sum over pairs of multipole ranks and recovers the familiar asymptotic inverse-power series at large internuclear separation. 
For two hydrogen atoms, Koide applied a variational treatment to obtain separate analytic damping functions for the individual multipolar contributions, showing that their sum yields a convergent dispersion energy even in the coincident-center limit where the nuclei overlap (Sections~S2 and S3.1 of the Supporting Information). 
This formulation thus circumvents the breakdown of the asymptotic multipole expansion at short range without introducing an empirical switching form or fitted damping parameters.

Although Koide's analytic damping functions were derived for two hydrogen atoms, the short-range behavior predicted for the damped $C_6$ term has provided important physical insight for the treatment of dispersion in modern electronic-structure methods. 
In particular, the prediction that the damped $C_6$ contribution approaches a finite constant with a leading quadratic correction as $R\to0$ is reflected in the short-range form of the VV10 nonlocal correlation kernel.\cite{vydrov2010nonlocal} 
The finite limit also provided a physical rationale for the adoption of Becke--Johnson (BJ) damping over the original zero-damping scheme in DFT-D3\cite{grimme2011effect}. 
Both D3(BJ)-corrected functionals and $\omega$B97M--V, which incorporates VV10 correlation, have performed well across diverse benchmarks\cite{grimme2011effect,mardirossian2016omegab97m,mardirossian2017thirty,hait2018accurate,dahl2026element}.
However, Koide's analytic damping functions themselves were not established as generally applicable beyond the hydrogen dimer, and the corresponding predictions for higher-order multipolar contributions have remained largely unexplored in many-electron molecular systems.

In the present work, we extend the use of Koide's analytic damping functions to many-electron molecular systems by combining them with first-principles atom-pair dispersion coefficients from the exchange-hole dipole moment (XDM) model\cite{becke2005exchange,becke2005density,becke2006exchange,becke2007exchange}. 
We give a physical rationale for this extension and examine how multipolar symmetry governs the behavior of the damped dispersion terms in the coincident-center limit. 
We then test the resulting Koide--XDM model against dispersion energies from coupled-cluster local energy decomposition (LED)\cite{schneider2016decomposition} for the S66 dimers, selected S66$\times$10 separation scans, and 31,012 formamide dimer configurations. 
By including successive terms through $C_{10}$, we assess how the importance of higher multipolar contributions varies with intermolecular separation and relative orientation.

\section*{Methods}
\label{sec:theory_and_methods}

\subsection*{XDM coefficients}
We calculated one set of XDM dispersion coefficients for each S66 complex and one set for the formamide dimer. For each S66 complex, we took the monomer geometries from the S66 database distributed with Psi4\cite{rezac2011s66,psi4_s66_database} and used the resulting coefficients for both the equilibrium complex and all separations examined in the corresponding S66$\times$10 scan. For the formamide dimer, we used two copies of an isolated monomer geometry optimized at the $\omega$B97M-V/aug-cc-pVTZ level with Q-Chem 5.4. We held the resulting coefficients fixed across all 31,012 formamide dimer configurations, including those with distorted monomer geometries.

We constructed each reference dimer from these monomer geometries using the default displacement procedure in MB-Fit\cite{bull2021mb}. We independently rotated each monomer to align the principal axis corresponding to its largest moment of inertia with the $x$-axis, then translated the monomers along this axis to a center-of-mass separation of 30~\AA{}, preserving their internal geometries. We chose this separation to minimize mutual polarization and other interaction-induced changes in the monomer electron densities. Because the 14 component molecules of S66 and formamide are all neutral, we expect the coefficients at this separation to approximate their long range asymptotic values of essentially isolated fragments and to be insensitive to the relative orientation of the monomers.

For each reference geometry, we calculated the XDM dispersion coefficients with Q-Chem 5.4\cite{epifanovsky2021software,kong2009efficient} at the $\omega$B97M-V\cite{mardirossian2016omegab97m}/aug-cc-pVTZ level using the default numerical integration grid.  We chose $\omega$B97M-V for its reliable interaction energies\cite{mardirossian2016omegab97m,mardirossian2017thirty,dahl2026element} and self-consistent electron densities\cite{hait2018accurate}. 
A representative Q-Chem input file is provided in Section~S4 of the Supporting Information. 

We extracted the interfragment atom-pair $C_6$, $C_8$, and $C_{10}$ coefficients using MB-Fit. For each order $n$, we averaged $C_n$ over atom pairs related by permutations of sites treated as interchangeable in the model. For example, for a given site on the other monomer, we assigned the three hydrogens of a methyl group the mean of their three $C_n$ values. This assignment makes the modeled dispersion energy invariant under permutations of those hydrogen labels.

\subsection*{Reference dispersion energies from local energy decomposition}

For the S66 data set, we used the local energy decomposition (LED)\cite{schneider2016decomposition} dispersion energies reported in Table~S10 of Ref.~\citenum{altun2021local}. These calculations used the aug-cc-pVTZ basis set and its corresponding auxiliary basis sets, and Foster--Boys orbital localization. 

For the selected S66$\times$10 separation scans, we obtained the geometries and reference interaction energies from Ref.~\citenum{smith2016revised}. We calculated the LED dispersion energies with ORCA~6.1\cite{neese2025software} at the DLPNO-CCSD(T1) level\cite{neesehansen2009efficient,neesewennmohs2009efficient,guo2018communication}. Following the benchmark study of Altun et al.\cite{altun2021local}, we used the aug-cc-pVTZ basis set and its corresponding auxiliary basis sets, with VeryTightSCF convergence criteria, TightPNO thresholds, and the RIJCOSX approximation\cite{neese2003improvement,neesecosx2009efficient,helmich2021improved}. Section~S4 of the Supporting Information provides a representative ORCA input file.

For the formamide dimers, we used LED results from calculations performed to generate a training set for a machine-learned force field. 
These calculations used DLPNO-CCSD(T0)-F12\cite{neesehansen2009efficient,neesewennmohs2009efficient,riplinger2013natural,riplinger2016sparse,pavovsevic2014geminal} with the cc-pVTZ-F12 orbital basis set, the cc-pVTZ/C correlation-fitting basis set, the def2/J Coulomb-fitting basis set, and the cc-pVTZ-F12-CABS complementary auxiliary basis set with VeryTightSCF convergence criteria, TightPNO thresholds, and the RIJCOSX approximation. The explicitly correlated F12 treatment was used as it accelerates convergence with respect to the orbital basis set. 
We retained 31,012 formamide dimer geometries for which both the electronic-structure calculation and the LED analysis completed successfully. 

The electronic-structure protocols differ slightly among the S66, S66$\times$10, and formamide dimer data sets. However, all three protocols use triple-zeta orbital basis sets, and we expect the resulting LED dispersion energies to be sufficiently accurate for the comparisons presented here. 

\nocite{lu2019london}
Throughout the following comparisons with Koide--XDM, we abbreviate DLPNO-CCSD/LED and DLPNO-CCSD(T)/LED as CCSD/LED and CCSD(T)/LED, respectively. Section~S1.3 of the Supporting Information gives a detailed account of the LED dispersion terms. 
At the CCSD level, the LED dispersion energy is the sum of the interfragment strong-pair (SP) and weak-pair (WP) dispersion contributions. To obtain the CCSD(T)/LED dispersion energy, we add an estimate of the dispersion component of the interfragment perturbative triples correction, following Refs.~\citenum{lu2019london,altun2021local}. 
This procedure assigns to dispersion the same fraction of the interfragment triples correction as LED assigns to dispersion in the interfragment pair correlation energy. Ref.~\citenum{lu2019london} evaluated this fraction using strong pairs alone. We include both strong and weak pairs in the scaling fraction, giving
\begin{equation}
\label{eq:triplesLED}
    E^{\mathrm{(T)}}_{\mathrm{disp}}
    =
    \frac{
        E^{\mathrm{inter-SP}}_{\mathrm{disp}}
        +
        E^{\mathrm{inter-WP}}_{\mathrm{disp}}
    }{
        E^{\mathrm{inter-SP}}
        +
        E^{\mathrm{inter-WP}}
    }
    E^{\mathrm{inter-(T)}}.
\end{equation}

We use the CCSD/LED dispersion energy on the horizontal axis of the parity plots in Fig.~\ref{figure3} to provide a well-defined reference independent of the triples estimate in Eq.~\eqref{eq:triplesLED}.

\subsection*{Analytical expressions for Koide damping functions}
Closed-form expressions for Koide's damping functions for selected multipole pairs $(l,L)$ were derived by symbolically evaluating the integrals in Eq.~(33) of Ref.~\citenum{koide1976new} using Mathematica 14.2\cite{Mathematica14.2}. 
The expressions up to order $\mathrm{n}=14$ are provided in Section~S3.2 of the Supporting Information.

\subsection*{Koide--XDM model calculations}
The analytical expressions for Koide's damping functions were implemented in a modified version of MB-Fit\cite{bull2021mb}. 
The resulting implementation was used to calculate Koide--XDM dispersion energies from the previously determined XDM dispersion coefficients.

\section*{Results}

\subsection*{Applying Koide's damping functions to molecules.}

The starting point for our molecular extension is Koide's expression for the dispersion energy of two hydrogen atoms.\cite{koide1976new} 
Use of the partial-wave expansion yields a multipole-resolved decomposition of dispersion, despite not employing the two-center multipole expansion of the interfragment Coulomb operator. 
Each contribution $\Delta E(l,L)$ is labeled by the multipole ranks $l$ and $L$ on the two atoms. For example, $(l,L)=(1,3)$ denotes a dipole--octupole contribution. 

Koide shows that at long range, each contribution with a nonzero asymptotic coefficient reduces to the conventional inverse-power term. 
A key feature of Koide's formulation is the separability of these terms. That is, each such term can be factored into an asymptotic inverse-power part $-C_\mathrm{n}/R^n$ where $n=2(l+L+1)$, and a multipole-pair specific damping function which we will call $f_\mathrm{n(l,L)}^{\mathrm K}(R)$. The superscript K denotes Koide, and we will omit the multipole-pair indices $(l,L)$ when the context is clear. 
Koide establishes that the asymptotic coefficient of each multipole-pair contribution is given by the generalized Casimir--Polder formula, thus factoring out the corresponding inverse-power term from $\Delta E(l,L)$ defines a damping function that approaches unity at large separation. 
The resulting damping functions have closed-form expressions involving exponentials and finite-order polynomials. 
A summary of Koide's derivation, the relation of the original paper's notations to the notation used here, and analytical expressions of $f_\mathrm{n(l,L)}^{\mathrm K}(R)$ through $\mathrm{n}=14$ are provided in Sections~S3.1--S3.2 of the Supporting Information. 
This separation between the asymptotic dispersion coefficients and short-range damping provides the basis for extending Koide's formulation to molecular systems.

For larger molecules with diverse geometries, a whole-molecule multipole description becomes increasingly cumbersome.
We therefore adopt an atoms-in-molecules approach, representing intermolecular dispersion as a sum over atom pairs across the two molecules and treating each atomic response as isotropic, consistent with the spherical or orientationally averaged description in Koide's formulation (Section~S3.4 of the Supporting Information).
Extending the hydrogenic result to this setting while preserving the separation between damping functions and dispersion coefficients requires addressing two main issues.

First, atoms-in-molecules can differ in radial extent from an isolated hydrogen atom, raising the question of whether the hydrogen-derived damping functions remain transferable. Our analysis of Koide's variational approximation\cite{karplus1963variation} provides a qualitative rationale retaining the hydrogen-derived damping
functions without modification in atoms-in-molecules applications (Section~S3.3 of the Supporting Information). We test their
transferability by comparing the resulting molecular dispersion
energies with LED reference values. 

Second, unlike an isolated hydrogen atom, atoms-in-molecules are part of many-electron systems, where exchange and correlation effects affect the multipolar response underlying the dispersion coefficients. 
To address this issue, we replace the asymptotic dispersion coefficients in Koide's formulation with those obtained from the exchange-hole dipole moment (XDM) model of Becke and Johnson\cite{becke2005exchange,becke2005density,becke2006exchange,becke2007exchange}. 

\begin{figure}[t!]
\centering
\includegraphics[width=0.6\textwidth]{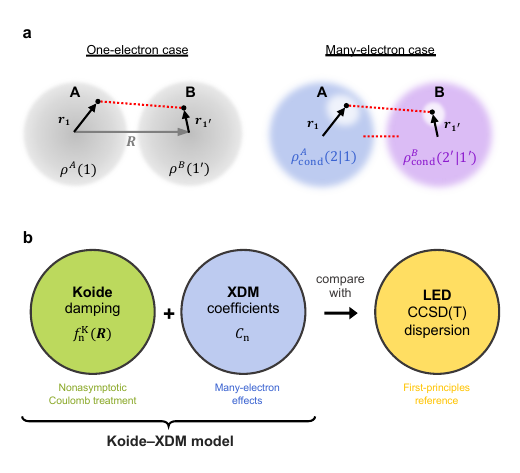}
\caption{
a) Schematic representation of London dispersion in real space for one-electron (left) and many-electron (right) fragments.
Gray clouds represent the one-electron densities of fragments A and B, while colored clouds represent the conditional densities of the remaining electrons, $\rho_{\mathrm{cond}}^A(2\mid1)$ and $\rho_{\mathrm{cond}}^B(2'\mid1')$, given reference electrons at $\mathbf{r}_1$ and $\mathbf{r}_{1'}$, respectively.
Red dotted lines indicate representative interfragment electron--electron Coulomb interactions.
b) Construction and assessment of the Koide--XDM model.
Koide damping functions account for finite-separation effects beyond the asymptotic multipole expansion, while XDM provides dispersion coefficients incorporating many-electron effects.
The combined model is assessed against first-principles CCSD(T)/LED dispersion energies.}
\label{figure1}
\end{figure}

In a many-electron system, the conditional density of the remaining electrons around a reference electron differs from the one-electron density by the exchange--correlation hole.
Its exchange component arises from the antisymmetry of the many-electron wavefunction, while its correlation component describes the additional redistribution of electron density due to Coulomb correlation.\cite{mcweeny1967nature}
XDM exploits this real-space picture by using the reference electron and its associated Fermi exchange hole to model fluctuating multipole moments.
The displacement between the electron and the centroid of its exchange hole defines a position-dependent dipole moment (Fig.~\ref{figure1}\textbf{a}).

To apply this picture to molecules, XDM uses Hirshfeld partitioning to obtain atom-in-molecule mean-square multipole moments and effective atomic volumes.\cite{hirshfeld1977bonded,johnson2017exchange} 
The effective volumes are used to scale free-atom dipole polarizabilities to their atom-in-molecule values. 
XDM combines these polarizabilities with the mean-square dipole, quadrupole, and octupole moments through expressions derived using the closure approximation in second-order perturbation theory. 
The resulting atom-pair $C_6$, $C_8$, and $C_{10}$ coefficients can be summed over atom pairs to give molecular dispersion coefficients that agree well with reference values.\cite{johnson2017exchange,becke2007exchange}
We hold the atom-pair coefficients fixed for each molecular pair, so the distance dependence of each atom-pair contribution is determined by its inverse-power term and the corresponding Koide damping function. 
The Koide--XDM model thus preserves the separation between the asymptotic coefficient and the radial damping function for each multipole pair without introducing system-specific damping parameters (Fig.~\ref{figure1}\textbf{b}). 

We find the real-space picture of intermolecular dispersion provided by the XDM coefficients and Hirshfeld partitioning particularly illuminating in understanding the physical nature of dispersion interactions. 
In this picture, the XDM mean-square multipole moments characterize electronic fluctuations associated with individual atoms within each isolated monomer. 
Coulomb coupling between fluctuations on different monomers gives rise to intermolecular dispersion, and the XDM coefficients quantify the corresponding long-range contributions for each atom pair. 
Because Koide's damping functions are derived from the full interfragment Coulomb operator, they provide a physically motivated description of how these contributions depart from their inverse-power form at short range.
We next examine how this damping affects the individual multipolar contributions before comparing the Koide--XDM model with the LED dispersion energies.

\subsection*{Short-range behavior of Koide-damped dispersion.}

\begin{figure}[tbh]
\centering
\includegraphics[width=0.6\textwidth]{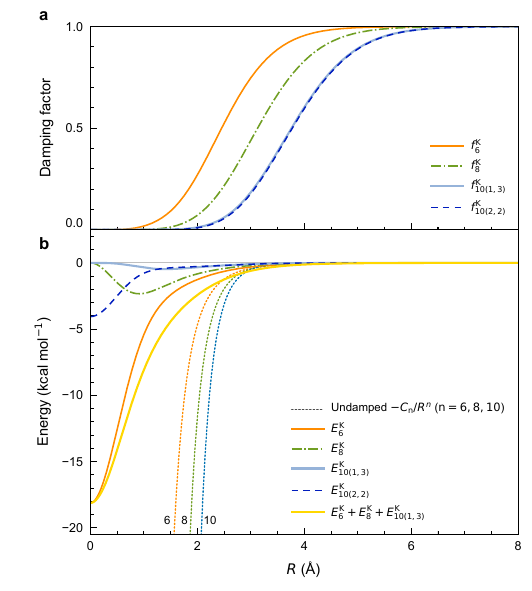}
\caption{
a) Koide damping functions for different multipolar dispersion contributions. The two $n=10$ functions correspond to dipole--octupole $(1,3)$ and quadrupole--quadrupole $(2,2)$ couplings. 
b) Comparison of undamped inverse-power dispersion energies (dotted lines, labeled by their order $n$) with their Koide-damped counterparts (solid and dashed lines), defined as $E_\mathrm{n}^{\mathrm{K}}(R)=-f_\mathrm{n}^{\mathrm{K}}(R) \cdot (C_\mathrm{n}/R^{n})$. 
For the two $n=10$ curves, the same total $C_{10}$ coefficient is used to illustrate the effect of the different damping functions. 
The yellow curve represents the sum $E_6^{\mathrm K}+E_8^{\mathrm K}+E_{10(1,3)}^{\mathrm K}$. 
The curves were calculated using representative dispersion coefficients for a pair of alkane carbon atoms ($C_6=300$~kcal~mol$^{-1}$~\AA$^6$, $C_8=3{,}000$~kcal~mol$^{-1}$~\AA$^8$, and $C_{10}=30{,}000$~kcal~mol$^{-1}$~\AA$^{10}$).
}
\label{figure2}
\end{figure}

Figure~\ref{figure2} shows how Koide damping modifies the individual multipolar contributions as the interatomic separation decreases. 
Panel~\textbf{a} shows the damping functions, and panel~\textbf{b} shows their effect on the corresponding dispersion energies. 
The $R^{-6}$ and $R^{-8}$ terms each have a single damping function, associated with dipole--dipole $(1,1)$ and dipole--quadrupole $(1,2)$ coupling, respectively. At order $R^{-10}$, the dipole--octupole $(1,3)$ and quadrupole--quadrupole $(2,2)$ contributions share the same asymptotic distance dependence but have distinct damping functions.

Figure~\ref{figure2}\textbf{a} shows that all damping functions $f_\mathrm{n}^{\mathrm K}(R)$ vanish as $R\rightarrow0$ and recover the asymptotic limit $f_\mathrm{n}^{\mathrm K}(R)\rightarrow1$ as $R\rightarrow\infty$.
Higher-order damping functions begin to attenuate the corresponding dispersion contributions at larger separations, while the two $\mathrm{n}=10$ damping functions are nearly indistinguishable. 

Notably, despite the close similarity of the two $n=10$ damping functions (Fig.~\ref{figure2}\textbf{a}), their corresponding damped energies exhibit qualitatively different behavior at small separations (Fig.~\ref{figure2}\textbf{b}). 
Whether damped dispersion should vanish or approach a finite constant as $R\rightarrow0$ --- the so-called ``zero-damping'' and ``constant-damping'' limits --- has been a recurring issue in the construction of dispersion models, which commonly impose the same limiting behavior on all included inverse-power terms\cite{johnson2017exchange,grimme2011effect}. 
Koide's result instead shows that the limiting behavior depends on the multipolar origin of each contribution. 

Specifically, in Koide's formulation for spherical fragments, the damped energies for equal-rank multipole couplings ($l=L$), such as dipole--dipole and quadrupole--quadrupole, approach finite negative values as $R\rightarrow0$, whereas those for unequal-rank couplings ($l\neq L$), such as dipole--quadrupole and dipole--octupole, vanish. 
At coincident centers, the rotational symmetry of the Coulomb kernel and the orthogonality of spherical harmonics allow nonzero Coulomb coupling only between matching multipole ranks. 
Unequal-rank couplings therefore vanish upon angular integration, whereas equal-rank couplings survive and yield finite attractive dispersion contributions. Section~S3.4 of the Supporting Information provides a detailed explanation of
these angular selection rules. 

Koide's result thus provides a physical basis for both finite and vanishing short-range energy limits, depending on the multipole ranks involved. Although such extreme overlap is strongly suppressed by exchange repulsion in real molecular systems, the coincident-center limit reveals how multipolar symmetry governs dispersion within this exchange-free second-order formulation. 

For each atom pair, the XDM expression for $C_{10}$ contains two dipole--octupole terms $C_{10(1,3)}$, one for each assignment of the dipole and octupole to the two atoms, and a quadrupole--quadrupole term $C_{10(2,2)}$.\cite{becke2007exchange,johnson2017exchange} 
A proper multipole-resolved treatment would apply $f_{10(1,3)}^{\mathrm K}(R)$ to the sum of the dipole--octupole terms and $f_{10(2,2)}^{\mathrm K}(R)$ to the quadrupole--quadrupole term. However, the Q-Chem output used in this work reports only the total $C_{10}$ coefficient for each atom pair. We therefore apply a single damping function to this coefficient in the following benchmarks. 
Figure~\ref{figure2}\textbf{b} isolates the effect of the damping function by applying each function in turn to the same representative $C_{10}$ coefficient. The resulting energies approach different limits as $R\to0$ but remain nearly indistinguishable down to $R\approx1$~\AA{}, well within the repulsive regime for the atom pair shown. We therefore use $f_{10(1,3)}^{\mathrm K}(R)$ for the total $C_{10}$ contribution in all subsequent molecular calculations.

\subsection*{Benchmarking Koide–XDM against coupled-cluster dispersion estimates.}

To assess the Koide--XDM model, we compare its predictions with interfragment dispersion energies obtained from local energy decomposition (LED) of domain-based local pair natural orbital coupled-cluster calculations with single, double, and perturbative triple excitations [DLPNO-CCSD(T)]\cite{schneider2016decomposition}.
LED uses localized orbitals to assign part of the coupled-cluster correlation energy to interfragment dispersion, allowing us to assess the model against a dispersion-specific reference rather than total interaction energies, in which compensation among different physical contributions can obscure the comparison. 
We denote the LED interfragment dispersion energy at the CCSD level as CCSD/LED, and its sum with the estimated dispersion contribution from the perturbative triples correction as CCSD(T)/LED as mentioned in the Methods. 
Because Koide--XDM is based on exchange-free second-order perturbation theory whereas LED defines dispersion from localized coupled-cluster excitations, the two definitions are not formally equivalent; Section~S1 of the Supporting Information compares these definitions, traces their conceptual connection through second-order M{\o}ller--Plesset perturbation theory (MP2), and outlines how these differences affect the interpretation of our results.

\begin{figure}[t!]
\centering
\includegraphics[width=1\linewidth]{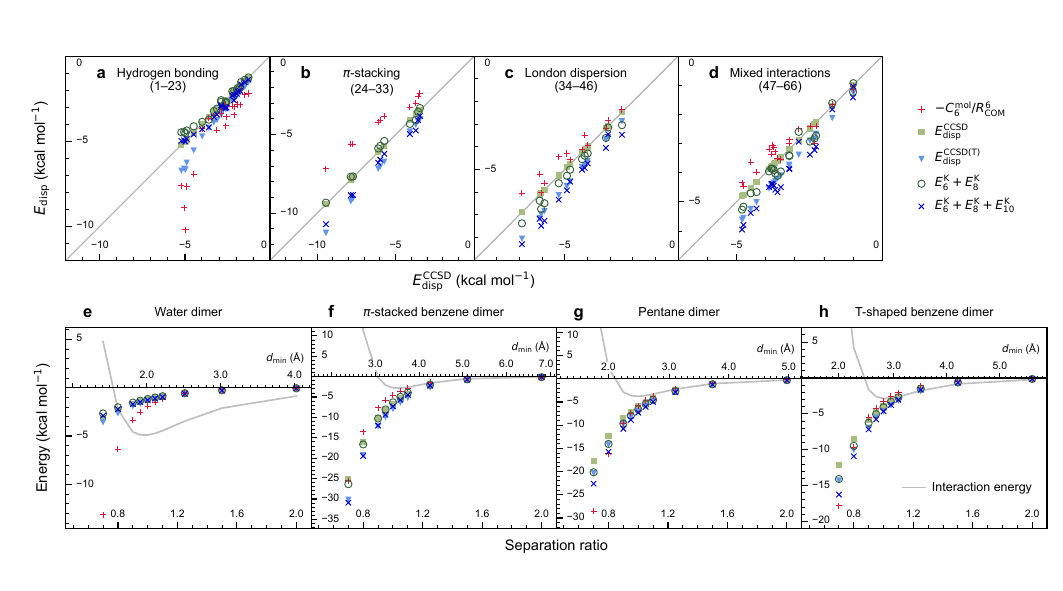}
\caption{
a--d) Comparison of Koide--XDM dispersion energies with CCSD/LED and CCSD(T)/LED reference values for the S66 data set, grouped by interaction type:
a) hydrogen bonding (complexes 1--23);
b) $\pi$-stacking (24--33);
c) London dispersion (34--46);
d) mixed interactions (47--66).
All energies are plotted against the CCSD/LED dispersion energy, with the diagonal line indicating equality.
e--h) Distance dependence of dispersion energies for four representative complexes from the S66$\times$10 data set, one from each S66 interaction category:
e) water dimer;
f) parallel-displaced ($\pi$-stacked) benzene dimer;
g) pentane dimer;
h) T-shaped benzene dimer.
The lower horizontal axis gives the intermolecular separation ratio relative to the corresponding S66 equilibrium geometry, while the secondary horizontal axis indicates the minimum intermonomer distance, $d_\mathrm{min}$, in \AA{}.
In all panels, light green squares and light blue triangles represent CCSD/LED and CCSD(T)/LED dispersion energies, respectively; green open circles and blue crosses represent the Koide--XDM sums $E_6^{\mathrm K}+E_8^{\mathrm K}$ and $E_6^{\mathrm K}+E_8^{\mathrm K}+E_{10}^{\mathrm K}$, respectively; and red plus signs indicate the undamped molecular dipole--dipole approximation, $-C_6^{\mathrm{mol}}/R_{\mathrm{COM}}^6$.
Gray curves in panels e--h show the total interaction energies from Ref.~\citenum{smith2016revised}.
The vertical ranges in panels e--h are restricted to emphasize the dispersion energies, truncating the interaction-energy curves at short separations.
}
\label{figure3}
\end{figure}

We first consider the S66 data set\cite{rezac2011s66}, which encompasses hydrogen-bonded, dispersion-dominated, and mixed noncovalent complexes at their equilibrium geometries.
We denote the damped $C_\mathrm{n}$ contribution of the Koide--XDM energy by $E_\mathrm{n}^{\mathrm{K}}$. For the dispersion-dominated and mixed categories (Fig.~\ref{figure3}\textbf{b--d}), $E_6^{\mathrm{K}}+E_8^{\mathrm{K}}$ closely follows the CCSD/LED dispersion energies, while adding $E_{10}^{\mathrm{K}}$ yields close agreement with CCSD(T)/LED.
For hydrogen-bonded complexes, the agreement at the CCSD/LED level generally persists, but including $E_{10}^{\mathrm{K}}$ leads to appreciable deviations from CCSD(T)/LED for some dimers (Fig.~\ref{figure3}\textbf{a}).

To examine how agreement with LED varies with intermolecular separation, we use the S66$\times$10 benchmark\cite{smith2016revised}, which samples each dimer at ten separations scaled from its S66 equilibrium separation. 
Figure~\ref{figure3}\textbf{e--h} shows representative scans for four complexes, one selected from each interaction category of the S66 data set: the water, parallel-displaced benzene, pentane, and T-shaped benzene dimers. The total interaction energies are also shown for comparison, with their vertical ranges truncated to emphasize the dispersion contributions.

Across all four scans, Koide--XDM closely follows the separation dependence of the corresponding LED dispersion energies.
Agreement is particularly close for the parallel-displaced benzene dimer even at the shortest separation, where the total interaction energy reaches approximately $+48$~kcal~mol$^{-1}$, well beyond the plotted range (Fig.~\ref{figure3}\textbf{f}).
Under compression, the other three dimers show somewhat larger deviations from the corresponding LED dispersion energies, but the absolute deviations remain below 3~kcal~mol$^{-1}$ even in the largest case.
The contrast between the parallel-displaced and T-shaped benzene dimers suggests that agreement with LED depends on the geometry of the intermolecular contact.
The deviations may also partly reflect the use of dispersion coefficients calculated for isolated monomers, which do not capture changes in electronic structure as the molecules approach.
Additional scans containing functional groups relevant to biomolecular interactions show good agreement with LED at all sampled separations, especially for $\pi$-stacked complexes (Fig.~S3 of the Supporting Information).

For comparison, we also show the undamped molecular dipole--dipole term, $-C_6^{\mathrm{mol}}/R_{\mathrm{COM}}^6$, where $C_6^{\mathrm{mol}}$ is the sum of the intermolecular atom-pair $C_6$ coefficients and $R_{\mathrm{COM}}$ is the center-of-mass separation.
The undamped term gives overly attractive dispersion energies at short separations, particularly for hydrogen-bonded complexes (Fig.~\ref{figure3}\textbf{a}) which can have short intermolecular contacts at equilibrium. At a separation ratio of 1.0, the closest intermolecular contact in the water dimer is an H$\cdots$O contact of about 2.0~\AA{}, compared with approximately 2.5~\AA{} or more for the other three dimers in Fig.~\ref{figure3}\textbf{f--h}.
Upon compression of the water dimer, the undamped term increasingly overestimates the magnitude of the dispersion energy (Fig.~\ref{figure3}\textbf{e}).

\subsection*{Testing Koide--XDM across formamide dimer configurations.}

To test Koide--XDM beyond equilibrium geometries and separation scans, we examine 31,012 configurations of the formamide dimer.
Formamide is a polar molecule whose amide group can both donate and accept hydrogen bonds. 
The configurations, generated during the construction of a training set for a machine-learned force field, span a broad range of intermolecular separations, relative orientations, and intramolecular distortions.

\begin{figure}[t!]
\centering
\includegraphics[width=1\linewidth]{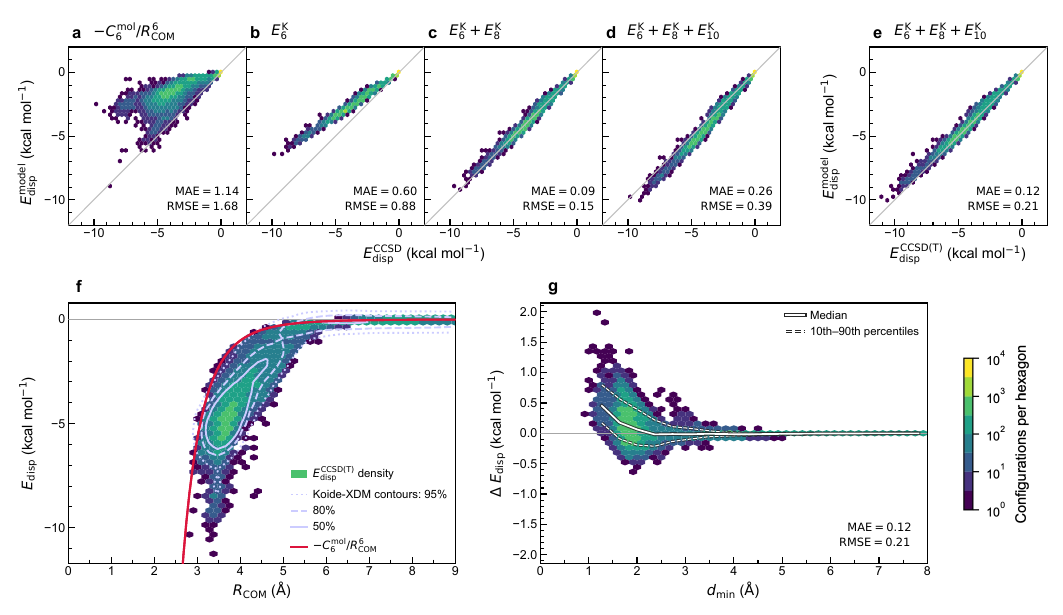}
\caption{
Comparison of Koide--XDM predictions with CCSD/LED and CCSD(T)/LED dispersion energies for 31,012 formamide dimer configurations.
a--d) Correlation with CCSD/LED dispersion energies for
a) the undamped molecular dipole--dipole approximation, 
$-C_6^{\mathrm{mol}}/R_{\mathrm{COM}}^6$;
b) $E_6^{\mathrm K}$;
c) $E_6^{\mathrm K}+E_8^{\mathrm K}$;
d) $E_6^{\mathrm K}+E_8^{\mathrm K}+E_{10}^{\mathrm K}$.
e) Correlation of $E_6^{\mathrm K}+E_8^{\mathrm K}+E_{10}^{\mathrm K}$ with CCSD(T)/LED dispersion energies.
Diagonal lines in \textbf{a--e} indicate equality.
f) Distribution of CCSD(T)/LED dispersion energies against the center-of-mass separation, $R_{\mathrm{COM}}$. 
The red curve represents the undamped molecular dipole--dipole approximation.
Light purple contours enclose 50\%, 80\%, and 95\% of the $E_6^{\mathrm K}+E_8^{\mathrm K}+E_{10}^{\mathrm K}$ distribution.
\textbf{g}, Dispersion-energy residuals, 
$\Delta E_{\mathrm{disp}}= (E_6^{\mathrm K}+E_8^{\mathrm K}+E_{10}^{\mathrm K}) -E_{\mathrm{disp}}^{\mathrm{CCSD(T)}}$, plotted against the minimum intermonomer distance, $d_{\mathrm{min}}$.
Solid and dashed curves indicate the median and 10th--90th percentiles of the residual distribution, respectively. Mean absolute errors (MAEs) and root-mean-square errors (RMSEs) are given in kcal~mol$^{-1}$. 
Hexagon colors in panels a--g indicate the number of
configurations per hexagon on a logarithmic scale.
}
\label{figure4}
\end{figure}

Across this set, $E_6^{\mathrm{K}}+E_8^{\mathrm{K}}$ agrees closely with the CCSD/LED dispersion energies. 
Including $E_8^{\mathrm{K}}$ reduces the root-mean-square error (RMSE) from 0.88 to 0.15~kcal~mol$^{-1}$ (Fig.~\ref{figure4}\textbf{b,c}). 
$E_6^{\mathrm{K}}+E_8^{\mathrm{K}}+E_{10}^{\mathrm{K}}$ gives an RMSE of 0.21~kcal~mol$^{-1}$ against the CCSD(T)/LED reference (Fig.~\ref{figure4}\textbf{e}), which agreement might improve if the dipole--octupole and quadrupole--quadrupole contributions to $C_{10}$ were damped separately using their respective Koide functions. 
These results demonstrate that the agreement extends across widely varying formamide dimer configurations.

Figure~\ref{figure4}\textbf{f} shows that $E_6^{\mathrm{K}}+E_8^{\mathrm{K}}+E_{10}^{\mathrm{K}}$ closely follows the distribution of CCSD(T)/LED dispersion energies with center-of-mass separation. 
Both show a broad spread at short range because different dimer geometries have different atom-pair distances even at the same $R_{\mathrm{COM}}$. 
Most configurations lie below the molecular $-C_6^{\mathrm{mol}}/R_{\mathrm{COM}}^6$ curve, indicating stronger dispersion attraction than the molecular dipole--dipole term predicts. 
Atom-pair resolution allows Koide--XDM to capture the spread, and the higher-order multipole terms provide additional attraction (Fig.~\ref{figure4}\textbf{b--d}).

Figure~\ref{figure4}\textbf{g} plots the dispersion energy residual ($E_6^{\mathrm{K}}+E_8^{\mathrm{K}}+E_{10}^{\mathrm{K}}$ minus the CCSD(T)/LED dispersion energy) against minimum intermonomer distance $d_{\min}$, the shortest distance between an atom on one monomer and an atom on the other. The residuals span the widest range at close contact and cluster more tightly around zero as $d_{\min}$ increases. 
This trend is clearer when the residuals are plotted against $d_{\min}$ than against either $R_{\mathrm{COM}}$ or the total interaction energy
(Fig.~S6 of the Supporting Information). 
The larger deviations at close contact may reflect changes in monomer electronic structure that the fixed dispersion coefficients do not capture.

\section*{Discussion}

For the dispersion-dominated and mixed S66 complexes and across the formamide dimer data set, we observe a systematic correspondence between Koide--XDM and coupled-cluster LED dispersion energies. The sum $E_6^{\mathrm{K}}+E_8^{\mathrm{K}}$ closely reproduces the CCSD/LED dispersion energies, and adding $E_{10}^{\mathrm{K}}$ brings the model into close agreement with CCSD(T)/LED. 
This correspondence motivates a closer examination of the multipolar contributions to dispersion in coupled-cluster theory. 
Studies using symmetry-adapted perturbation theory have shown that triple excitations can contribute appreciably to dispersion through intramonomer correlation.\cite{hohenstein2010density,hohenstein2010efficient} 
The agreement with CCSD(T)/LED is consistent with the possibility that coupled-cluster theory describes intramonomer correlation accurately enough to capture the density fluctuations on each monomer whose Coulomb coupling gives rise to dispersion in intermolecular perturbation theory.
However, our LED comparisons only provide an overall dispersion energy at the CCSD and CCSD(T) levels, leaving the individual multipolar contributions unresolved. 
Future studies using coupled-cluster response theory, asymptotic $R^{-n}$ analysis, or iterative triples methods may be able to quantify these individual terms and clarify how triple excitations alter their relative weights. 

The significant $C_{10}$ contribution near equilibrium in the complexes studied here also motivates examining whether terms beyond $C_{10}$ become appreciable in more highly polarizable species. 
Such systems would also provide a test of how sensitive the individual multipolar contributions are to electron correlation beyond CCSD(T). 
In particular, a multipole-resolved analysis could determine which contributions change appreciably when triples are treated iteratively and when connected quadruples are subsequently included. 

Resolving the $C_6$, $C_8$, and $C_{10}$ contributions also helps to clarify the physical meaning of dispersion parameters in conventional force fields. The standard 12--6 Lennard--Jones potential represents dispersion with a single attractive $-C_6/R^6$ term. Its parameters are typically fitted together with those of the repulsive interaction to reproduce condensed-phase properties, allowing the fitted $C_6$ coefficient to compensate for interactions omitted from the potential. Mohebifar \textit{et al.} found that molecular $C_6$ coefficients derived from several widely used force fields were approximately 1.5 times the corresponding XDM values. They attributed this discrepancy in part to omitted higher-order dispersion terms and premature damping.\cite{mohebifar2017evaluating} By resolving the damped $C_8$ and $C_{10}$ contributions separately, Koide--XDM shows that these terms can account for a substantial fraction of the dispersion attraction at intermolecular separations relevant to binding. 

In machine-learned force fields that combine an explicit dispersion model with a learned short-range correction, the treatment of dispersion at close contact is particularly important. 
If the dispersion model is too attractive at short range, the learned correction must offset the excess attraction to recover the total interaction energy, which may complicate training and limit transferability.\cite{zhu2025permutationally} 
The variational origin of Koide's damping functions is an advantage in this setting because it provides a physical basis for limiting the attraction at close contact (Section~S3.5 of the Supporting Information). 
Although the original variational bound does not extend rigorously to the truncated Koide--XDM model, we expect the damping functions to help prevent the model from predicting overly negative dispersion energies nevertheless. 

The practical significance of this advantage is illustrated by the hydrogen dimer, for which both the damping functions and the resulting exchange-free dispersion energy contributions can be compared with the numerical reference of Koide, Meath, and Allnatt.\cite{koide1981second} 
The Tang--Toennies functions\cite{tang1984improved} closely reproduce the reference damping functions, but at short range even small differences in damping can translate into appreciable energy differences when multiplied by $C_\mathrm{n}/R^n$.
At individual multipolar orders, the Tang--Toennies functions can therefore yield substantially more attraction than the corresponding reference contributions. 
Koide's analytic expressions\cite{koide1976new} give systematically less attractive contributions than Tang--Toennies in this comparison (Section~S3.6 and Fig.~S2 of the Supporting Information). 

The agreement between Koide--XDM and CCSD(T)/LED dispersion energies motivates exploring Koide--XDM as a dispersion correction for Kohn--Sham DFT. 
Local and semilocal exchange--correlation functionals have difficulty in recovering the asymptotic dispersion interaction between separated fragments and are often supplemented with a dispersion correction whose damping parameters are fitted for the parent functional.\cite{klimevs2012perspective,grimme2010consistent} 
Koide--XDM combines analytic damping functions that require no fitted parameters with atom-pair dispersion coefficients obtained from the converged Kohn--Sham calculation. 
To obtain these coefficients, XDM uses the Becke--Roussel model\cite{becke1989exchange} to approximate the spherically averaged exchange hole from local quantities, thereby avoiding the cost of explicitly evaluating the two-point exchange hole.\cite{johnson2017exchange,kong2009efficient} 
We believe these features make Koide--XDM a promising candidate for this application, although its use with a given parent functional would require assessing whether, and to what extent, the added dispersion energy double counts correlation already captured at short and intermediate separations.

An open question for dispersion modeling is how the choice of dispersion coefficients affects the accuracy of Koide--XDM. Here, we evaluated the XDM coefficients with the fragments separated by 30~\AA{} and held them fixed across configurations. Because XDM obtains the exchange-hole moments and their Hirshfeld partitioning from the electronic structure, the coefficients could also be recalculated from the interacting density at each geometry. Comparing both treatments against LED dispersion energies would test whether accounting for changes in the local electronic environment reduces the deviations observed at close contact. 

Koide damping can also be combined with dispersion coefficients that incorporate explicit Coulomb correlation\cite{bryenton2025exchange} or with coefficients obtained from response theory.\cite{rehman2026dispersion} Holding the analytic damping functions fixed in these comparisons would allow the influence of the coefficients on the predicted dispersion energy to be assessed separately at each multipolar order.

\section*{Conclusions}

We developed Koide--XDM, a molecular dispersion model that accounts for the many-electron character of each monomer and remains applicable at separations relevant to intermolecular contacts.
In this approach, XDM coefficients set the asymptotic multipolar strengths, while Koide's multipole-specific damping functions---derived analytically from the full interfragment Coulomb operator---govern short-range behavior without empirical forms or fitted damping parameters.

Across the dispersion-dominated and mixed S66 complexes and formamide dimers, summing the damped terms through $C_8$ closely reproduces CCSD/LED dispersion energies, while including $C_{10}$ brings the model into close agreement with CCSD(T)/LED.
Assessing how triple excitations shift the relative weights of the individual $C_6$, $C_8$, and $C_{10}$ terms---for instance, through coupled-cluster response calculations or iterative triples benchmarks---remains a valuable direction for future work.

These findings also inform dispersion modeling across classical, machine-learned, and quantum mechanical methods:
\begin{itemize}
\item $\textbf{Classical force fields:}$ Substantial attraction from damped $C_8$ and $C_{10}$ terms near equilibrium explains why effective Lennard--Jones $C_6$ parameters fitted to bulk properties often exceed asymptotic electronic-structure values.
\item $\textbf{Machine-learned force fields:}$ Physically grounded damping prevents overly negative short-range dispersion energies---a behavior confirmed against hydrogen dimer benchmarks---reducing the burden on learned short-range corrections.
\item $\textbf{Kohn--Sham DFT:}$ Koide--XDM offers an additive correction built directly from the Kohn--Sham density, though its practical deployment will require evaluating potential correlation double counting with the parent functional.
\end{itemize}

Ultimately, pairing non-empirical multipole damping with electronic-structure-derived coefficients provides a transferable, physically transparent foundation for modeling dispersion across diverse chemical environments.

\section*{ASSOCIATED CONTENT}

\section*{Supporting Information}
The Supporting Information is available free of charge at \url{tbd}. 
It covers different definitions of dispersion, limitations of the two-center multipole expansion, and the derivation and analytic forms of Koide's damping functions through inverse order $n=14$. 
It also includes comparison with the Tang--Toennies damping function on hydrogen--hydrogen benchmarks, sample XDM and LED inputs, additional S66$\times$10 distance scans, and additional formamide dimer analyses.

\section*{Data availability}
All data generated and analyzed for this study are available from the authors upon request.

\section*{Acknowledgments}
This research was supported by the National Science Foundation through grant no.~2311260 to Professor Francesco Paesani, Department of Chemistry, University of California San Diego.
This research used Expanse at the San Diego Supercomputer Center (SDSC) through allocation CHE240114 from the Advanced Cyberinfrastructure Coordination Ecosystem: Services \& Support (ACCESS) program, which is in turn supported by National Science Foundation award nos. 2138259, 2138286, 2138307, 2137603, and 2138296. 
The author thanks Professor Francesco Paesani for help on revising the main manuscript.

\section*{Notes}
The authors declare no competing interests.

\putbib[all_references]
\end{bibunit}

\clearpage
\input{supp_info.tex}

\end{document}

%% file: supp_info.tex

\begin{bibunit}

\linespread{1}\selectfont

\makeatletter
\renewcommand{\subsection}{\@startsection {subsection}{2}{0pt}%
   {-2ex plus -1ex minus -.2ex}%
   {1em}%
   {\large\bfseries}%
}
\makeatother

\makeatletter
\let\saved@includegraphics\includegraphics
\AtBeginDocument{\let\includegraphics\saved@includegraphics}
\renewenvironment{figure}{\@float{figure}}{\end@float}
\makeatother

\setcounter{section}{0}
\setcounter{figure}{0}
\setcounter{table}{0}
\setcounter{equation}{0}
\setcounter{page}{1}

\renewcommand{\figurename}{Figure}
\renewcommand{\thefigure}{S\arabic{figure}}
\renewcommand{\thesection}{S\arabic{section}}
\gdef\thepage{S\arabic{page}}

\clearpage
\begin{center}
    {\Large \bfseries Supporting Information \par}
    \vspace{0.5cm}
    {\large Short-range multipolar resolution of London dispersion \\without empirical damping \par}
    \vspace{0.3cm}
    {\normalsize Jiwon Huh \par}
\end{center}
\vspace{1cm}

\setlength{\cftbeforesecskip}{12pt} 
\section*{Contents}
\makeatletter
\@starttoc{toc}
\makeatother
\addtocontents{toc}{\protect\setcounter{tocdepth}{2}}

\clearpage

\section{Definitions of dispersion}
\label{sec:dispersion-definitions}

In this section, we distinguish the exchange-free second-order dispersion underlying Koide's derivation from dispersion defined by local energy decomposition (LED). 
These differences must be considered when interpreting the agreement between the Koide--XDM dispersion model and the LED reference energies used in this work.
We first describe the exchange-free formulation, then introduce the Coulomb and exchange contributions to second-order M{\o}ller--Plesset perturbation theory (MP2) to clarify its connection to the orbital-based decomposition used in LED.
Atomic units are used throughout.
\vspace{6mm}

\subsection{Exchange-free second-order perturbation theory}
\label{subsec:dispersion-rs}

We first examine the exchange-free second-order dispersion energy for two general many-electron fragments. For two fragments with fixed nuclei, the Hamiltonian is
$\hat H=\hat H_A+\hat H_B+\hat V_{AB}$, where
$\hat V_{AB}$ contains all interfragment Coulomb interactions:
\begin{equation}
\hat V_{AB}
=\hat V_{ee}^{AB}
+\hat V_{eN}^{AB}
+\hat V_{Ne}^{AB}
+V_{NN}^{AB}.
\end{equation}
The subscripts identify the interacting charges in fragments $A$
and $B$, respectively: electrons ($e$) or nuclei ($N$).
At fixed nuclear positions, $V_{NN}^{AB}$ is a constant.

The electron--electron part is
\begin{equation}
\hat V_{ee}^{AB}
=
\sum_{i=1}^{N_A}\sum_{j=1}^{N_B}
\frac{1}
{|\bm{R}+\bm{r}_j^B-\bm{r}_i^A|},
\label{eq:interfragment-vee}
\end{equation}
where $N_X$ is the number of electrons in fragment $X$,
$\bm{R}$ points from the origin of fragment $A$ to that of fragment $B$,
and $\bm{r}_i^X$ is an electron position relative to the origin of
fragment $X$.

The dispersion contribution in second-order
Rayleigh--Schr\"odinger perturbation theory is
\begin{equation}
E_{\mathrm{disp}}^{(2)}
=
-\sum_{m\ne0}\sum_{n\ne0}
\frac{\left|
\langle\Psi_0^A\Psi_0^B|
\hat V_{ee}^{AB}
|\Psi_m^A\Psi_n^B\rangle
\right|^2}
{\omega_m^A+\omega_n^B},
\qquad
\omega_m^X=E_m^X-E_0^X>0.
\label{eq:dispersion-rs}
\end{equation}
Here $\Psi_0^X$ and $\Psi_m^X$ ($m\ne0$) are the exact ground
and excited electronic eigenstates of the isolated-fragment
Hamiltonian $\hat H_X$, respectively.
Thus, intramonomer electron correlation is included formally;
approximations enter when these states or the corresponding
response functions are evaluated.
The sums include integration over continuum states.

Both dispersion and induction first contribute to the interaction energy at second order in the interfragment interaction. Dispersion involves simultaneous electronic excitation of both fragments, hence the restrictions $m\ne0$ and $n\ne0$ in Eq.~\eqref{eq:dispersion-rs}. Only $\hat V_{ee}^{AB}$ contributes to these matrix elements: the electron--nucleus and nucleus--nucleus terms vanish by orthogonality because each leaves at least one fragment's ground \dots\,excited-state overlap unchanged. \footnote{ By contrast, induction involves electronic excitation of only one fragment, while the other remains in its ground state. Both the electron--electron interaction and the interaction between the electrons of the excited fragment and the nuclei of the unexcited fragment contribute to the same second-order induction energy, together describing the response to the unexcited fragment's ground-state electrostatic potential.}

Each monomer state is antisymmetric under exchange of electrons within that monomer, but the product states in Eq.~\eqref{eq:dispersion-rs} are not antisymmetrized between fragments. Interfragment exchange is therefore excluded.

This expression is a standard starting point for analytic dispersion theory, with the omission of interfragment antisymmetrization considerably simplifying the derivation. This exchange-free treatment underlies Koide's derivation\cite{koide1976new} and the numerical dispersion calculations of Koide, Meath, and Allnatt (KMA)\cite{koide1981second}. Neglecting interfragment exchange does not, however, require spatially separated electron densities: retaining the full Coulomb operator allows the second-order dispersion energy to remain well-defined at separations where the two-center multipole expansion becomes inadequate and even account for overlapping electron distributions (see Section~\ref{sec:limits-of-multipole-expansion}), without introducing exchange--dispersion.

\subsection{Orbital representation and connection to MP2}
\label{subsec:dispersion-mp2}

An orbital-based description provides a useful connection between the exchange-free dispersion expression and the coupled-cluster energy decomposition used in LED. As illustrated by Grimme et al.,\cite{grimme2016dispersion} MP2 correlation involves both Coulomb and exchange interactions between orbital transition densities. For a closed-shell Hartree--Fock reference with real canonical spatial orbitals, the MP2 correlation energy is
\begin{equation}
E_{\mathrm{corr}}^{\mathrm{MP2}}
=
-\sum_{ij}^{\mathrm{occ}}\sum_{ab}^{\mathrm{virt}}
\frac{
(ia|jb)\left[2(ia|jb)-(ib|ja)\right]
}{
\Delta_{ij}^{ab}
},
\label{eq:mp2-correlation}
\end{equation}
where $i,j$ label occupied orbitals, $a,b$ label virtual orbitals, and all indices are summed independently. The positive excitation denominator and chemists' two-electron integrals are defined as
\begin{equation}
    \Delta_{ij}^{ab}
= \varepsilon_a+\varepsilon_b-\varepsilon_i-\varepsilon_j \, , \quad
(pq|rs)
=
\iint
\phi_p(\mathbf r_1)\phi_q(\mathbf r_1)
\frac{1}{r_{12}}
\phi_r(\mathbf r_2)\phi_s(\mathbf r_2)
\,\mathrm d\mathbf r_1\,\mathrm d\mathbf r_2,
\label{eq:chemist-integrals}
\end{equation}
with $\varepsilon_p$ the canonical orbital energy.
The combination $2(ia|jb)-(ib|ja)$ incorporates the closed-shell spin summation.

Equation~\eqref{eq:mp2-correlation} gives the total MP2 correlation energy. To identify contributions associated with interfragment dispersion, the orbital indices must first be assigned to fragments.
Consider the fragment-preserving assignment $i,a\in A$ and $j,b\in B$.
The Coulomb integral $(ia|jb)$ then couples the intrafragment
transition densities $\phi_i\phi_a$ and $\phi_j\phi_b$, providing the orbital counterpart of the transition-density coupling in the exchange-free dispersion expression. By contrast, the exchange integral $(ib|ja)$ contains the interfragment orbital products $\phi_i\phi_b$ and $\phi_j\phi_a$, which require spatial overlap between orbitals on different fragments. For exponentially localized fragment orbitals, the resulting exchange contribution decays exponentially with separation, up to algebraic prefactors, whereas the direct Coulomb contribution retains its inverse-power long-range behavior.

Consequently, at large separation the interfragment dispersion contribution to MP2 approaches the exchange-free result evaluated in the uncoupled Hartree-Fock approximation:
\begin{equation}
E_{\mathrm{disp}}^{\mathrm{MP2}}(A,B;R)
\overset{R\to\infty}{\sim}
E_{\mathrm{disp}}^{(2),\mathrm{UCHF}}(A,B;R)
=
-4 \sum_{i,a\in A}\sum_{j,b\in B} \frac{(ia|jb)^2}{\Delta_{ij}^{ab}}.
\label{eq:mp2-dispersion-asymptote}
\end{equation}
Here the orbitals and orbital energies on the right-hand side are those of the isolated Hartree--Fock fragments, and $\sim$ denotes asymptotic equivalence. The factor of four accounts for the four spin combinations of the two spin-conserving orbital transitions in closed-shell fragments.
This expression is the independent-particle approximation to Eq.~\eqref{eq:dispersion-rs}, in which fragment excitations are represented by occupied-to-virtual Hartree--Fock orbital transitions with orbital-energy differences. 
Neglecting interfragment exchange therefore still leaves each fragment described at the Hartree--Fock mean-field level, without intrafragment electron correlation. 
The coupled-cluster amplitudes used in LED go beyond this MP2 treatment by incorporating higher-order electron correlation, as discussed below.

To connect with the amplitude notation used in LED, we write
the same MP2 correlation energy as a sum over unique occupied
pairs:
\begin{equation}
E_{\mathrm{corr}}^{\mathrm{MP2}}
=
\sum_{i\ge j}^{\mathrm{occ}}
\sum_{ab}^{\mathrm{virt}}
(ia|jb)\tilde\tau_{ij}^{ab,\mathrm{MP2}},
\label{eq:mp2-amplitude-energy}
\end{equation}
where
\begin{equation}
\tilde\tau_{ij}^{ab,\mathrm{MP2}}
=
\frac{2}{1+\delta_{ij}}
\left(
2\tau_{ij}^{ab,\mathrm{MP2}}
-\tau_{ij}^{ba,\mathrm{MP2}}
\right), \qquad
\tau_{ij}^{ab,\mathrm{MP2}}
=
t_{ij}^{ab,\mathrm{MP2}}
=
-\frac{(ia|jb)}{\Delta_{ij}^{ab}}.
\label{eq:mp2-amplitudes}
\end{equation}
Here $\delta_{ij}$ is the Kronecker delta, and both virtual indices are summed independently. The prefactor $2/(1+\delta_{ij})$ combines the equivalent ordered occupied-pair contributions when $i\ne j$, while leaving diagonal pairs unchanged. The equality $\tau^{\mathrm{MP2}}=t^{\mathrm{MP2}}$
holds at the perturbative order required for the MP2 energy: first-order singles amplitudes vanish for a Hartree--Fock reference, so there is no singles-product contribution. The denominator expression applies to canonical HF orbitals; the integral--amplitude contraction remains valid after consistent transformation to localized orbitals.

This amplitude representation provides the connection to LED, which likewise expresses correlation energies through contractions of two-electron integrals with excitation amplitudes, but uses coupled-cluster amplitudes and partitions the resulting contributions according to their fragment assignments, as described below.

\subsection{Local energy decomposition}
\label{subsec:dispersion-led}

Local energy decomposition (LED) partitions the energy obtained from a converged supermolecular DLPNO-CCSD(T) calculation into contributions associated with specified molecular fragments.\cite{schneider2016decomposition}
Unlike the exchange-free product-state formulation discussed in Section~\ref{subsec:dispersion-rs}, the underlying coupled-cluster wavefunction is antisymmetric with respect to all electrons and includes both intrafragment and interfragment electron correlation. 
LED assigns localized occupied orbitals and localized pair natural orbitals (PNOs) to the fragments on which they are predominantly localized. The PNOs span a virtual space specific to each occupied electron pair and undergo an additional localization before the energy is decomposed. Foster--Boys localization is used here; its tendency to produce spatially compact orbitals supports this fragment-based interpretation, and its use for LED is recommended in Ref.~\cite{altun2021local}.

As in the MP2 amplitude representation in Eq.~\eqref{eq:mp2-amplitude-energy}, the strong-pair (SP) correlation energy is written as a sum over unique occupied pairs:
\begin{equation}
E_{\mathrm{C\text{-}SP}}
=
\sum_{i\ge j}^{\mathrm{SP}}
\sum_{ab}
(i\tilde a_{ij}|j\tilde b_{ij})
\tilde\tau_{ij}^{ab}.
\label{eq:led-strong-pairs}
\end{equation}
Here $i,j$ denote localized occupied spatial orbitals, and $\tilde a_{ij},\tilde b_{ij}$ denote localized PNOs belonging to pair $ij$; both virtual indices are summed independently.
The amplitudes entering the pair energy are defined as 
\begin{equation}
\tilde\tau_{ij}^{ab}
=
\frac{2}{1+\delta_{ij}}
\left(2\tau_{ij}^{ab}-\tau_{ij}^{ba}\right),
\qquad
\tau_{ij}^{ab}
=
t_{ij}^{ab}+t_i^a t_j^b.
\label{eq:led-amplitudes}
\end{equation}
All amplitudes are expressed in the corresponding pair-specific virtual space, with pair labels on the virtual indices suppressed for clarity. The quantity $\tau_{ij}^{ab}$ combines the doubles amplitude with the product of singles amplitudes, while $\tilde\tau_{ij}^{ab}$ is the same spin- and pair-weighted combination used in Eq.~\eqref{eq:mp2-amplitudes}.
The prefactor accounts for summing over each occupied pair only once. Unlike the MP2 amplitudes expressed through canonical orbital-energy denominators, the CCSD singles and doubles amplitudes are obtained from coupled nonlinear equations and incorporate higher-order correlation contributions. 

\begin{figure}[t!]
\centering
\includegraphics[width=90mm]{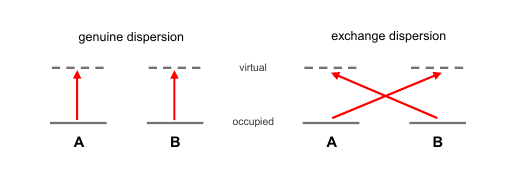}
\caption{\textbf{Classification of LED dispersion contributions.}
Schematic representation of interfragment double excitations classified as genuine dispersion (left) and exchange--dispersion (right) in CCSD/LED. Solid and dashed horizontal lines represent localized occupied and virtual orbitals, respectively.
Arrows indicate occupied-to-virtual orbital assignments, which remain within each fragment for genuine dispersion and cross between fragments for exchange--dispersion.
}
\label{SI-fig-LED}
\end{figure}

Equation~\eqref{eq:led-strong-pairs} gives the full strong-pair correlation energy. To identify contributions associated with interfragment dispersion, LED classifies the excitations according to their fragment assignments. For an interfragment occupied pair $i\in A$, $j\in B$, dispersion contributions involve double excitations in which one electron is excited from each fragment.
Borrowing the terminology chosen by the developers of LED, these comprise two classes as illustrated in Fig.~\ref{SI-fig-LED}: genuine dispersion, in which each electron is excited into a virtual orbital on its original fragment, and exchange--dispersion, in which the virtual orbital assignments are exchanged between fragments.
The strong-pair dispersion energy is therefore
\begin{equation}
E_{\mathrm{disp,SP}}^{\mathrm{LED}}(A,B)
={}
\sum_{\substack{i\in A,\,j\in B\\(ij)\in\mathrm{SP}}}
\Bigg[
\sum_{\substack{a\in A\\b\in B}}
(i\tilde a_{ij}|j\tilde b_{ij})
\tilde\tau_{ij}^{ab}
+
\sum_{\substack{a\in B\\b\in A}}
(i\tilde a_{ij}|j\tilde b_{ij})
\tilde\tau_{ij}^{ab}
\Bigg].
\label{eq:led-dispersion}
\end{equation}
The first and second sums define genuine dispersion and exchange--dispersion, respectively. Both retain the full amplitude combination in Eq.~\eqref{eq:led-amplitudes}; thus, genuine dispersion in LED does not mean an exchange-free correlation contribution. These categories are based on fragment assignments and should not be identified with the separate Coulomb and exchange contractions in Eq.~\eqref{eq:mp2-correlation}.

When weak-pair (WP) and perturbative-triples contributions are included, the dispersion reference used in this work is
\begin{equation}
E_{\mathrm{disp}}^{\mathrm{LED}}
=
E_{\mathrm{disp,SP}}^{\mathrm{LED}}
+
E_{\mathrm{disp,WP}}^{\mathrm{LED}}
+
E_{\mathrm{disp,(T)}}^{\mathrm{LED}}.
\label{eq:led-total-dispersion}
\end{equation}
The weak-pair term collects corrections for occupied pairs
excluded from the CCSD treatment and for virtual PNOs discarded from the retained pair spaces, with the missing correlation energy estimated at the MP2 level.\cite{schneider2016decomposition}
Its partition is based on the fragment assignments of the
occupied orbitals: interfragment contributions are reported as weak-pair dispersion, whereas intrafragment contributions are included in the nondispersive correlation energy.\cite{orca61manualLED} 
The former assignment assumes that interfragment weak-pair correlation is predominantly dispersive; it does not involve the explicit classification of localized virtual-orbital excitations used for strong pairs.
The perturbative-triples contribution requires a separate treatment, and its dispersive component is estimated using the prescription specified in Methods.\cite{lu2019london,altun2021local}

Although the strong-pair classification is motivated by the simultaneous excitation of both fragments in second-order dispersion theory, LED applies it to a converged coupled-cluster correlation energy rather than evaluating the exchange-free second-order expression itself.\footnote{On the S66 set, Altun et al.\cite{altun2021local} found a strong linear correlation between DLPNO-CCSD(T)/LED and SAPT2+(3)$\delta$MP2 dispersion energies ($R^2=0.986$), with the latter approximately 16\% larger in magnitude.}
This distinction is central to the comparison with Koide--XDM. The Koide--XDM model contains no explicit interfragment exchange--dispersion contribution, whereas the LED reference retains interfragment antisymmetry and correlation contributions beyond second order.
As discussed in Section~\ref{subsec:dispersion-mp2}, interfragment exchange contributions are expected to decay exponentially with separation, making their omission less consequential at long range. Their importance at the finite separations examined here must instead be assessed from the results.

The small discrepancies between Koide--XDM and LED dispersion, together with their stronger correlation with the minimum intermonomer distance than with the alternative descriptors examined (Section~\ref{subsubsec:residuals-vs-Rcom-IE}), are consistent with a role for short-range interfragment exchange effects. However, this trend alone does not isolate interfragment exchange from other differences between the two descriptions.

The agreement observed in this work therefore provides an independent assessment of the LED dispersion energies against a model based on an analytic exchange-free derivation. It suggests that the combined effects of the differing definitions and model approximations are small over the systems and configurations examined, although error cancellations from other causes can also contribute. This agreement supports the physical relevance of this comparison without establishing a term-by-term identity between the two descriptions.
\vspace{6mm}

\section{Limitations of the two-center multipole expansion}
\label{sec:limits-of-multipole-expansion}

The conventional two-center multipole expansion used in derivations for dispersion expresses the Coulomb interaction as couplings between multipole moments defined about the two fragment centers.
It is an \textit{exterior} expansion, generalizing the familiar multipole representation of a charge distribution's potential \textit{outside a sphere enclosing that distribution}.
Its validity therefore depends on the spatial extent of the charge distributions relative to their separation.
Here we explain this restriction. Atomic units are used throughout.

Let $\mathbf R$ point from the center of fragment $A$ to the center of fragment $B$, and let $\mathbf r_A$ and $\mathbf r_B$ denote electronic positions relative to their respective centers.
Defining $\mathbf d=\mathbf r_B-\mathbf r_A$, with $d=|\mathbf d|$ and $R=|\mathbf R|$, the Coulomb kernel can first be expanded in the combined displacement $\mathbf d$:
\begin{equation}
\frac{1}{|\mathbf R+\mathbf d|}
= \frac{1}{R}
\sum_{k=0}^{\infty}
(-1)^k
\left(\frac{d}{R}\right)^k
P_k(\hat{\mathbf R}\cdot\hat{\mathbf d}),
\qquad d<R,
\label{eq:coulomb-exterior-expansion}
\end{equation}
where $P_k$ is a Legendre polynomial and hats denote unit vectors.
The term \textit{exterior} refers here to the domain $R>d$: the expansion converges when the dimensionless ratio $d/R$ is smaller than unity.

Substituting $\mathbf d=\mathbf r_B-\mathbf r_A$ and expanding each term in the separate coordinates generates contributions with multipole ranks $l$ and $L$ satisfying $l+L=k$. 
Summing these contributions independently over $l$ and $L$ gives a two-center multipole expansion. 
Although splitting each fixed-$k$ term is a finite algebraic operation, absolute convergence of the resulting double series requires a separate justification, as cancellations within each fixed-$k$ group can conceal large individual contributions. This distinction is illustrated by the scalar geometric series
\begin{equation}
\frac{1}{R+x-y}
=
\frac{1}{R}
\sum_{k=0}^{\infty}
\left(\frac{y-x}{R}\right)^k,
\qquad |y-x|<R \,.
\label{eq:combined-geometric-series}
\end{equation}
Expanding each power by the binomial theorem gives
\begin{equation}
(y-x)^k
=
\sum_{l=0}^{k}
\binom{k}{l}y^l(-x)^{k-l}.
\end{equation}
Writing $L=k-l$ produces the separated double series
\begin{equation}
\frac{1}{R}
\sum_{l=0}^{\infty}\sum_{L=0}^{\infty}
\binom{l+L}{l}
\frac{y^l(-x)^L}{R^{l+L}}.
\label{eq:separated-geometric-series}
\end{equation}
Its absolute sum is
\begin{equation}
\frac{1}{R}
\sum_{l=0}^{\infty}\sum_{L=0}^{\infty}
\binom{l+L}{l}
\frac{|y|^l|x|^L}{R^{l+L}}
=
\frac{1}{R}
\sum_{k=0}^{\infty}
\left(\frac{|x|+|y|}{R}\right)^k.
\end{equation}
Consequently, the separated double series is absolutely convergent only when $|x|+|y|<R$, a stronger condition than $|y-x|<R$.
For example, if $x=y$, every term with $k>0$ in Eq.~\eqref{eq:combined-geometric-series} vanishes by cancellation, even when the absolute sum of the separated contributions diverges.

The conventional two-center multipole expansion used by Dalgarno and Davison\cite{dalgarno1966calculation}, which utilizes the separated double series, is therefore derived under the explicit restriction that the two charge distributions lie within nonoverlapping spheres about their respective expansion centers.
For enclosing radii $a$ and $b$, this requires $a+b<R$ and ensures that every pair of internal coordinates satisfies
\begin{equation}
r_A+r_B\le a+b<R,
\qquad
r_A=|\mathbf r_A|,
\quad
r_B=|\mathbf r_B|.
\label{eq:two-center-pointwise-condition}
\end{equation}
This restriction guarantees absolute convergence of the separated double series and is stronger than $d<R$, since $d=|\mathbf r_B-\mathbf r_A|\le r_A+r_B$.

For continuous charge distributions, this construction allows for the long-range interaction to be expressed in terms of converged multipole moments evaluated separately for fragments $A$ and $B$.
Their exact Coulomb interaction is
\begin{equation}
I(R)
=
\iint
\frac{\rho_A(\mathbf r_A)\rho_B(\mathbf r_B)}
{|\mathbf R+\mathbf r_B-\mathbf r_A|}
\,d^3r_A\,d^3r_B \, .
\label{eq:charge-distribution-coulomb}
\end{equation}
Inserting the two-center expansion separates each term into a function of $\mathbf r_A$ and a function of $\mathbf r_B$, multiplied by a coupling coefficient depending on $\mathbf R$.
Term-by-term integration then produces products of multipole moments of ranks $l$ and $L$ on $A$ and $B$, respectively, with radial dependence $R^{-(l+L+1)}$.
Each moment is obtained by integrating over its own fragment's charge distribution.

For integrable charge distributions, the condition $R>a+b$ guarantees uniform convergence over the integration domain and justifies term-by-term integration to obtain interactions between multipole moments.
Crucially, this sufficient condition requires nonoverlapping \textit{enclosing spheres}; merely requiring the charge distributions themselves to be disjoint is not sufficient when they are nonspherical.
If the enclosing spheres overlap, this convergence guarantee is lost, and the conventional two-center multipole expansion cannot generally be assumed to reproduce the exact Coulomb interaction, even when arbitrarily high multipole ranks are included. This restriction also applies to the Coulomb matrix elements between fragment transition densities that enter the second-order dispersion energy.

Real molecular electron densities have tails extending to infinity, so no finite enclosing radii $a$ and $b$ strictly contain their entire support. Nevertheless, at sufficiently large separations, the contributions from these tails become small, and low-order multipole expansions can provide accurate interaction energies. At shorter separations, however, the convergence restrictions become increasingly relevant. 
Retaining the full, unexpanded Coulomb operator avoids these convergence restrictions altogether, allowing the interaction to be evaluated at separations where neither the exterior Legendre expansion nor the conventional two-center multipole expansion is valid. This is the reason why Koide's derivation remains valid even in the coincident limit where $R=0$.
\vspace{6mm}

\section{Koide damping functions}

Here, we summarize Koide's original 1976 derivation\cite{koide1976new} to provide a self-contained reference for the expressions and physical arguments discussed in the main text. 
We largely retain the notation of the original work to facilitate direct comparison, noting significant departures where they occur.

\vspace{10mm}

\subsection{Overview of derivation}
\label{subsec:Overview of derivation}

Koide derives a convergent, multipole-pair resolved expansion of London dispersion energy for spherically symmetric atoms by Fourier transforming the interfragment Coulomb interaction into momentum space, followed by a partial-wave expansion:
\begin{equation}\label{eq:koide-expansion}
\begin{split}
E^{(2)}_{\text{disp,(A,B)}}(R) = &- \sum_{a \neq 0}^\infty  \sum_{b \neq 0}^\infty
\frac{|\langle \phi_0^A(\bm{r}_1)\phi_0^B(\bm{r}_{1'}) |\frac{q_1 q_{1'}}{|\bm{R}+\bm{r}_{1'}-\bm{r}_1|}| \phi_a^A(\bm{r}_1)\phi_b^B(\bm{r}_{1'}) \rangle|^2}
{E^A_a-E^A_0 + E^B_b-E^B_0} \quad \\
=& \, ... = \sum_{l = 0}^\infty  \sum_{L = 0}^\infty \Delta E_{(l, L)}(R) \, .
\end{split}
\end{equation}
The derivation starts from the exchange-free second-order Rayleigh--Schrödinger perturbation-theory expression discussed in Section~\ref{subsec:dispersion-rs}, for an arbitrary number of electrons. For simplicity, we write the exchange-free second-order Rayleigh--Schrödinger perturbation-theory expression explicitly for two hydrogen atoms, $A$ and $B$, in Eq.~\eqref{eq:koide-expansion}.
Following the notation in Fig.~\textbf{1a}, $\bm{R}$ is the displacement vector from nucleus $A$ to nucleus $B$, while $\bm{r}_1$ and $\bm{r}_{1'}$ are the electron positions relative to their respective nuclei.
The ground and excited eigenstates of isolated atom $A$ are denoted by $\phi_0^A$ and $\phi_a^A$, with energies $E_0^A$ and $E_a^A$, respectively; the corresponding quantities for atom $B$ are defined analogously.
Here $q_1=q_{1'}=-e$, where $e$ is the positive elementary charge. We write the Coulomb interaction as $q_1q_{1'}/r$, with the factor $1/(4\pi\varepsilon_0)$ suppressed. Factors of $\hbar$ will be retained below to distinguish frequencies from energies. The sums over excited states include integration over the continuum.

The double sum over $l$ and $L$  in Eq.~\eqref{eq:koide-expansion} arises from the partial-wave expansion of the Coulomb interaction. 
For $l,L\geq1$, Koide shows that $\Delta E_{(l,L)}(R)$ approaches the conventional $n=2(l+L+1)$ inverse-power dispersion term at large separations, leading to the interpretation that each $\Delta E_{(l,L)}(R)$ represents the corresponding multipole-pair contribution to the dispersion energy. 

Factoring out this asymptotic term defines the damping function $\chi_{(l,L)}(R)$,
\begin{equation}\label{eq:long-range asymptotic expansion}
\Delta E_{(l,L)}(R)
=-\chi_{(l,L)}(R)
\frac{\epsilon_{(l,L)}}{R^{2(l+L+1)}},
\qquad
\lim_{R\to\infty}\chi_{(l,L)}(R)=1.
\end{equation}
Here, $\epsilon_{(l,L)}$ is the nonretarded generalized
Casimir--Polder coefficient associated with multipole ranks
$l$ and $L$ of fragments A and B, respectively,
\begin{equation}
\epsilon_{(l,L)}
=
\frac{(2l+2L)!}{(2l)!(2L)!}
\frac{\hbar}{2\pi}
\int_0^\infty
\mathrm{d}u\,
\alpha^A_l(iu)\alpha^B_L(iu).
\label{eq:cp-coefficient}
\end{equation}
The quantities $\alpha^A_l(iu)$ and $\alpha^B_L(iu)$ are the corresponding isotropic dynamic multipole polarizabilities evaluated at imaginary frequency $iu$. 
For anisotropic fragments, the same expression gives the coefficient averaged independently over all orientations of both fragments, provided that $\alpha_l^A$ and $\alpha_L^B$ are the rotationally averaged multipole polarizabilities.

The partial-wave expansion includes terms with $l=0$ or $L=0$ (Eq.~\ref{eq:koide-expansion}) and their asymptotic contributions deserve examination. The precise asymptotic relation that gives rise to Eq.~\ref{eq:long-range asymptotic expansion} is
\begin{equation}
\lim_{R\to\infty}
-R^{2(l+L+1)}\Delta E_{(l,L)}(R)
= \epsilon_{(l,L)} \, ,
\qquad l,L\geq0 \, ,
\end{equation}
with the asymptotic coefficient, $\epsilon_{(l,L)}$, given by Eq.~\ref{eq:cp-coefficient}.
For $l=0$ or $L=0$, however, the monopole polarizability vanishes, $\alpha_0(iu)=0$,\footnote{The rank-zero multipole operator is simply the total-charge operator, $\hat Q_0^0=Q_{\mathrm{tot}}\hat I$, which cannot induce transitions between orthogonal electronic states. Recall that the spectral representation of the monopole polarizability is
\begin{equation}
    \alpha_0(iu)
    =
    \frac{2}{\hbar}
    \sum_{p\ne 0}
    \frac{\omega_p}{\omega_p^2+u^2}
    \left|
        \langle p|\hat Q_0^0|0\rangle
    \right|^2,
    \qquad
    \hbar\omega_p=E_p-E_0.
\end{equation}} yielding $\epsilon_{(0,L)}=\epsilon_{(l,0)}=0$. 
These channels therefore do not contribute to the corresponding asymptotic inverse-power terms, which is why there are no $R^{-2}$, $R^{-4}$ terms at large separation.\footnote{At finite separations $\Delta E_{(0,0)}(R)$, $\Delta E_{(0,L)}(R)$, and $\Delta E_{(l,0)}(R)$ may contribute -- however as $\chi_{(l,L)}(R)$ can no longer be defined, their short-range behavior has not been further explored in this investigation.}

This factorization (Eq.~\ref{eq:long-range asymptotic expansion}) naturally attributes physical meaning to $\epsilon_{(l, L)}$ and $\chi_{(l, L)}(R)$:
\[
\epsilon_{(l, L)} \text{: } C_{2(l+L+1)} \text{ dispersion coefficient,}   \quad\quad
\chi_{(l, L)}(R) \text{: damping function} \, .
\]

The general expansion is subsequently specialized to hydrogen using a variational treatment of the atomic response, and results in explicit analytic damping functions [Ref.~\cite{koide1976new} Eq.~(33)]. 
For details on this process, see Section~\ref{subsec:Koide variational principle}. 
For the following hydrogenic expressions, we adopt atomic units ($\hbar=m_e=e=4\pi\varepsilon_0=1$), as in Koide's application. 
We will denote the resulting expressions $\epsilon^\mathrm{K}_{(l, L)}$ and $\chi^\mathrm{K}_{(l, L)}(R)$ with a superscript $\mathrm{K}$, for `Koide'. Using intermediate coefficients $C_{l L}^J$ and $c_{lL}$ to simplify,
\begin{equation}
\begin{aligned}
\Delta E_{(l,L)}(R)
={}&
-\frac{a_l a_L}{\omega_l+\omega_L}
\sum_{\substack{
J=|l-L|\\
J+l+L=\,\mathrm{even}
}}^{l+L}
C_{l L}^{J}
\left[
\frac{2}{\pi}
\int_0^\infty dk\,
j_J(kR)g_l(k)g_L(k)
\right]^2
\\[1ex]
={}&
-\frac{a_l a_L}{\omega_l+\omega_L}
\frac{(2l+2L)!}{(2l)!(2L)!}
\sum_{\substack{
J=|l-L|\\
J+l+L=\,\mathrm{even}
}}^{l+L}
c_{lL}
\langle l L00|J0\rangle^2
\\
&\qquad\times
\left[
\frac{2}{\pi}
\int_0^\infty dk\,
j_J(kR)g_l(k)g_L(k)
\right]^2
\\[1ex]
={}&
-\frac{\epsilon^\mathrm{K}_{(l,L)}}
{R^{2(l+L+1)}} \cdot \chi^\mathrm{K}_{(l,L)}(R)
\label{eq:Koide_E_lL}
\end{aligned}
\end{equation}
where
\begin{equation}
C_{l L}^J
=
\left(\frac{2^ll!}{(2l)!}\right)^2
\left(\frac{2^L L!}{(2L)!}\right)^2
\langle l L00|J0\rangle^2 \text{ ,} \quad
c_{lL}
=
\frac{(2^ll!)^2}{(2l)!}
\frac{(2^L L!)^2}{(2L)!}
\frac{1}{(2l+2L)!} \:.
\end{equation}
$j_J(kR)$ is the spherical Bessel function of the first kind, while $a_l$, $\omega_l$, $g_l(k)$ are custom defined expressions that depend on the trial wavefunction. 
Within this variational treatment, the small-wavevector ($k$) limit of the response yields the following approximation to
the generalized Casimir--Polder coefficient:
\begin{equation}\label{epsilon_simplified}
\epsilon^\mathrm{K}_{(l, L)}
=
\frac{(2l+2L)!}{(2l)!(2L)!}
\frac{a_l a_L}{\omega_l+\omega_L}.
\end{equation}
Factoring out $-{\epsilon^\mathrm{K}_{(l, L)}}/{R^{2(l + L + 1)}}$ yields the damping function $\chi^\mathrm{K}_{(l, L)}(R)$ :

\begin{equation}\label{eq:koide_chi}
\begin{aligned}
\chi^\mathrm{K}_{(l, L)}(R)
={}&
R^{2(l+L+1)}
\sum_{\substack{
J=|l-L|\\
J+l+L=\,\mathrm{even}
}}^{l+L}
c_{lL} \ 
\langle l L00|J0\rangle^2 \ 
\left[
\frac{2}{\pi}
\int_0^\infty dk\,
j_J(kR)g_l(k)g_L(k)
\right]^2
\\[1ex]
={}&
\sum_{\substack{
J=|l-L|\\
J+l+L=\,\mathrm{even}
}}^{l+L}
\left[\phi_{(J;l,L)}(R)\right]^2
\end{aligned}
\end{equation}
where
\begin{equation}\label{eq:koide_phi}
\begin{aligned}
\phi_{(J;l,L)}(R)
={}&
R^{l+L+1}
\sqrt{c_{lL}} \ 
\langle l L00|J0\rangle
\left[
\frac{2}{\pi}
\int_0^\infty dk\,
j_J(kR)g_l(k)g_L(k)
\right] \, .
\end{aligned}
\end{equation}
Our definition of $\phi_{(J;l,L)}(R)$ differs by a constant ratio from Koide's original notation, as we included the Clebsch-Gordon coefficient \(\langle lL00|J0\rangle\) into the definition of $\phi_{(J;l,L)}(R)$. Consequently, the relative angular-momentum coupling factors (e.g., \(1/2\) and \(2/3\) in Koide's Appendix 2) are absorbed into $\phi_{(J;l,L)}(R)$, allowing the damping function to be expressed as a sum of squared contributions without additional prefactors.

In the Koide--XDM model for atoms-in-molecules, we change $\epsilon^\mathrm{K}_{(l, L)}$ for $C_{\mathrm{n}(l,L)}^\mathrm{XDM}$, and use $\chi^\mathrm{K}_{(l, L)}(R)$ as is but change its notation to $f_{\mathrm{n}(l,L)}^{\mathrm K}(R)$:

\begin{equation} \label{eq:koide-xdm model}
   E_{\mathrm{disp}}^\mathrm{Koide-XDM}(R)
=
\sum_{l,L\geq1} E_{\mathrm{n}(l,L)}^{\mathrm{K}}(R) \, ,
\end{equation}
where
\begin{equation} \label{eq:koide-xdm damped dispersion}
    E_{\mathrm{n}(l,L)}^{\mathrm{K}}(R) := -f_{\mathrm{n}(l,L)}^{\mathrm{K}}(R) \cdot \frac{C_{\mathrm{n}(l,L)}^\mathrm{XDM}}{R^n} \, , \quad\quad \mathrm{n}=2(l+L+1) \, .
\end{equation}
Analytic expressions for Koide damping functions $f_{\mathrm{n}(l,L)}^{\mathrm K}(R)$ up to $n=14$ are given in the next section.

\clearpage
\subsection{Analytical damping functions}\label{subsec:Analytical damping functions}

Analytical expressions for the damping functions up to order $n=14$ are provided below.
Atomic units are used throughout, with the interatomic separation $R$ expressed in Bohr.
When comparing with Koide's Appendix 2, note that our $R$ is Koide's $r$, where Koide used $R=2r$ to write the analytic functions.

\subsubsection{Dipole--dipole contribution, $f_{\mathrm{6}(1,1)}^{\mathrm K}$}

\begin{align*}
f_{\mathrm{6}(1,1)}^{\mathrm K}(R) 
&= \left[\phi_{(2;1,1)}(R)\right]^2 + \left[\phi_{(0;1,1)}(R)\right]^2 \\[8pt]
\phi_{(2;1,1)}(R)
&= 1 - e^{-2R} \Bigg(
1 + 2R + 2R^2 + \frac{4R^3}{3} + \frac{2R^4}{3}
+ \frac{1699R^5}{6480} + \frac{259R^6}{3240}\\
&\qquad\qquad
 + \frac{197R^7}{11340}
+ \frac{19R^8}{8505} + \frac{R^9}{8505}
\Bigg), \\[8pt]
\phi_{(0;1,1)}(R)
&= -\frac{e^{-2R}}{\sqrt{2}} \Bigg(
\frac{89R^3}{1728} + \frac{89R^4}{864}
+ \frac{119R^5}{1296} + \frac{5R^6}{108} 
+ \frac{11R^7}{810} + \frac{R^8}{486}
+ \frac{R^9}{8505}
\Bigg).
\end{align*}

\subsubsection{Dipole--quadrupole contribution, $f_{\mathrm{8}(1,2)}^{\mathrm K}$}

\begin{align*}
f_{\mathrm{8}(1,2)}^{\mathrm K}(R) &= \left[\phi_{(3;1,2)}(R)\right]^2 + \left[\phi_{(1;1,2)}(R)\right]^2 \\[8pt]
\phi_{(3;1,2)}(R)
&= 1 - e^{-2R} \Bigg(
1 + 2R + 2R^2 + \frac{4R^3}{3} + \frac{2R^4}{3}
+ \frac{4R^5}{15} + \frac{4R^6}{45} \notag\\
&\qquad\qquad
+ \frac{109R^7}{4320} + \frac{13R^8}{2160}
+ \frac{211R^9}{189000} + \frac{19R^{10}}{141750}
+ \frac{R^{11}}{141750}
\Bigg), \\[8pt]
\phi_{(1;1,2)}(R)
&= -\frac{e^{-2R}}{\sqrt{6}} \Bigg(
\frac{47R^5}{8640} + \frac{47R^6}{4320}
+ \frac{7R^7}{720} + \frac{2R^8}{405}
+ \frac{209R^9}{141750} + \frac{11R^{10}}{47250}
+ \frac{R^{11}}{70875}
\Bigg).
\end{align*}

\subsubsection{Dipole--octupole contribution, $f_{\mathrm{10}(1,3)}^{\mathrm K}$}

\begin{align*}
f_{\mathrm{10}(1,3)}^{\mathrm K}(R) &= \left[\phi_{(4;1,3)}(R)\right]^2 + \left[\phi_{(2;1,3)}(R)\right]^2 \\[8pt]
\phi_{(4;1,3)}(R)
&= 1 - e^{-2R} \Bigg(
1 + 2R + 2R^2 + \frac{4R^3}{3} + \frac{2R^4}{3}
+ \frac{4R^5}{15} + \frac{4R^6}{45}
+ \frac{8R^7}{315} + \frac{2R^8}{315} \\
&\qquad\qquad
+ \frac{6253R^9}{4445280} + \frac{3041R^{10}}{11113200}
+ \frac{3R^{11}}{68600} + \frac{2R^{12}}{416745}
+ \frac{R^{13}}{4167450}
\Bigg), \\[8pt]
\phi_{(2;1,3)}(R)
&= -\frac{e^{-2R}}{\sqrt{3}} \Bigg(
\frac{11R^7}{80640} + \frac{11R^8}{40320}
+ \frac{241R^9}{987840} + \frac{23R^{10}}{185220}
+ \frac{23R^{11}}{617400}
+ \frac{11R^{12}}{1852200}
+ \frac{R^{13}}{2778300}
\Bigg).
\end{align*}

\subsubsection{Quadrupole--quadrupole contribution, $f_{\mathrm{10}(2,2)}^{\mathrm K}$}

\begin{align*}
f_{\mathrm{10}(2,2)}^{\mathrm K}(R) &= \left[\phi_{(4;2,2)}(R)\right]^2 + \left[\phi_{(2;2,2)}(R)\right]^2  + \left[\phi_{(0;2,2)}(R)\right]^2 \\[8pt]
\phi_{(4;2,2)}(R)
&= 1 - e^{-2R} \Bigg(
1 + 2R + 2R^2 + \frac{4R^3}{3} + \frac{2R^4}{3}
+ \frac{4R^5}{15} + \frac{4R^6}{45} \\
&\qquad\qquad
+ \frac{8R^7}{315} + \frac{2R^8}{315}
+ \frac{698R^9}{496125} + \frac{136R^{10}}{496125}
+ \frac{73R^{11}}{1653750} + \frac{37R^{12}}{7441875}
+ \frac{2R^{13}}{7441875}
\Bigg), \\[8pt]
\phi_{(2;2,2)}(R)
&= -\frac{e^{-2R}}{\sqrt{5}} \Bigg(
\frac{11R^7}{75600} + \frac{11R^8}{37800}
+ \frac{23R^9}{88200} + \frac{53R^{10}}{396900}
+ \frac{121R^{11}}{2976750} + \frac{2R^{12}}{297675}
+ \frac{2R^{13}}{4465125}
\Bigg), \\[8pt]
\phi_{(0;2,2)}(R)
&= \frac{e^{-2R}}{\sqrt{14}} \Bigg(
\frac{13R^5}{7200} + \frac{13R^6}{3600}
+ \frac{67R^7}{21600} + \frac{R^8}{720}
+ \frac{7R^9}{27000} \\
&\qquad\qquad
- \frac{R^{10}}{20250}
- \frac{2R^{11}}{50625}
- \frac{R^{12}}{118125}
- \frac{2R^{13}}{3189375}
\Bigg).
\end{align*}

\subsubsection{Dipole--hexadecapole contribution, $f_{\mathrm{12}(1,4)}^{\mathrm K}$}

\begin{align*}
f_{\mathrm{12}(1,4)}^{\mathrm K}(R) &= \left[\phi_{(5;1,4)}(R)\right]^2 + \left[\phi_{(3;1,4)}(R)\right]^2 \\[8pt]
\phi_{(5;1,4)}(R)
&= 1 - e^{-2R} \Bigg(
1 + 2R + 2R^2 + \frac{4R^3}{3} + \frac{2R^4}{3}
+ \frac{4R^5}{15} + \frac{4R^6}{45}
+ \frac{8R^7}{315} + \frac{2R^8}{315}
+ \frac{4R^9}{2835}  \\
&\qquad\qquad
+ \frac{4R^{10}}{14175}
+ \frac{9881R^{11}}{192893400}
+ \frac{809R^{12}}{96446700}
+ \frac{113R^{13}}{96446700}
+ \frac{17R^{14}}{144670050}
+ \frac{2R^{15}}{361675125}
\Bigg), \\[8pt]
\phi_{(3;1,4)}(R)
&= -\frac{e^{-2R}}{\sqrt{5}} \Bigg(
\frac{13R^9}{3061800} + \frac{13R^{10}}{1530900}
+ \frac{293R^{11}}{38578680}
+ \frac{373R^{12}}{96446700} \\
&\qquad\qquad
+ \frac{4R^{13}}{3444525}
+ \frac{67R^{14}}{361675125}
+ \frac{4R^{15}}{361675125}
\Bigg).
\end{align*}

\subsubsection{Quadrupole--octupole contribution, $f_{\mathrm{12}(2,3)}^{\mathrm K}$}

\begin{align*}
f_{\mathrm{12}(2,3)}^{\mathrm K}(R) &= \left[\phi_{(5;2,3)}(R)\right]^2 + \left[\phi_{(3;2,3)}(R)\right]^2  + \left[\phi_{(1;2,3)}(R)\right]^2 \\[8pt]
\phi_{(5;2,3)}(R)
&= 1 - e^{-2R} \Bigg(
1 + 2R + 2R^2 + \frac{4R^3}{3} + \frac{2R^4}{3}
+ \frac{4R^5}{15} + \frac{4R^6}{45}
+ \frac{8R^7}{315} + \frac{2R^8}{315}
+ \frac{4R^9}{2835}  \\
&\qquad\qquad
+ \frac{4R^{10}}{14175}
+ \frac{25621R^{11}}{500094000}
+ \frac{2101R^{12}}{250047000}
+ \frac{37R^{13}}{31255875}
+ \frac{23R^{14}}{187535250}
+ \frac{R^{15}}{156279375}
\Bigg), \\[8pt]
\phi_{(3;2,3)}(R)
&= -\frac{e^{-2R}}{\sqrt{14}} \Bigg(
\frac{R^9}{180000} + \frac{R^{10}}{90000}
+ \frac{89R^{11}}{8930250}
+ \frac{457R^{12}}{89302500} \\
&\qquad\qquad
+ \frac{R^{13}}{637875}
+ \frac{176R^{14}}{334884375}
+ \frac{4R^{15}}{111628125}
\Bigg), \\[8pt]
\phi_{(1;2,3)}(R)
&= \frac{e^{-2R}}{\sqrt{6}} \Bigg(
\frac{107R^7}{2016000} + \frac{107R^8}{1008000}
+ \frac{59R^9}{630000} + \frac{173R^{10}}{3780000}
+ \frac{223R^{11}}{18522000} \\
&\qquad\qquad
+ \frac{37R^{12}}{46305000}
- \frac{101R^{13}}{208372500}
- \frac{73R^{14}}{520931250}
- \frac{R^{15}}{86821875}
\Bigg).
\end{align*}

\subsubsection{Dipole\,--\,32-pole contribution, $f_{\mathrm{14}(1,5)}^{\mathrm K}$}

\begin{align*}
f_{\mathrm{14}(1,5)}^{\mathrm K}(R) &= \left[\phi_{(6;1,5)}(R)\right]^2 + \left[\phi_{(4;1,5)}(R)\right]^2 \\[8pt]
\phi_{(6;1,5)}(R)
&= 1 - e^{-2R} \Bigg(
1 + 2R + 2R^2 + \frac{4R^3}{3} + \frac{2R^4}{3}
+ \frac{4R^5}{15} + \frac{4R^6}{45}
+ \frac{8R^7}{315} + \frac{2R^8}{315}
+ \frac{4R^9}{2835}  \\
&\qquad\qquad
+ \frac{4R^{10}}{14175}
+ \frac{8R^{11}}{155925} 
+ \frac{4R^{12}}{467775}
+ \frac{74989R^{13}}{57053581200}
+ \frac{5293R^{14}}{28526790600} \\
&\qquad\qquad
+ \frac{1637R^{15}}{71316976500}
+ \frac{113R^{16}}{53487732375}
+ \frac{R^{17}}{10697546475}
\Bigg), \\[8pt]
\phi_{(4;1,5)}(R)
&= -\frac{e^{-2R}}{\sqrt{30}} \Bigg(
\frac{109R^{11}}{592764480}
+ \frac{109R^{12}}{296382240}
+ \frac{139R^{13}}{422619120}
+ \frac{1433R^{14}}{8558037180} \\
&\qquad\qquad
+ \frac{43R^{15}}{855803718}
+ \frac{19R^{16}}{2377232550}
+ \frac{R^{17}}{2139509295}
\Bigg).
\end{align*}

\subsubsection{Quadrupole--hexadecapole contribution, $f_{\mathrm{14}(2,4)}^{\mathrm K}$}

\begin{align*}
f_{\mathrm{14}(2,4)}^{\mathrm K}(R) &= \left[\phi_{(6;2,4)}(R)\right]^2 + \left[\phi_{(4;2,4)}(R)\right]^2  + \left[\phi_{(2;2,4)}(R)\right]^2 \\[8pt]
\phi_{(6;2,4)}(R)
&= 1 - e^{-2R} \Bigg(
1 + 2R + 2R^2 + \frac{4R^3}{3} + \frac{2R^4}{3}
+ \frac{4R^5}{15} + \frac{4R^6}{45}
+ \frac{8R^7}{315} \\
&\qquad\qquad
+ \frac{2R^8}{315} + \frac{4R^9}{2835}
+ \frac{4R^{10}}{14175} + \frac{8R^{11}}{155925}
+ \frac{4R^{12}}{467775}
+ \frac{25567R^{13}}{19450084500} \\
&\qquad\qquad
+ \frac{1807R^{14}}{9725042250}
+ \frac{23R^{15}}{992351250}
+ \frac{23R^{16}}{10419688125}
+ \frac{8R^{17}}{72937816875}
\Bigg), \\[8pt]
\phi_{(4;2,4)}(R)
&= -\frac{e^{-2R}}{\sqrt{7}} \Bigg(
\frac{17R^{11}}{252598500}
+ \frac{17R^{12}}{126299250}
+ \frac{29R^{13}}{240124500}
+ \frac{1811R^{14}}{29175126750} \\
&\qquad\qquad
+ \frac{278R^{15}}{14587563375}
+ \frac{26R^{16}}{8104201875}
+ \frac{16R^{17}}{72937816875}
\Bigg), \\[8pt]
\phi_{(2;2,4)}(R)
&= \frac{e^{-2R}}{\sqrt{770}} \Bigg(
\frac{R^9}{64800} + \frac{R^{10}}{32400}
+ \frac{281R^{11}}{10206000}
+ \frac{71R^{12}}{5103000}
+ \frac{13R^{13}}{3214890} \\
&\qquad\qquad
+ \frac{41R^{14}}{80372250}
- \frac{R^{15}}{17681895}
- \frac{356R^{16}}{6630710625}
- \frac{32R^{17}}{6630710625}
\Bigg).
\end{align*}

\subsubsection{Octupole--octupole contribution, $f_{\mathrm{14}(3,3)}^{\mathrm K}$}

\begin{align*}
f_{\mathrm{14}(3,3)}^{\mathrm K}(R) &= \left[\phi_{(6;3,3)}(R)\right]^2 + \left[\phi_{(4;3,3)}(R)\right]^2  + \left[\phi_{(2;3,3)}(R)\right]^2 + \left[\phi_{(0;3,3)}(R)\right]^2 \\[8pt]
\phi_{(6;3,3)}(R)
&= 1 - e^{-2R} \Bigg(
1 + 2R + 2R^2 + \frac{4R^3}{3} + \frac{2R^4}{3}
+ \frac{4R^5}{15} + \frac{4R^6}{45}
+ \frac{8R^7}{315} \\
&\qquad\qquad
+ \frac{2R^8}{315} + \frac{4R^9}{2835}
+ \frac{4R^{10}}{14175}
+ \frac{8R^{11}}{155925}
+ \frac{4R^{12}}{467775}
+ \frac{111361R^{13}}{84715923600} \\
&\qquad\qquad
+ \frac{7873R^{14}}{42357961800}
+ \frac{7379R^{15}}{317684713500}
+ \frac{59R^{16}}{26473726125}
+ \frac{R^{17}}{8824575375}
\Bigg), \\[8pt]
\phi_{(4;3,3)}(R)
&= -\frac{e^{-2R}}{\sqrt{6}} \Bigg(
\frac{29R^{11}}{488980800}
+ \frac{29R^{12}}{244490400}
+ \frac{557R^{13}}{5229378000}
+ \frac{1937R^{14}}{35298301500} \\
&\qquad\qquad
+ \frac{299R^{15}}{17649150750}
+ \frac{17R^{16}}{5883050250}
+ \frac{R^{17}}{4902541875}
\Bigg), \\[8pt]
\phi_{(2;3,3)}(R)
&= \frac{e^{-2R}}{\sqrt{11}} \Bigg(
\frac{193R^9}{127008000}
+ \frac{193R^{10}}{63504000}
+ \frac{67R^{11}}{24696000}
+ \frac{229R^{12}}{166698000}
+ \frac{281R^{13}}{700131600} \\
&\qquad\qquad
+ \frac{113R^{14}}{2187911250}
- \frac{191R^{15}}{36100535625}
- \frac{32R^{16}}{12033511875}
- \frac{R^{17}}{4011170625}
\Bigg), \\[8pt]
\phi_{(0;3,3)}(R)
&= -\frac{e^{-2R}}{\sqrt{33}} \Bigg(
\frac{389R^7}{22579200}
+ \frac{389R^8}{11289600}
+ \frac{487R^9}{16934400}
+ \frac{R^{10}}{86400}
+ \frac{R^{11}}{1058400}
- \frac{41R^{12}}{31752000} \\
&\qquad\qquad
- \frac{503R^{13}}{777924000}
- \frac{R^{14}}{8103375}
- \frac{R^{15}}{1750329000}
+ \frac{R^{16}}{291721500}
+ \frac{R^{17}}{2674113750}
\Bigg).
\end{align*}

\clearpage

\subsection{Radial dependence and transferability of Koide damping}
\label{subsec:radial-dep-and-transferability}

To examine the possible transferability of Koide's damping functions beyond hydrogen, we consider their dependence on the trial wavefunction used in the variational treatment of the atomic response.

As shown in Eqs.~\eqref{eq:koide_chi} and \eqref{eq:koide_phi}, the damping function depends on the atomic response through $g_l(k)$. The wavevector($k$) dependence of the response is described by the normalized function 
\begin{equation}
g_l(k)
=
\frac{
    \langle\Phi_l^m|\hat Q_l^m(k)|0\rangle
}{
    \langle\Phi_l^m|\hat Q_l^m|0\rangle
},
\label{eq:koide-normalized-response}
\end{equation}
where $|0\rangle$ and $|\Phi_l^m\rangle$ denote the isolated-atom ground state and trial response function, respectively, and $\hat Q_l^m(k)$ and $\hat Q_l^m$ are the spherical-wave and ordinary multipole operators. 

As a simple model for differences in response strength between atoms with different electron numbers, consider an overall rescaling of the trial response function. The normalization in Eq.~\eqref{eq:koide-normalized-response} removes any common multiplicative factor in the transition matrix elements. 
Consequently, the damping function is insensitive to such rescaling, providing a limited rationale for transferability between different atoms. However, it remains dependent on the spatial shape of the response.

To examine the sensitivity to radial extent, we consider the radial kernels in the two transition matrix elements of Eq.~\eqref{eq:koide-normalized-response}. After angular integration, their ratio can be written as 
\begin{equation}
    g_l(k)
    =
    \frac{
        \displaystyle
        \int_0^\infty \mathrm{d}r\,
        W_l(r)\,
        \underbrace{(2l+1)!!\,j_l(kr)}_{
            \text{spherical-wave radial kernel}}
    }{
        \displaystyle
        \int_0^\infty \mathrm{d}r\,
        W_l(r)\,
        \underbrace{r^l}_{
            \text{ordinary multipole radial kernel}}
    }.
    \label{eq:koide-radial-integrals}
\end{equation}
Here, $W_l(r)$ denotes the common radial transition weight, including the radial integration measure and the angular projection of the ground and trial response functions. 
Equation~\eqref{eq:koide-radial-integrals} is a ratio of integrals. The spherical-wave radial kernel after a small-$kr$ expansion gives 
\begin{equation}
    (2l+1)!!\,j_l(kr)
    =
    k^l r^l
    \left[
        1-\frac{k^2r^2}{2(2l+3)}
        +O\!\left((kr)^4\right)
    \right].
    \label{eq:koide-radial-kernel}
\end{equation}
Substitution into Eq.~\eqref{eq:koide-radial-integrals} makes the radial dependence of $g_l(k)$ explicit: 
\begin{equation}
    \frac{g_l(k)}{k^l}
    =
    1
    -
    \frac{k^2}{2(2l+3)}
    \frac{
        \displaystyle\int_0^\infty
        \mathrm{d}r\,W_l(r)r^{l+2}
    }{
        \displaystyle\int_0^\infty
        \mathrm{d}r\,W_l(r)r^l
    }
    +O(k^4).
    \label{eq:koide-radial-moment-expansion}
\end{equation}
The leading term is independent of $r$, while the first radial correction is of relative order $(kr)^2$. Thus, radial information first enters through a subleading correction involving a ratio of transition moments. When this correction is small, $g_l(k)\simeq k^l$, supporting weak sensitivity to radial extent in the long-wavelength regime.
\footnote{Koide's damping function is invariant in form under a uniform radial dilation of both atomic responses, provided the interatomic separation is scaled by the same factor. However, this property assumes identical scaling of both responses without changes in their spatial shapes, limiting its direct applicability to different atomic environments. Therefore we rather focus on examining the radial dependence here.}

The damping function nevertheless involves integration over all wavevectors, so the small-$kr$ (long-wavelength) expansion alone does not establish weak radial dependence throughout the damping region. 
The normalization of $g_l(k)$ and its universal leading long-wavelength behavior provide a qualitative motivation for applying the hydrogen-derived damping functions to other atomic environments. 
However, changes in the spatial structure and anisotropy of the atomic response may affect the damping behavior at finite separations. The transferability of Koide's damping functions to atoms in molecules must therefore be assessed through numerical benchmarks.
\vspace{6mm}

\subsection{Angular selection rules and the coincident-center limit}
\label{subsec:angular-selection-rules}

\subsubsection{Spherical-symmetry assumption}

Before examining the coincident-center limit, we clarify the spherical-symmetry assumption underlying Koide's multipole-pair expansion. As Koide notes in the conclusion, the general finite-separation expansion [Ref.~\cite{koide1976new}, Eq.~(22); reproduced as Supplementary Eq.~\eqref{eq:koide-energy-wavevector-polarizabilities}] applies to spherically symmetric atoms at arbitrary interatomic separations, independently of the subsequent specialization to hydrogen. For nonspherical atoms and molecules, Koide interprets the expansion as giving an orientationally averaged energy, rather than the orientation-dependent interaction.  Ref.~\cite{koide1976new} Eq.~(22) therefore cannot describe the orientation dependence of the interaction between nonspherical fragments. 

The spherical-symmetry assumption underlying Koide's derivation is implicit in Ref.~\cite{koide1976new} Eqs.~(15)--(16). Substituting the partial-wave expansion (i.e. spherical-wave expansion) of the charge operator [Ref.~\cite{koide1976new} Eq.~(13)] into the response function [Ref.~\cite{koide1976new} Eq.~(8)] generally produces response elements with two independent angular index pairs, $(l,m)$ and $(l',m')$. Before imposing spherical symmetry, their spectral representation takes the form
\begin{equation}
\alpha_{lm,l'm'}(k,k';iu)
=
2\sum_{\rho\ne0}
\frac{\omega_\rho}{\omega_\rho^2+u^2}
\langle0|\hat Q_l^m(k)^\dagger|\rho\rangle
\langle\rho|\hat Q_{l'}^{m'}(k')|0\rangle \,.
\end{equation}
For a rotationally invariant atomic Hamiltonian and a ground state with zero orbital angular momentum, the intermediate excited states $|\rho\rangle$ can be labeled $|\nu J_\rho M_\rho\rangle$, where $J_\rho$ and $M_\rho$ denote their orbital angular momentum and its projection, respectively, and $\nu$ denotes the remaining quantum numbers. Because $\hat Q_l^m(k)$ transforms as a spherical tensor operator of rank $l$, the Wigner--Eckart theorem implies that it connects the $J=0$ ground state only to intermediate states with $J_\rho=l$ and $M_\rho=m$. Similarly, $\hat Q_{l'}^{m'}(k')$ requires $J_\rho=l'$ and $M_\rho=m'$. Since both matrix elements involve the same intermediate state, their product vanishes unless $l=l'$ and $m=m'$. Furthermore, rotational invariance makes the excitation energies independent of $M_\rho$ and the reduced transition matrix elements independent of $m$. Consequently, the response reduces to
\begin{equation}
\alpha_{lm,l'm'}(k,k';iu) = \delta_{ll'}\delta_{mm'}\alpha_l(k,k';iu) \, ,
\end{equation}
where $\alpha_l(k,k';iu)$ is independent of $m$. Thus, Koide's Eq.~(16), which contains only a scalar response for each multipole rank, implicitly assumes spherical symmetry. This scalar-response reduction enables the angular integrations leading to Koide's Eq.~(22).

\subsubsection{Coincident-center limit}
We next examine the coincident-center limit, $R\to0$, of this scalar-response formulation. The small-$R$ behavior of each multipole-pair contribution is given by Ref.~\cite{koide1976new} Eq.~(24):
\begin{equation}
    \Delta E_{(l,L)}(R)
    =
    -A_{lL}R^{2|l-L|}
    +B_{lL}R^{2|l-L|+2}
    +\cdots
    \qquad \text{as } R\to 0 \, ,
    \label{eq:koide-small-R}
\end{equation}
where $A_{lL}$ and $B_{lL}$ are positive constants.

These powers of $R$ follow from the allowed angular-momentum couplings and the small-argument behavior of the spherical Bessel functions in Ref.~\cite{koide1976new} Eq.~(22), reproduced here for convenience:
\begin{equation}
\begin{aligned}
    \Delta E_{(l,L)}(R)
    ={}&
    -\sum_{\substack{
        J=|l-L|\\
        J+l+L=\mathrm{even}
    }}^{l+L}
    C_{lL}^{J}
    \left(\frac{2}{\pi}\right)^2
    \int_0^\infty dk
    \int_0^\infty dk'\,
    j_J(kR)j_J(k'R)
    \\
    &\qquad\times
    \frac{\hbar}{2\pi}
    \int_0^\infty du\,
    \alpha_l^A(k,k';iu)
    \alpha_L^B(k,k';iu).
\end{aligned}
\label{eq:koide-energy-wavevector-polarizabilities}
\end{equation}
For small arguments,
\begin{equation}
    j_J(x)
    =
    \frac{x^J}{(2J+1)!!}
    \left[
        1-\frac{x^2}{2(2J+3)}+O(x^4)
    \right].
\end{equation}
Here $J$ labels the angular-momentum channels obtained by coupling multipole ranks $l$ and $L$. The angular integrations permit only $|l-L|\leq J\leq l+L$ with $J+l+L$ even. Provided the corresponding wavevector moments converge, the product $j_J(kR)j_J(k'R)$ therefore contributes a leading term proportional to $R^{2J}$ and a correction of order $R^{2J+2}$. The smallest allowed value, $J=|l-L|$, determines the leading powers in Eq.~\eqref{eq:koide-small-R}.

Consequently, equal-rank couplings ($l=L$), including dipole--dipole $(1,1)$ and quadrupole--quadrupole $(2,2)$, approach finite negative values. Unequal-rank couplings ($l\ne L$) vanish: dipole--quadrupole $(1,2)$ and dipole--octupole $(1,3)$ contributions, for example, scale as $R^2$ and $R^4$, respectively.

This limiting behavior also follows from the rotational symmetry of the Coulomb kernel at coincident centers. With $\bm{R}$ directed from nucleus $A$ to nucleus $B$, define
\begin{equation}
K_{\bm{R}}(\bm{r}_1,\bm{r}_{1'})
=
\frac{1}{|\bm{R}+\bm{r}_{1'}-\bm{r}_1|}.
\end{equation}
At $R=0$, both multipole expansions share a common origin, and the kernel is invariant under simultaneous rotation of the two electronic coordinates, 
\begin{equation}
\begin{aligned}
K_{\bm{0}}(\mathsf{Q}\bm{r}_1,\mathsf{Q}\bm{r}_{1'})
&=
\frac{1}{|\mathsf{Q}(\bm{r}_{1'}-\bm{r}_1)|} 
= \frac{1}{|\bm{r}_{1'}-\bm{r}_1|}
= K_{\bm{0}}(\bm{r}_1,\bm{r}_{1'}),
\end{aligned}
\end{equation}
where $\mathsf{Q}$ is any rotation matrix. At finite separation, rotational invariance instead requires rotating the interatomic displacement together with the electronic coordinates,
\begin{equation}
K_{\mathsf{Q}\bm{R}}
(\mathsf{Q}\bm{r}_1,\mathsf{Q}\bm{r}_{1'})
=
K_{\bm{R}}(\bm{r}_1,\bm{r}_{1'}).
\end{equation}

The resulting angular selection rule is explicit in the spherical-harmonic expansion of the coincident-center kernel, 
\begin{equation}
K_{\bm{0}}(\bm{r}_1,\bm{r}_{1'})
=
4\pi\sum_{\lambda=0}^{\infty}
\frac{1}{2\lambda+1}
\frac{r_<^\lambda}{r_>^{\lambda+1}}
\sum_{\mu=-\lambda}^{\lambda}
Y_{\lambda\mu}(\hat{\bm{r}}_1)
Y_{\lambda\mu}^{*}(\hat{\bm{r}}_{1'}),
\end{equation}
where $r_<=\min(r_1,r_{1'})$ and $r_>=\max(r_1,r_{1'})$.
Orthogonality of the spherical harmonics gives 
\begin{equation}
\begin{aligned}
&\int \mathrm{d}\Omega_1\,\mathrm{d}\Omega_{1'}\,
Y_{lm}^{*}(\hat{\bm{r}}_1)
K_{\bm{0}}(\bm{r}_1,\bm{r}_{1'})
Y_{LM}(\hat{\bm{r}}_{1'}) 
= \frac{4\pi}{2l+1}
\frac{r_<^l}{r_>^{l+1}}
\delta_{lL}\delta_{mM},
\end{aligned}
\end{equation}
where $\Omega_1$ and $\Omega_{1'}$ denote the angular coordinates of the two electrons. At coincident centers, contributions from unequal multipole ranks therefore cancel upon angular integration, whereas allowed equal-rank couplings survive and yield attractive second-order dispersion contributions.
\vspace{10mm}

\subsection{Variational construction and exact static response of hydrogen}
\label{subsec:Koide variational principle}

Koide rewrites each contribution to the partial-wave expansion in terms of wavevector-dependent atomic polarizabilities (Ref.~\cite{koide1976new}, Eq.~22):
\begin{equation}
\begin{aligned}
    \Delta E_{(l,L)}(R)
    ={}&
    -\sum_{\substack{
        J=|l-L|\\
        J+l+L=\mathrm{even}
    }}^{l+L}
    C_{lL}^{J}
    \left(\frac{2}{\pi}\right)^2
    \int_0^\infty dk
    \int_0^\infty dk'\,
    j_J(kR)j_J(k'R)
    \\
    &\qquad\times
    \frac{\hbar}{2\pi}
    \int_0^\infty du\,
    \alpha_l^A(k,k';iu)
    \alpha_L^B(k,k';iu).
\end{aligned}
    \tag{\ref{eq:koide-energy-wavevector-polarizabilities}}
\end{equation}
Here, $\alpha_l^A(k,k';iu)$ and $\alpha_L^B(k,k';iu)$ are the spherical-wave polarizabilities of the isolated atoms evaluated at imaginary frequency, and $C_{lL}^{J}$ are the angular coupling coefficients defined above. This expression follows from the Fourier and partial-wave expansions of the interatomic Coulomb interaction, before any variational approximation is introduced.

Koide does not minimize the second-order pair-energy functional directly. Instead, the paper first evaluates the individual atomic polarizabilities using the variation--perturbation method of Karplus and Kolker, which extends the Hylleraas variational treatment of second-order perturbation theory to frequency-dependent response. 
In this approach, a trial function representing the first-order correction to each atomic ground state is determined variationally and used to construct the corresponding polarizability. These polarizabilities are then inserted into Eq.~\eqref{eq:koide-energy-wavevector-polarizabilities} to obtain the dispersion energy. 
We show below that, for Koide's fixed spatial trial functions, this procedure yields the same energy as minimizing the second-order pair-energy functional in the corresponding product trial space.

\subsubsection{Karplus--Kolker variational principle}
\label{subsubsec:Karplus-Kolker}

Koide evaluates the wavevector-dependent atomic polarizabilities using the Karplus--Kolker variational principle [Ref.~\cite{koide1976new}, Eqs.~(18)--(20)]. Although the minimum principle is stated for real nonnegative frequency shifts, the dispersion energy requires polarizabilities at imaginary frequencies. The original derivation does not explicitly explain how the variationally constructed response is extended to these frequencies. We therefore examine the connection between the variational principle and the underlying response equation, and show how the latter can be continued to complex frequencies. 

The perturbation used to determine an isolated atom's polarizability is a weak external electric potential. This potential serves as a probe of the atomic response. For an ordinary dipole polarizability, this is a spatially uniform electric field. For Koide's wavevector-dependent polarizabilities, its spatial dependence is described by the spherical-wave multipole operators $\hat Q_l^m(k)$.

To explain the frequency dependence, consider a Hermitian component $\hat Q(k)$ of these operators, corresponding to a real spherical harmonic. Let $\hat H_0|0\rangle=E_0|0\rangle$, where $|0\rangle$ is a normalized, nondegenerate atomic ground state, and apply the perturbation 
\begin{equation}
    \hat V(t)
    =
    -F\hat{\tilde Q}(k)\cos(\omega t),
    \qquad
    \hat{\tilde Q}(k)
    =
    \hat Q(k)-\langle0|\hat Q(k)|0\rangle\hat I.
    \label{eq:atomic-oscillating-perturbation}
\end{equation}
Here, $F$ is the perturbation amplitude. Subtracting the ground-state expectation value changes only the overall phase of the wavefunction and does not affect the polarizability. For a spherical ground state and $l\geq1$, this expectation value already vanishes. 

Because the perturbation contains both $e^{i\omega t}$ and $e^{-i\omega t}$, we seek an off-resonant first-order response with the same two frequency components: 
\begin{equation}
    |\Psi(t)\rangle
    =
    e^{-iE_0t/\hbar}
    \left\{
        |0\rangle
        +
        \frac{F}{2}
        \left[
            e^{i\omega t}|\Phi_+(k,\omega)\rangle
            +
            e^{-i\omega t}|\Phi_-(k,\omega)\rangle
        \right]
    \right\}
    +O(F^2),
    \label{eq:atomic-driven-wavefunction}
\end{equation}
with $\langle0|\Phi_\pm(k,\omega)\rangle=0$. Substitution into the time-dependent Schr\"odinger equation and collection of terms linear in $F$ gives 
\begin{equation}
    (\hat H_0-E_0\pm\hbar\omega)
    |\Phi_\pm(k,\omega)\rangle
    =
    \hat P_\perp\hat Q(k)|0\rangle,
    \qquad
    \hat P_\perp=1-|0\rangle\langle0|.
    \label{eq:atomic-frequency-response-equations}
\end{equation}
The frequency shifts arise because 
$i\hbar\partial_t e^{\pm i\omega t}=\mp\hbar\omega e^{\pm i\omega t}$;
moving these terms to the Hamiltonian side produces the shifts $\pm\hbar\omega$. The projector removes the ground-state component of
the source.

For real $\omega\geq0$, the positive-frequency branch of Eq.~\eqref{eq:atomic-frequency-response-equations} can equivalently be formulated as a variational minimization. Returning to Koide's complex spherical-harmonic notation, define $\hat A_\omega=\hat H_0-E_0+\hbar\omega$ and $|b\rangle=\hat P_\perp\hat Q_l^m(k)|0\rangle$,
so that the exact correction satisfies $\hat A_\omega|\Phi_+\rangle=|b\rangle$. 
For real $\omega\geq0$, $\hat A_\omega$ is positive on the subspace orthogonal to the ground state. Consequently, the error in any trial function $|\Phi\rangle$ can be measured by the nonnegative
quantity $\langle\Phi-\Phi_+|\hat A_\omega|\Phi-\Phi_+\rangle$. 
Expanding the error measure gives 
\begin{equation}
\begin{aligned}
    &\langle\Phi-\Phi_+|
        \hat A_\omega
    |\Phi-\Phi_+\rangle
    \\
    &\quad=
    \langle\Phi|\hat A_\omega|\Phi\rangle
    -2\operatorname{Re}
        \langle\Phi|\hat A_\omega|\Phi_+\rangle
    +\langle\Phi_+|\hat A_\omega|\Phi_+\rangle
    \\
    &\quad=
    \underbrace{
        \langle\Phi|\hat A_\omega|\Phi\rangle
        -2\operatorname{Re}\langle\Phi|b\rangle
    }_{\displaystyle J_\omega[\Phi]}
    +
    \underbrace{
        \langle\Phi_+|\hat A_\omega|\Phi_+\rangle
    }_{\displaystyle -J_\omega[\Phi_+]
       \;\text{(independent of $\Phi$)}}.
\end{aligned}
\label{eq:koide-response-functional}
\end{equation}
The identification of the last term follows from 
\begin{equation}
\begin{aligned}
    J_\omega[\Phi_+]
    &=
    \langle\Phi_+|\hat A_\omega|\Phi_+\rangle
    -2\operatorname{Re}
    \underbrace{
        \langle\Phi_+|b\rangle
    }_{\displaystyle
        \langle\Phi_+|\hat A_\omega|\Phi_+\rangle
        \,\in\,\mathbb{R}}
    =-\langle\Phi_+|\hat A_\omega|\Phi_+\rangle.
\end{aligned}
\end{equation}
Therefore, 
\begin{equation}
    J_\omega[\Phi]-J_\omega[\Phi_+]
    =
    \langle\Phi-\Phi_+|
        \hat A_\omega
    |\Phi-\Phi_+\rangle
    \geq0.
    \label{eq:koide-response-minimum}
\end{equation}
Since the constant term, $-J_\omega[\Phi_+]$, is independent of the trial function, minimizing $J_\omega[\Phi]$ is equivalent to minimizing the error measure, whose minimum is attained at the exact response $|\Phi\rangle=|\Phi_+\rangle$. This is the variational formulation used in the Karplus--Kolker method: it reformulates the response equation without introducing an approximation. An approximation enters only when the minimization is restricted to a chosen space of trial functions. 
For real $\omega\geq0$, the optimized trial function minimizes the $\hat A_\omega$-weighted error in Eq.~\eqref{eq:koide-response-minimum} within that space. This minimum property is established for positive real frequency shifts; it is not a minimum-error guarantee at analytically continued complex frequencies.

Writing the source terms [defined in Eq.~\eqref{eq:koide-response-functional}] explicitly, the same functional takes the form
\begin{equation}
    J_\omega[\Phi]
    =
    \langle\Phi|
        \hat H_0-E_0+\hbar\omega
    |\Phi\rangle
    -
    \langle0|[\hat Q_l^m(k)]^\dagger|\Phi\rangle
    -
    \langle\Phi|\hat Q_l^m(k)|0\rangle,
    \label{eq:koide-response-functional-explicit}
\end{equation}
subject to $\langle0|\Phi\rangle=0$, with real $\omega\geq0$. This is Koide's Eq.~(20). For an allowed variation $|\delta\Phi\rangle$ orthogonal to $|0\rangle$, 
\begin{equation}
    \delta J_\omega
    =
    2\operatorname{Re}
    \left\langle\delta\Phi\left|
        \left( (\hat H_0-E_0+\hbar\omega)|\Phi\rangle
        -\hat Q_l^m(k)|0\rangle \right)
    \right.\right\rangle.
\end{equation}
Requiring this variation to vanish for every allowed $|\delta\Phi\rangle$ yields 
\begin{equation}
    (\hat H_0-E_0+\hbar\omega)
    |\Phi_l^m(k,\omega)\rangle
    =
    \hat P_\perp\hat Q_l^m(k)|0\rangle.
    \label{eq:koide-dynamic-response-equation}
\end{equation}
This is precisely the $+\omega$ response equation in Eq.~\eqref{eq:atomic-frequency-response-equations}. Because $\hat H_0-E_0+\hbar\omega$ is positive on the ground-state-orthogonal subspace, its stationary solution minimizes $J_\omega$.

Expanding this minimizing function in eigenstates of $\hat H_0$ gives Koide's Eq.~(18), 
\begin{equation}
    |\Phi_l^m(k,\omega)\rangle
    =
    \sum_{p\ne0}
    \frac{
        |p\rangle\langle p|\hat Q_l^m(k)|0\rangle
    }{
        E_p-E_0+\hbar\omega
    }.
    \label{eq:atomic-frequency-response-spectral}
\end{equation}
The spectral sum includes discrete and continuum states. The variational formulation allows this function to be approximated without explicitly summing over the full excitation spectrum.

Combining the responses at opposite frequency shifts gives the wavevector-dependent polarizability [Ref.~\cite{koide1976new}, Eq.~(19)],
\begin{equation}
    \alpha_l(k,k';\omega)
    =
    \langle0|[\hat Q_l^m(k)]^\dagger
    \left[
        |\Phi_l^m(k',\omega)\rangle
        +
        |\Phi_l^m(k',-\omega)\rangle
    \right].
    \label{eq:atomic-probe-polarizability}
\end{equation}
Here, $k'$ specifies the applied perturbation and $k$ specifies the multipole observable whose response is measured. Koide's dispersion expression requires this polarizability at imaginary frequencies, motivating the continuation of the response functions beyond real frequency shifts.
\vspace{6pt}
\noindent\rule{3cm}{1pt}
\vspace{6pt}

We now examine the continuation to complex frequencies. Although the Karplus--Kolker minimum principle only applies to real nonnegative frequency shifts, the corresponding projected response equation can be extended to complex shifts. To demonstrate this distinction, introduce a complex energy shift $z$ and write
\begin{equation}
    (\hat H_0-E_0+z)|\Phi(z)\rangle=|b\rangle.
\end{equation}
Choose a fixed trial space spanned by functions
$|t_j\rangle$ orthogonal to $|0\rangle$, and write
\begin{equation}
    |\Phi_{\mathrm{trial}}(z)\rangle
    =
    \sum_j c_j(z)|t_j\rangle.
\end{equation}
Projection of the response equation onto this space gives 
\begin{equation}
    \sum_j (A_{ij}+zS_{ij})c_j(z)=b_i,
    \qquad
    \begin{aligned}
        A_{ij}&=\langle t_i|\hat H_0-E_0|t_j\rangle,\\
        S_{ij}&=\langle t_i|t_j\rangle,\\
        b_i&=\langle t_i|b\rangle.
    \end{aligned}
    \label{eq:koide-projected-response}
\end{equation}
For $z=\hbar\omega\geq0$, these are precisely the stationarity equations obtained by minimizing $J_\omega$ in the trial space. Their solution, 
\begin{equation}
    \mathbf c(z)
    =
    (\mathbf A+z\mathbf S)^{-1}\mathbf b,
\end{equation}
also solves the projected response equation at other values of $z$, wherever the matrix is invertible. In particular, $z=-\hbar\omega$ gives the other frequency branch, and $z=\pm i\hbar u$ gives the branches needed at imaginary frequency. 

Analytic continuation therefore extends the variationally determined response to complex frequencies while preserving the projected response equation. In particular, the residual remains orthogonal to the fixed trial space,
\begin{equation}
    \langle t_i|
    \left[
        (\hat H_0-E_0+z)|\Phi_{\mathrm{trial}}(z)\rangle
        -|b\rangle
    \right]
    =0.
\end{equation}
The response also remains orthogonal to the ground state because the trial space is fixed. However, for nonreal $z$, the shifted operator is no longer Hermitian, so the minimum principle established for real positive frequency shifts no longer applies. The continued solution is thus defined by the projected response equation, rather than by minimization, and its accuracy depends on the chosen trial space.

\subsubsection{Hydrogen's exact static response as a
variational trial function}
\label{subsubsec:Koide hydrogen solution}

The accuracy of a restricted variational calculation depends on the quality of its trial functions. Koide's choice for hydrogen is particularly useful because it retains the exact spatial form of the
static multipole response. Specifically, Koide approximates the wavevector- and frequency-dependent response using the trial form 
\begin{equation}
    |\Phi_l^m(k,\omega)\rangle
    \approx
    |\Phi_{l,\mathrm{trial}}^m(k,\omega)\rangle
    =
    \lambda_l(k,\omega)|\Phi_l^m\rangle,
    \label{eq:koide-fixed-shape-response}
\end{equation}
where $|\Phi_l^m\rangle$ is a fixed spatial function and $\lambda_l(k,\omega)$ is determined variationally for each wavevector and frequency. The fixed function is the exact response to an ordinary static multipole perturbation, whereas the amplitude accounts approximately for the wavevector and frequency dependence of the spherical-wave response. For a spherical atom, this amplitude is independent of $m$. 

We first specify the fixed spatial function. For $l\geq1$, define 
\begin{equation}
    |\Phi_l^m\rangle
    =
    \sum_{p\ne0}
    \frac{
        |p\rangle\langle p|\hat Q_l^m|0\rangle
    }{E_p-E_0},
    \label{eq:koide-static-response}
\end{equation}
where $\hat Q_l^m$ is the ordinary multipole operator, whose radial dependence is proportional to $r^l$. Equivalently, this function satisfies 
\begin{equation}
    (\hat H_0-E_0)|\Phi_l^m\rangle
    =
    \hat Q_l^m|0\rangle,
    \qquad
    \langle0|\Phi_l^m\rangle=0.
    \label{eq:koide-static-response-equation}
\end{equation}
The projector is unnecessary here because $\langle0|\hat Q_l^m|0\rangle=0$ for the hydrogen $1s$ ground state and $l\geq1$. In atomic units, with the electronic multipole convention $\hat Q_l^m=-(4\pi/(2l+1))^{1/2}r^l Y_l^m(\hat{\mathbf r})$, the analytical solution is 
\begin{equation}
    \Phi_l^m(\mathbf r)
    =
    -\left(\frac{4\pi}{2l+1}\right)^{1/2}
    Y_l^m(\hat{\mathbf r})\,r^l
    \left(
        \frac{r}{l+1}+\frac{1}{l}
    \right)
    \psi_{1s}(\mathbf r),
    \qquad
    \psi_{1s}(\mathbf r)=\frac{e^{-r}}{\sqrt{\pi}},
    \label{eq:koide-hydrogen-response}
\end{equation}
where $r$ is expressed in Bohr. This solution has the spatial form of Koide's trial function, with its scale differing by a factor of $1/\sqrt{\pi}$ from Ref.~\cite{koide1976new} Eq.~(30) so that it satisfies Eq.~\eqref{eq:koide-static-response-equation}. We emphasize that the utility of this trial function lies in its exact representation of the infinite spectral sum in Eq.~\eqref{eq:koide-static-response}, which includes both discrete and continuum excited
states of hydrogen. Direct numerical evaluation of this sum is complicated by the continuum contribution, whereas the analytical solution of the static response equation incorporates the full excitation spectrum implicitly and exactly. The corresponding static multipole polarizability is therefore also recovered exactly: 
\begin{equation}
    \alpha_l(0)
    =
    2\langle0|(\hat Q_l^m)^\dagger|\Phi_l^m\rangle.
\end{equation}

The response required for the spherical-wave polarizability, however, satisfies 
\begin{equation}
    (\hat H_0-E_0+\hbar\omega)
    |\Phi_l^m(k,\omega)\rangle
    =
    \hat P_\perp\hat Q_l^m(k)|0\rangle,
\end{equation}
as established in Eq.~\eqref{eq:koide-dynamic-response-equation}.
Here, $\hat Q_l^m(k)$ is the spherical-wave multipole operator, whose radial dependence contains $j_l(kr)$ rather than $r^l$. The exactness of the ordinary static response does not imply that this fixed shape is exact for a finite-wavevector perturbation or at nonzero frequency. Thus, the ordinary multipole operator determines the fixed trial shape, while the spherical-wave operator and frequency determine its variational amplitude. 

To determine $\lambda_l(k,\omega)$ explicitly, we use atomic units throughout the remainder of this subsection and define 
\begin{equation}
\begin{aligned}
    N_l&=\langle\Phi_l^m|\Phi_l^m\rangle,
    \\
    D_l&=
    \langle\Phi_l^m|(\hat H_0-E_0)|\Phi_l^m\rangle
    =
    \langle\Phi_l^m|\hat Q_l^m|0\rangle,
    \\
    q_l(k)&=
    \langle\Phi_l^m|\hat Q_l^m(k)|0\rangle.
\end{aligned}
\end{equation}
The second equality in the definition of $D_l$ follows from Eq.~\eqref{eq:koide-static-response-equation}. Here, $N_l$ is the squared norm of the fixed trial function, $D_l$ is its excitation-energy quadratic form, and $q_l(k)$ describes its coupling to the spherical-wave perturbation. 

Substitution of the trial form into $J_\omega$ (Eq.~\eqref{eq:koide-response-functional-explicit}) gives 
\begin{equation}
    J_\omega[\lambda_l\Phi_l^m]
    =
    |\lambda_l|^2(D_l+\omega N_l)
    -
    2\operatorname{Re}\!\left[\lambda_l^*q_l(k)\right].
\end{equation}
For real $\omega\geq0$, minimization yields 
\begin{equation}
    \lambda_l(k,\omega)
    =
    \frac{q_l(k)}{D_l+\omega N_l}
    =
    \frac{
        \langle\Phi_l^m|\hat Q_l^m(k)|0\rangle
    }{
        \langle\Phi_l^m|\hat Q_l^m|0\rangle
        +\omega\langle\Phi_l^m|\Phi_l^m\rangle
    }.
    \label{eq:koide-variational-amplitude}
\end{equation}
For the ordinary multipole perturbation at zero frequency, the numerator is instead $D_l$, so the optimized amplitude is unity and the exact static response is recovered.

The other frequency branch follows by replacing $\omega$ with $-\omega$ in the projected response equation. Substituting the trial responses $|\Phi_{l,\mathrm{trial}}^m(k',\pm\omega)\rangle = \lambda_l(k',\pm\omega)|\Phi_l^m\rangle$, with the amplitudes from Eq.~\eqref{eq:koide-variational-amplitude}, into Eq.~\eqref{eq:atomic-probe-polarizability} and analytically continuing to $\omega=iu$ gives the approximate factorized polarizability [Ref.~\cite{koide1976new} Eq.~(32)], 
\begin{equation}
    \alpha_l(k,k';iu)
    \simeq
    \frac{2\omega_l a_l}{\omega_l^2+u^2}
    g_l(k)g_l(k'),
\label{eq:koide-factorized-response}
\end{equation}
with 
\begin{equation}
    \omega_l
    =\frac{D_l}{N_l}  
    =\frac{\langle\Phi_l^m|(\hat H_0-E_0)|\Phi_l^m\rangle}{\langle\Phi_l^m|\Phi_l^m\rangle} ,
    \qquad
    a_l
    =\frac{
        |D_l|^2
    }{N_l}
    =\frac{
        |\langle\Phi_l^m|\hat Q_l^m|0\rangle|^2
    }{\langle\Phi_l^m|\Phi_l^m\rangle}.
\end{equation}
The effective excitation frequency $\omega_l$ is therefore the expectation value of $\hat H_0-E_0$ in the unit-normalized trial function. 

This construction uses hydrogen's exact ordinary static multipole response as a fixed spatial trial function, while approximating the wavevector- and frequency-dependent response by varying only its amplitude. It consequently retains one effective excitation frequency for each multipole rank, whereas the exact dynamic response contains the full excitation spectrum. It is analogous in spirit to an Uns\"old average-excitation-energy approximation, but the effective frequency is determined by the variational trial function rather than by directly replacing the spectral denominators and applying closure.

\subsubsection{Equivalence to a restricted pair-energy
minimization}
\label{subsubsec:koide-pair-variational-interpretation}

The connection to a pair-energy variational principle follows from the use of the same fixed spatial trial functions throughout the atomic response calculation. The fixed spatial trial functions have their scale set by the static-response equation, but do not generally have unit norm. For convenience in constructing the pair trial space,
we therefore introduce the unit-normalized functions 
\begin{equation}
    |u_{lm}^{A}\rangle
    =
    \frac{|\Phi_l^{m,A}\rangle}{\sqrt{N_l^A}},
    \qquad
    |u_{LM}^{B}\rangle
    =
    \frac{|\Phi_L^{M,B}\rangle}{\sqrt{N_L^B}}.
\end{equation}
For spherical atoms, angular orthogonality makes the matrix of $\hat H_A-E_0^A$ diagonal in the chosen trial basis, which contains one spatial function per angular channel: 
\begin{equation}
    \langle u_{lm}^A|
        \hat H_A-E_0^A
    |u_{l'm'}^A\rangle
    =
    \delta_{ll'}\delta_{mm'}\,\omega_l^A.
\end{equation}
The diagonal elements $\omega_l^A$ are the excitation-energy expectation values in these normalized trial functions in atomic units; the same construction applies to atom $B$. For convenience, we define $\hat A_A=\hat H_A-E_0^A$ and $\hat A_B=\hat H_B-E_0^B$.  

Consider a pair trial correction in the product space, 
\begin{equation}
    |\Psi_{\mathrm{trial}}^{(1)}\rangle
    =
    \sum_{lm,LM}
    c_{lm,LM}|u_{lm}^A u_{LM}^B\rangle,
\end{equation}
where the sum runs over the retained channels. For the hydrogenic functions above, these have $l,L\geq1$. Define the interaction matrix elements 
\begin{equation}
    v_{lm,LM}(R)
    =
    \langle u_{lm}^A u_{LM}^B|
    \hat V_{AB}(R)|0_A0_B\rangle.
\end{equation}
The pair Hylleraas functional is then 
\begin{equation}
\begin{aligned}
    \mathcal H_{AB}[\Psi_{\mathrm{trial}}^{(1)}]
    &=
    \langle\Psi_{\mathrm{trial}}^{(1)}|
        \hat A_A+\hat A_B
    |\Psi_{\mathrm{trial}}^{(1)}\rangle
    +
    2\operatorname{Re}
    \langle\Psi_{\mathrm{trial}}^{(1)}|
        \hat V_{AB}|0_A0_B\rangle
    \\
    &=
    \sum_{lm,LM}
    \left[
        (\omega_l^A+\omega_L^B)|c_{lm,LM}|^2
        +
        2\operatorname{Re}
        \left(c_{lm,LM}^*v_{lm,LM}(R)\right)
    \right].
\end{aligned}
\end{equation}
Minimization over the pair amplitudes gives 
\begin{equation}
    c_{lm,LM}
    =
    -\frac{v_{lm,LM}(R)}{\omega_l^A+\omega_L^B}.
\end{equation}
At the optimized amplitudes, the Hylleraas functional reduces to the usual perturbation-theory expression: 
\begin{equation}
    E_{\mathrm{disp,trial}}^{(2)}(R)
    =
    \mathcal H_{AB}[\Psi_{\mathrm{trial,opt}}^{(1)}]
    =
    \langle0_A0_B|\hat V_{AB}(R)|
    \Psi_{\mathrm{trial,opt}}^{(1)}\rangle
    =
    -\sum_{lm,LM}
    \frac{|v_{lm,LM}(R)|^2}
    {\omega_l^A+\omega_L^B}.
\label{eq:koide-pair-variational-energy}
\end{equation}

To show explicitly that the atomic-polarizability construction gives the same energy, introduce the abbreviated channel labels $i=(l,m)$ and $j=(L,M)$, with $\omega_i^A\equiv\omega_l^A$ and $\omega_j^B\equiv\omega_L^B$. For this derivation, we use real spherical harmonics and real trial functions, which can be chosen for the spherical atoms considered here. This basis change does not alter the trial spaces or the resulting energy.

Write the interatomic interaction in the separable form
\begin{equation}
    \hat V_{AB}(R)
    =
    \sum_{\mu\nu}
    T_{\mu\nu}(R)\,
    \hat Q_\mu^A\hat Q_\nu^B.
\label{eq:koide-separable-interaction}
\end{equation}
Here, $\hat Q_\mu^A$ and $\hat Q_\nu^B$ are Hermitian spherical-wave multipole operators in the real spherical-harmonic basis. The labels $\mu$ and $\nu$ include both angular indices and wavevector ($k$) magnitudes, and the sums denote the corresponding sums and integrations. The coefficients $T_{\mu\nu}(R)$ contain the Coulomb and geometrical factors of the partial-wave expansion.

Define the atomic transition matrix elements 
\begin{equation}
    d_{i\mu}^A
    =
    \langle u_i^A|\hat Q_\mu^A|0_A\rangle,
    \qquad
    d_{j\nu}^B
    =
    \langle u_j^B|\hat Q_\nu^B|0_B\rangle.
\end{equation}
The pair interaction matrix elements introduced above can then be written as 
\begin{equation}
    v_{ij}(R)
    =
    \sum_{\mu\nu}
    T_{\mu\nu}(R)\,d_{i\mu}^A d_{j\nu}^B.
    \label{eq:koide-pair-transition-factorization}
\end{equation}

Within the same fixed atomic trial space, the response to $\hat Q_{\mu'}^A$ at imaginary frequency has the two branches 
\begin{equation}
    |\Phi_{\mu',\pm}^{A,\mathrm{trial}}(iu)\rangle
    =
    \sum_i
    \frac{d_{i\mu'}^A}{\omega_i^A\pm iu}
    |u_i^A\rangle.
\end{equation}
Combining these branches gives the trial-space polarizability 
\begin{equation}
\begin{aligned}
    \alpha_{\mu\mu'}^{A,\mathrm{trial}}(iu)
    &=
    \langle0_A|\hat Q_\mu^A
    \left[
        |\Phi_{\mu',+}^{A,\mathrm{trial}}(iu)\rangle
        +
        |\Phi_{\mu',-}^{A,\mathrm{trial}}(iu)\rangle
    \right]
    \\
    &=
    \sum_i
    (d_{i\mu}^A)^*d_{i\mu'}^A
    \underbrace{
        \left[
            \frac{1}{\omega_i^A+iu}
            +
            \frac{1}{\omega_i^A-iu}
        \right]
    }_{\displaystyle
        \frac{2\omega_i^A}{(\omega_i^A)^2+u^2}}.
\end{aligned}
\label{eq:koide-projected-polarizability}
\end{equation}
An analogous expression holds for atom $B$. Thus, these polarizabilities are obtained by solving the atomic response equations within the chosen trial spaces. The complex conjugates are retained to make the matrix-element contractions explicit, although the transition matrix elements are real in the basis chosen here. 

Before angular reduction, the polarizability expression for the dispersion energy has the form 
\begin{equation}
\begin{aligned}
    E_{\mathrm{disp,trial}}^{(2)}(R)
    =
    -\frac{1}{2\pi}\int_0^\infty du
    \sum_{\mu\nu\mu'\nu'}
    &T_{\mu\nu}^*(R)T_{\mu'\nu'}(R)
    \alpha_{\mu\mu'}^{A,\mathrm{trial}}(iu)
    \alpha_{\nu\nu'}^{B,\mathrm{trial}}(iu).
\end{aligned}
\label{eq:koide-polarizability-contraction}
\end{equation}
This is the unreduced form of Eq.~\eqref{eq:koide-energy-wavevector-polarizabilities}, with $\hbar=1$ in atomic units. Substituting Eq.~\eqref{eq:koide-projected-polarizability} and collecting the transition matrix elements gives 
\begin{equation}
\begin{aligned}
    E_{\mathrm{disp,trial}}^{(2)}(R)
    ={}&
    -\sum_{ij}
    \underbrace{
        \left|
            \sum_{\mu\nu}
            T_{\mu\nu}(R)\,
            d_{i\mu}^A d_{j\nu}^B
        \right|^2
    }_{\displaystyle |v_{ij}(R)|^2}
    \times
    \underbrace{
        \frac{1}{2\pi}
        \int_0^\infty
        \frac{2\omega_i^A}{(\omega_i^A)^2+u^2}
        \frac{2\omega_j^B}{(\omega_j^B)^2+u^2}
        \,du
    }_{\displaystyle
        \frac{1}{\omega_i^A+\omega_j^B}}
    \\
    ={}&
    -\sum_{ij}
    \frac{|v_{ij}(R)|^2}
    {\omega_i^A+\omega_j^B}.
\end{aligned}
\end{equation}
The frequency integral therefore produces the same pair excitation-energy denominator as the pair minimization, while the spatial and angular contractions produce the same squared interaction matrix elements. In Koide's partial-wave representation, these contractions are expressed through the angular coupling coefficients and wavevector integrals; their angular reduction yields the squared spatial integrals appearing in Ref.~\cite{koide1976new} Eq.~(33) [Supplementary Eq.~\eqref{eq:Koide_E_lL}].

Thus, although Koide optimizes the individual atomic trial amplitudes rather than the pair wavefunction, the consistent fixed-subspace construction yields the minimum of the pair functional in the corresponding product space. This equivalence requires the same fixed spatial trial functions, excitation-energy matrix elements, and interaction operator in both constructions; it is not a general property of independently approximated atomic polarizabilities. 

Restricting the pair trial space gives an energy no lower than the exact minimum over the full dispersion-response space: 
\begin{equation}
    0 \geq
    E_{\mathrm{disp,trial}}^{(2)}
    \geq
    E_{\mathrm{disp,exact}}^{(2)}
    \, .
    \label{eq:dispersion-variational-bound}
\end{equation}
The full dispersion-response space contains simultaneous excitations of both fragments from their isolated ground states. The exact second-order dispersion energy is nonpositive because all excitation-energy denominators in Eq.~\eqref{eq:koide-expansion} are positive for nondegenerate ground-state fragments. The optimized restricted estimate is therefore no more negative, and no larger in magnitude, than the exact second-order dispersion energy. This statement concerns only the direct second-order dispersion contribution, and does not generally extend to excited-state interactions, nonadditive three-body dispersion, or exchange-dispersion corrections.

Moreover, because Koide's analytical damping functions are constructed using the hydrogen ground state and its exact static multipole response as the spatial trial function, their transferability to atoms-in-molecules is expected to be limited to ground-state applications.
\vspace{6mm}

\subsection{Hydrogen--hydrogen benchmarks: Koide and Tang--Toennies damping}
\label{subsec:H-H benchmarks}

\begin{figure}[H]
\centering
\includegraphics[width=90mm]{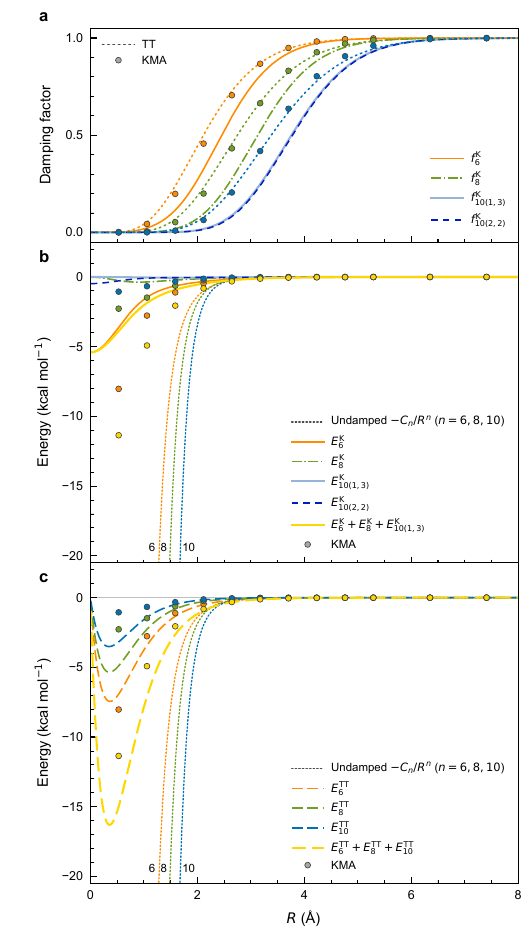}
\caption{\textbf{Koide and Tang--Toennies damping for the hydrogen dimer.}
Comparison of analytical damping models with the KMA numerical reference\cite{koide1981second} for two ground-state hydrogen atoms.
\textbf{a}, Koide damping functions (solid, dash-dotted, and dashed lines) and Tang--Toennies (TT) damping functions (dotted lines), compared with KMA reference values (circles). 
\textbf{b,c}, Comparison of the corresponding damped dispersion energies obtained using 
\textbf{b}, Koide damping and
\textbf{c}, TT damping, with KMA reference energies (circles). 
Dotted lines indicate the undamped inverse-power contributions, $-C_\mathrm{n}/R^n$, labeled by their order $n$.
Yellow curves represent the sums of the damped $n=6,8,10$ terms.
In \textbf{b}, $E_{10(1,3)}^{\mathrm K}$ and $E_{10(2,2)}^{\mathrm K}$ are calculated using the same total $C_{10}$ coefficient damped using $f_{10(1,3)}^{\mathrm K}$ and $f_{10(2,2)}^{\mathrm K}$, respectively.
All curves were calculated using dispersion coefficients taken from KMA ($C_6=6.4990267$, $C_8=124.39908$, and $C_{10}=3285.8284$, in atomic units).
TT damping functions use $b=1.67$ Bohr$^{-1}$ as in Ref.~\cite{tang1984improved}.
}
\label{SIfig-Koide-KMA-TT}
\end{figure}

The numerical calculations of Koide, Meath, and Allnatt (KMA)\cite{koide1981second} provide an accurate reference for examining finite-separation corrections to the asymptotic dispersion interaction between two ground-state hydrogen atoms, within the second-order perturbation theory dispersion definition without inter-fragment exchange.
Supplementary Fig.~\ref{SIfig-Koide-KMA-TT} compares this reference data with Koide's analytical expressions and the Tang--Toennies (TT) damping function,
\begin{equation}
    f_\mathrm{n}^{\mathrm{TT}}(R;b)
    =
    1-e^{-bR}
    \sum_{k=0}^{\mathrm{n}}\frac{(bR)^k}{k!},
    \label{eq:tt-damping}
\end{equation}
where $b$ is an empirical parameter with dimensions of inverse-length.
In the original TT model, this parameter is purposefully identified with the Born--Mayer repulsive term,
\begin{equation}
V^{\mathrm{TT}}=V_\text{rep}+V_\text{disp}=Ae^{-bR}+\sum_{n=6,8,...}f_\mathrm{n}^{\mathrm{TT}}(R;b) \frac{C_{\text{n}}}{R^{n}},
\label{eq:tt-potential}
\end{equation}
where $V^{\mathrm{TT}}$ is parametrized to a reference interaction energy curve.
This single parameter is used for all dispersion orders considered, and the TT damping function's close agreement with the KMA hydrogen damping functions was an important validation of the model\cite{tang1984improved}.

However, comparison of the damping factors alone is insufficient to assess the absolute errors in the damped dispersion energies. For a common asymptotic coefficient $C_\mathrm{n}$, an error in the damping factor produces
\begin{equation}
    \delta E_\mathrm{n}(R)
    =
    -\frac{C_\mathrm{n}}{R^n}\,\delta f_\mathrm{n}(R),
    \qquad
    \delta f_\mathrm{n}(R)
    =
    f_\mathrm{n}^{\mathrm{model}}(R)-f_\mathrm{n}^{\mathrm{ref}}(R).
    \label{eq:damping-energy-error}
\end{equation}
Thus, an apparently small absolute difference between damping factors can correspond to a substantial absolute energy error at small $R$, when $C_\mathrm{n}/R^n$ is large. This is particularly relevant since the damping factors themselves are restricted to $[0,1]$; the visual agreement on an absolute damping-factor scale can conceal the relative error.

As shown in Supplementary Fig.~\ref{SIfig-Koide-KMA-TT}\textbf{a}, the TT functions closely reproduce the KMA damping factors. However, the corresponding damped dispersion energies (Supplementary Fig.~\ref{SIfig-Koide-KMA-TT}\textbf{c}) reveal appreciable overestimation of the attractive magnitudes of several short-range, order-specific contributions.
In contrast, the Koide expressions systematically underestimate the attractive magnitudes relative to the KMA reference (Supplementary Fig.~\ref{SIfig-Koide-KMA-TT}\textbf{b}). This systematic underestimation is consistent with the variational bound established in the previous section [Eq.~\eqref{eq:dispersion-variational-bound}], which predicts that restricting the response to Koide's hydrogenic trial space yields a dispersion energy no more attractive than the exact exchange-free second-order result. As mentioned in the Discussion, this is a favorable trait for developing machine-learned force fields. 

The substantial underestimation of the KMA dispersion energies by Koide's expressions at $R\sim1$~\AA{} may appear inconsistent with the close agreement between Koide--XDM and LED reported in the main article. However, these comparisons involve different physical systems and dispersion references. The present hydrogen--hydrogen benchmark uses the appropriate hydrogenic dispersion coefficients to assess Koide's analytical damping functions against the exchange-free second-order KMA reference. In contrast, Koide--XDM applies the same hydrogen-derived damping functions to many-electron atoms in molecules, using XDM dispersion coefficients that incorporate intrafragment electronic structure and exchange-hole information, whereas LED includes interfragment antisymmetry and both intra- and interfragment higher-order electron correlation. At such short separations, substantial overlap between the electronic densities of two hydrogen atoms also raises questions about how accurately exchange-free second-order dispersion represents their physical interaction, particularly given the possibility of covalent bond formation. In noncovalent molecular systems, interfragment exchange repulsion may instead suppress excessive electron-density accumulation between fragments, potentially reducing the short-range deviations between Koide--XDM and LED. 
Thus, the agreement between Koide--XDM and LED cannot be directly compared with the hydrogen--hydrogen results against KMA, because the two benchmarks involve different physical systems and fundamentally different definitions of dispersion. 
Nevertheless, the largest deviation occurs at separations strongly disfavored by exchange repulsion in typical noncovalent molecular systems, reducing their relevance to intermolecular configurations accessible in typical molecular dynamics simulations.

Finally, while the TT damping functions are defined with one parameter for any truncation order, the value of $b$ depends on the number of dispersion terms retained for the fit (Ref.~\cite{tang2003van}, Table~1). Agreement of the fitted potential with the reference interaction energy therefore does not validate the decomposition of dispersion orders.

\clearpage

\section{Computational details}
\subsection{Sample Q-Chem input for XDM calculations}

This geometry was used to calculate XDM coefficients for dimer \#24 (benzene-benzene, $\pi$-stacked) from the S66 data set.

\begin{small}
\begin{Verbatim}[baselinestretch=0.85]
$molecule
0 1
C    6.76583791280000e-04  -1.14970768200720e+00  -7.86815433843560e-01
H   -3.89480787628000e-03  -2.04190226358616e+00  -1.39811303398764e+00
C    1.24314284840000e-04   1.06043355517890e-01  -1.39001407829783e+00
H   -1.09244133974500e-02   1.88174212321450e-01  -2.46814885601440e+00
C    1.04132862982000e-03   1.25584203085142e+00  -6.02867421738490e-01
H   -2.02592079431000e-03   2.23073220465435e+00  -1.07142487667100e+00
C    2.63227894460000e-04   1.15039038053411e+00   7.86741356050800e-01
H    1.09535977577000e-03   2.04336911826137e+00   1.39729610131274e+00
C   -1.67296711831000e-03  -1.06220044498150e-01   1.39007807166089e+00
H   -1.08169432879000e-03  -1.88600917721490e-01   2.46868517975345e+00
C    8.64351232080000e-04  -1.25635299941874e+00   6.02955335702800e-01
H    1.37876849017000e-03  -2.23171326385286e+00   1.07077809419795e+00
C    2.99997356566467e+01   1.14890467841857e+00   7.88937534439130e-01
H    2.99989409473251e+01   2.04068650847678e+00   1.40121867129037e+00
C    3.00016676779516e+01  -1.08893825751920e-01   1.38988413576770e+00
H    3.00010946862128e+01  -1.93334188792280e-01   2.46834061712457e+00
C    2.99991362093188e+01  -1.25751150957816e+00   6.00541790939630e-01
H    2.99986723722984e+01  -2.23376728774861e+00   1.06650832920056e+00
C    2.99993189736301e+01  -1.14819410116825e+00  -7.89029663171250e-01
H    3.00039439430766e+01  -2.03921061236342e+00  -1.40200160959256e+00
C    2.99998652408544e+01   1.08704792453560e-01  -1.38980247059428e+00
H    3.00109817729538e+01   1.92900206418260e-01  -2.46776175702742e+00
C    2.99989576432262e+01   1.25698552793452e+00  -6.00461790526540e-01
H    3.00020782672685e+01   2.23277825209938e+00  -1.06713282952529e+00
$end

$rem
method wb97m-v
basis aug-cc-pvtz
jobtype sp
sym_ignore true
no_reorient true
mem_total 80000
!XDM module
DFTVDW_JOBNUMBER    1
DFTVDW_METHOD       1
DFTVDW_PRINT        2
$end
\end{Verbatim}
\end{small}

\clearpage
\subsection{Sample Orca input for LED calculations}

This geometry is the first configuration (ratio 0.7) in S66$\times$10 for dimer \#24 (benzene-benzene, $\pi$-stacked).\\

\begin{small}
\begin{Verbatim}[baselinestretch=0.85]
! sp DLPNO-CCSD(T1) VeryTightSCF TightPNO RIJCOSX LED

%basis
  Basis "aug-cc-pVTZ"
  AuxJ "aug-cc-pVTZ/JK"
  AuxC "aug-cc-pVTZ/C"
end
%method
  IntAccX 5,5,5
  GridX 3,4,7
end
%maxcore 12000.0
%pal nprocs 16 end
%mdci
  MaxIter 1000
  TCutPairs 0
  StorageType Shared
end

* xyz 0 1
C(1) 0.71264532    1.12099570    0.06054078
H(1) 1.35784165    1.98639917    0.12773717
C(1) 1.25823573   -0.15925190    0.12423352
H(1) 2.32495428   -0.28709988    0.24674303
C(1) 0.42688496   -1.27452666    0.04265043
H(1) 0.85044465   -2.26843268    0.09474995
C(1) -0.94957784   -1.11007406   -0.10031360
H(1) -1.59445570   -1.97627370   -0.16371348
C(1) -1.49552564    0.17105056   -0.16154602
H(1) -2.56378279    0.29922115   -0.27370311
C(1) -0.66382760    1.28664289   -0.08340143
H(1) -1.08690070    2.28100020   -0.13288613
C(2) 1.58354623    1.11354979    2.55397736
H(2) 2.22839135    1.97973353    2.61772808
C(2) 2.12949936   -0.16760131    2.61549709
H(2) 3.19770624   -0.29574836    2.72824131
C(2) 1.29784988   -1.28320141    2.53684667
H(2) 1.72093158   -2.27755385    2.58650033
C(2) -0.07855168   -1.11756638    2.39212992
H(2) -0.72365428   -1.98297663    2.32449729
C(2) -0.62411156    0.16266636    2.32816409
H(2) -1.69073959    0.29049558    2.20498533
C(2) 0.20716539    1.27794713    2.41023503
H(2) -0.21635949    2.27185216    2.35786610
*
\end{Verbatim}
\end{small}

\clearpage
\section{Supplementary benchmark results}

\subsection{Complete S66\texorpdfstring{$\times$}{x}10 distance scans}
\mbox{}\par\vspace{-0.5\baselineskip}

\begin{figure}[H]
\centering
\includegraphics[
    width=\linewidth,
    height=0.6\textheight,
    keepaspectratio
]{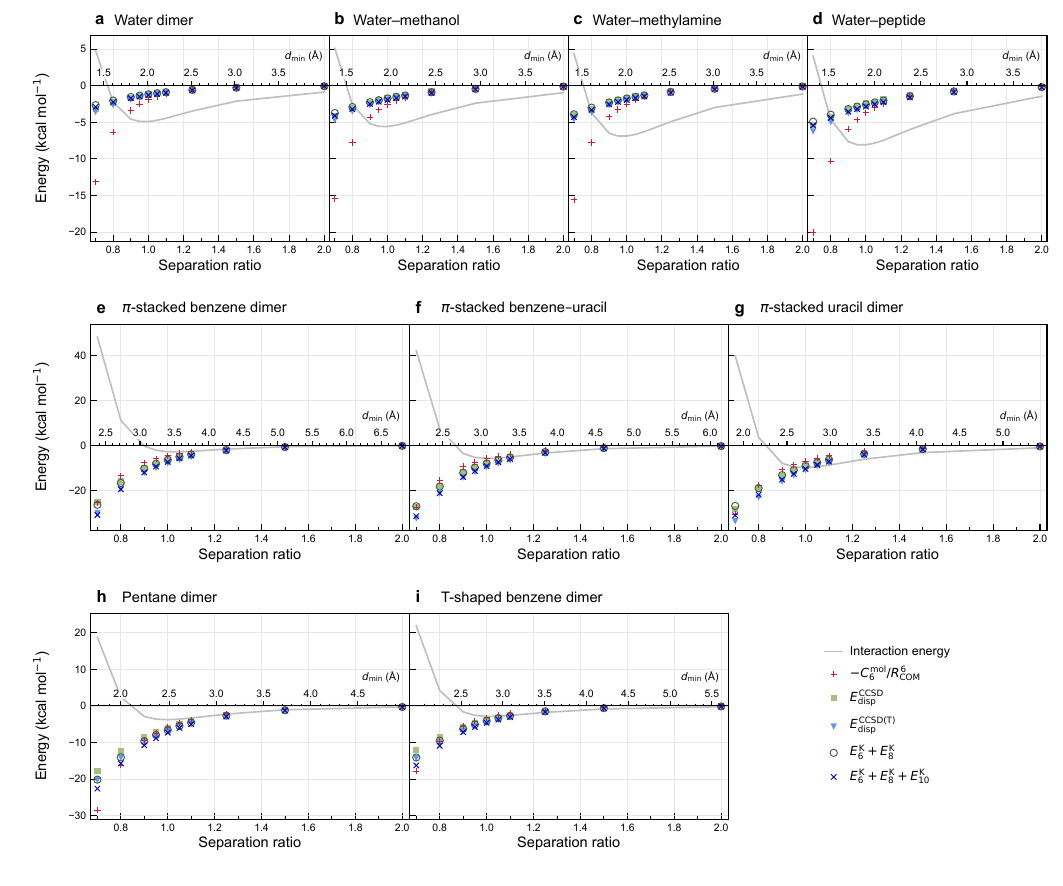}
\captionof{figure}{\textbf{Dispersion-energy scans for selected S66$\times$10 complexes.}
Distance dependence of dispersion energies for nine complexes
from the S66$\times$10 data set, identified by their S66 indices:
\textbf{a}, water dimer (1);
\textbf{b}, water--methanol (2);
\textbf{c}, water--methylamine (3);
\textbf{d}, water--peptide (4);
\textbf{e}, $\pi$-stacked benzene dimer (24);
\textbf{f}, $\pi$-stacked benzene--uracil (28);
\textbf{g}, $\pi$-stacked uracil dimer (26);
\textbf{h}, pentane dimer (34);
\textbf{i}, T-shaped benzene dimer (47).
The lower horizontal axis gives the intermolecular separation
ratio relative to the corresponding S66 equilibrium geometry,
while the secondary horizontal axis indicates the minimum
intermonomer distance, $d_{\mathrm{min}}$, in \AA{}.
Light green squares and light blue triangles represent
CCSD/LED and CCSD(T)/LED dispersion energies, respectively;
green open circles and blue crosses represent the Koide--XDM
sums $E_6^{\mathrm K}+E_8^{\mathrm K}$ and
$E_6^{\mathrm K}+E_8^{\mathrm K}+E_{10}^{\mathrm K}$,
respectively; and red plus signs indicate the undamped molecular
dipole--dipole approximation,
$-C_6^{\mathrm{mol}}/R_{\mathrm{COM}}^6$.
Gray curves show the total interaction energies
from Ref.~\cite{smith2016revised}.
}
\label{SIfig-S66x10all}
\end{figure}

\clearpage

\subsection{Additional formamide dimer analyses}

\subsubsection{Correlation with CCSD and CCSD(T)/LED dispersion energies}
\begin{figure}[H]
\centering
\includegraphics[width=1\linewidth]{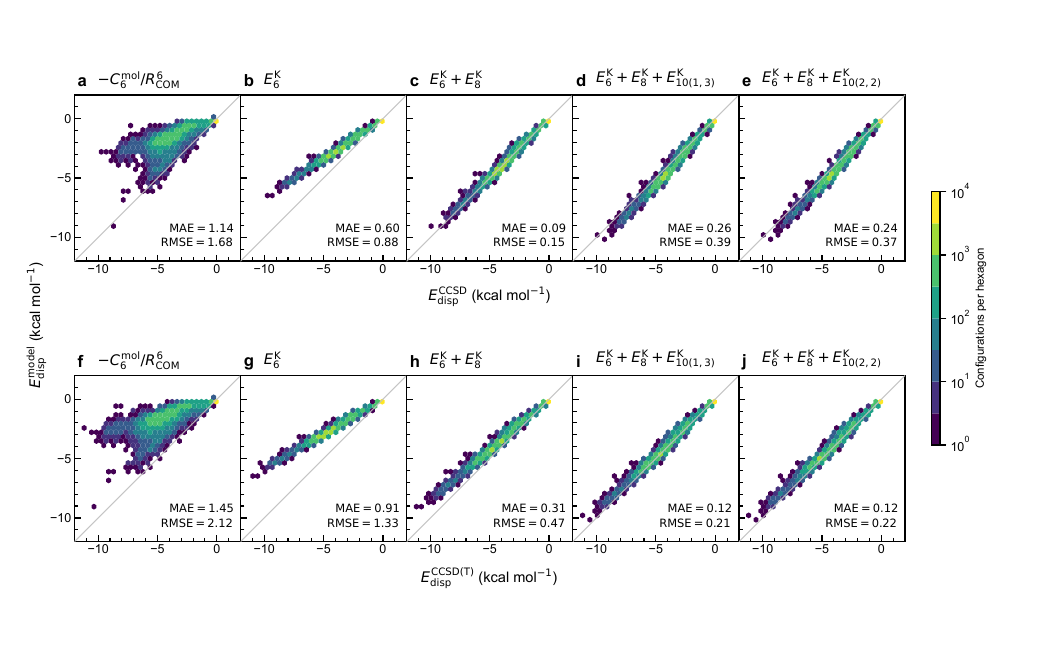}
\caption{\textbf{Multipolar contributions to Koide--XDM dispersion energies for formamide dimers.}
Comparison of Koide--XDM predictions with CCSD/LED and CCSD(T)/LED dispersion energies for 31,012 formamide dimer configurations.
\textbf{a--e}, Correlation with CCSD/LED dispersion energies for
\textbf{a}, the undamped molecular dipole--dipole approximation,
$-C_6^{\mathrm{mol}}/R_{\mathrm{COM}}^6$;
\textbf{b}, $E_6^{\mathrm K}$;
\textbf{c}, $E_6^{\mathrm K}+E_8^{\mathrm K}$;
\textbf{d}, $E_6^{\mathrm K}+E_8^{\mathrm K}+E_{10(1,3)}^{\mathrm K}$;
\textbf{e}, $E_6^{\mathrm K}+E_8^{\mathrm K}+E_{10(2,2)}^{\mathrm K}$.
\textbf{f--j}, Corresponding correlations with CCSD(T)/LED dispersion energies, in the same order as \textbf{a--e}.
The two $n=10$ models apply the dipole--octupole $(1,3)$ and quadrupole--quadrupole $(2,2)$ Koide damping functions, respectively, to the same total $C_{10}$ coefficient.
Diagonal lines indicate equality. 
Hexagon colors indicate the number of configurations per hexagon on a logarithmic scale. 
Mean absolute errors (MAEs) and root-mean-square errors (RMSEs) are given in kcal~mol$^{-1}$. 
}
\label{SIfig-FA-sum-Rmin}
\end{figure}

\clearpage

\subsubsection{Distance dependence of LED and Koide--XDM dispersion energies}
\begin{figure}[H]
\centering
\includegraphics[width=1\linewidth]{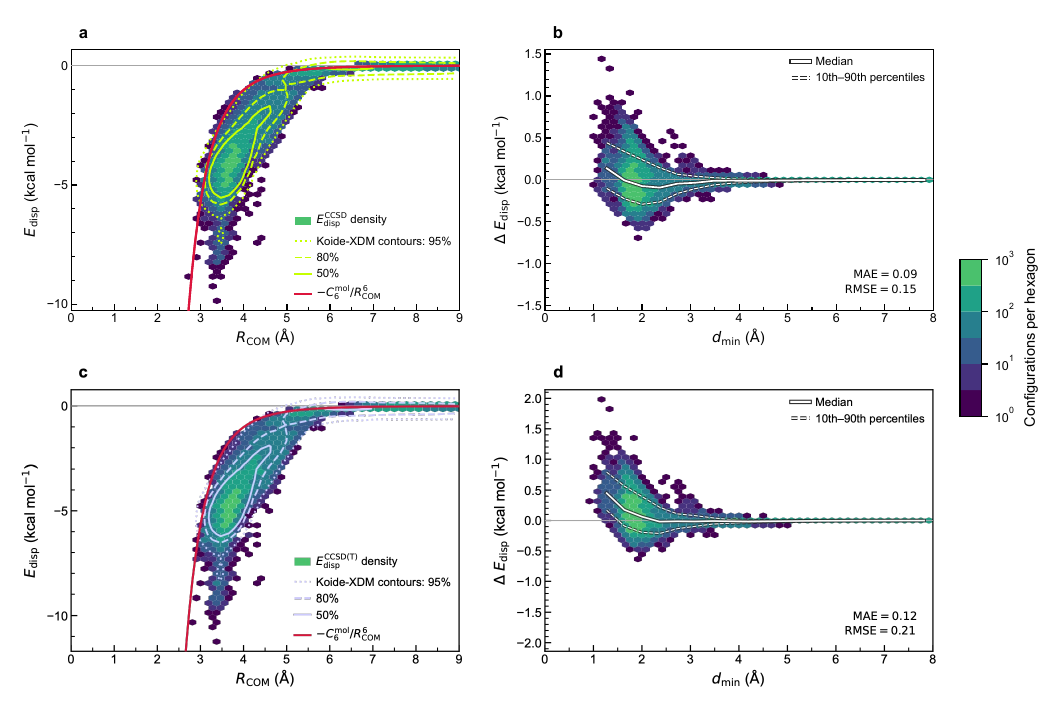}
\caption{\textbf{Distance dependence of Koide--XDM dispersion
energies and residuals.}
Comparison with CCSD/LED (\textbf{a,b}) and CCSD(T)/LED
(\textbf{c,d}) dispersion energies for 31,012 formamide
dimer configurations.
\textbf{a,c}, Distributions of LED dispersion energies
plotted against the center-of-mass separation,
$R_{\mathrm{COM}}$.
Yellow and light purple contours enclose 50\%, 80\%, and
95\% of the Koide--XDM
$E_6^{\mathrm K}+E_8^{\mathrm K}$ (\textbf{a}) and
$E_6^{\mathrm K}+E_8^{\mathrm K}+E_{10}^{\mathrm K}$
(\textbf{c}) distributions, respectively.
Red curves represent the undamped molecular dipole--dipole
approximation, $-C_6^{\mathrm{mol}}/R_{\mathrm{COM}}^6$.
\textbf{b,d}, Dispersion-energy residuals,
$\Delta E_{\mathrm{disp}}$, plotted against the minimum
intermonomer distance, $d_{\mathrm{min}}$.
The residual is defined as
$E_6^{\mathrm K}+E_8^{\mathrm K}
-E_{\mathrm{disp}}^{\mathrm{CCSD}}$
in \textbf{b}, and
$E_6^{\mathrm K}+E_8^{\mathrm K}+E_{10}^{\mathrm K}
-E_{\mathrm{disp}}^{\mathrm{CCSD(T)}}$
in \textbf{d}.
Solid and dashed curves indicate the median and
10th--90th percentiles of the residual distributions,
respectively.
Mean absolute errors (MAEs) and root-mean-square errors
(RMSEs) are reported in kcal~mol$^{-1}$.
Hexagon colors in \textbf{a--d} indicate the number of
configurations per hexagon on a logarithmic scale.
Panels \textbf{c,d} reproduce Fig.~\textbf{4f,g}
for direct comparison with the CCSD/LED results.
}
\label{SIfig-FA-distance}
\end{figure}
\clearpage

\subsubsection{Residuals versus $R_\mathrm{COM}$ and interaction energy}
\label{subsubsec:residuals-vs-Rcom-IE}

\begin{figure}[H]
\centering
\includegraphics[width=1\linewidth]{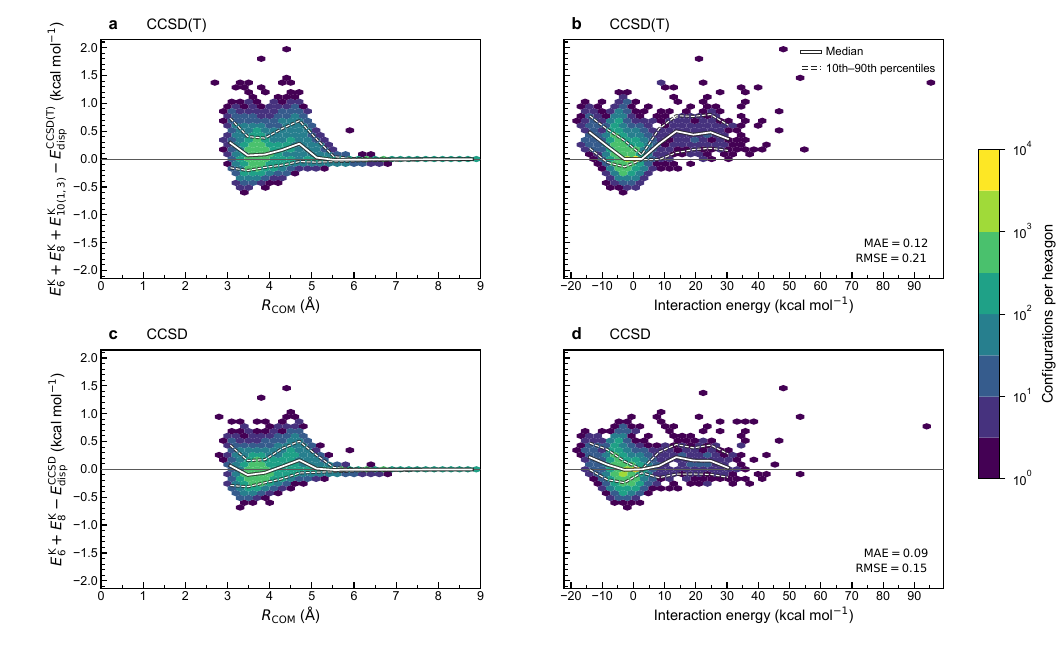}

\caption{\textbf{Koide--XDM dispersion-energy residuals versus intermolecular separation and interaction energy.}
Dispersion-energy residuals relative to CCSD(T)/LED (\textbf{a,b}) and CCSD/LED (\textbf{c,d}) for 31,012 formamide dimer configurations.
The residuals are defined as 
$\Delta E_{\mathrm{disp}}=E_6^{\mathrm K}+E_8^{\mathrm K}+E_{10}^{\mathrm K}-E_{\mathrm{disp}}^{\mathrm{CCSD(T)}}$ in \textbf{a,b}, and
$\Delta E_{\mathrm{disp}}=E_6^{\mathrm K}+E_8^{\mathrm K}-E_{\mathrm{disp}}^{\mathrm{CCSD}}$ in \textbf{c,d}.
\textbf{a,c}, Residuals plotted against the center-of-mass separation, $R_{\mathrm{COM}}$.
\textbf{b,d}, Residuals plotted against the total interaction energy.
Solid and dashed curves indicate the median and 10th--90th percentiles of the residual distributions, respectively.
Mean absolute errors (MAEs) and root-mean-square errors (RMSEs) are reported in kcal~mol$^{-1}$.
Hexagon colors indicate the number of configurations per hexagon on a logarithmic scale.
}
\label{SIfig-FAerror-COM_IE}
\end{figure}
\clearpage

\subsubsection{Distance dependence of Koide--XDM dispersion energies}
\begin{figure}[H]
\centering
\includegraphics[width=1\linewidth]{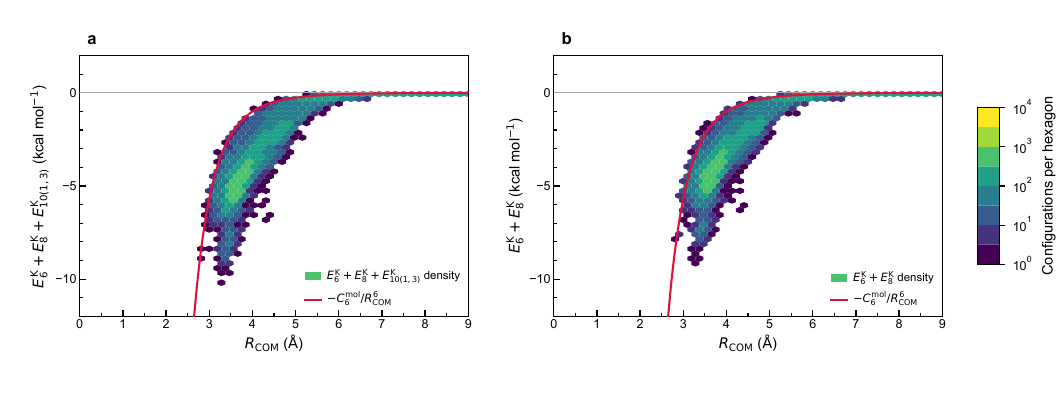}
\caption{\textbf{Koide--XDM dispersion energies versus
center-of-mass separation.}
Distributions of Koide--XDM dispersion energies plotted against the center-of-mass separation, $R_{\mathrm{COM}}$, for 31,012 formamide dimer configurations. 
\textbf{a}, $E_6^{\mathrm K}+E_8^{\mathrm K}
+E_{10(1,3)}^{\mathrm K}$;
\textbf{b}, $E_6^{\mathrm K}+E_8^{\mathrm K}$.
Red curves represent the undamped molecular dipole--dipole approximation, $-C_6^{\mathrm{mol}}/R_{\mathrm{COM}}^6$. 
}
\label{SIfig-FA-sum-COM}
\end{figure}

\begin{figure}[H]
\centering
\includegraphics[width=1\linewidth]{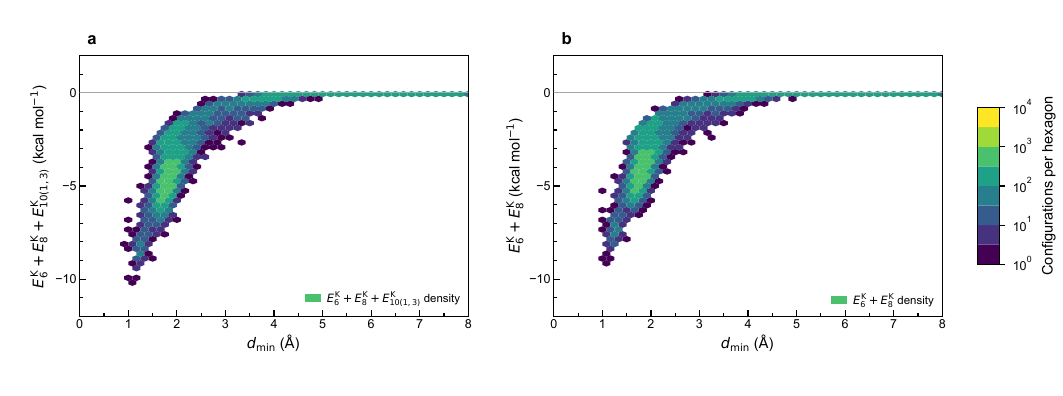}
\caption{\textbf{Koide--XDM dispersion energies versus minimum intermonomer distance.}
Distributions of Koide--XDM dispersion energies plotted against the minimum intermonomer distance, $d_{\mathrm{min}}$, for 31,012 formamide dimer configurations. 
\textbf{a}, $E_6^{\mathrm K}+E_8^{\mathrm K}+E_{10(1,3)}^{\mathrm K}$;
\textbf{b}, $E_6^{\mathrm K}+E_8^{\mathrm K}$. 
}
\label{SIfig-FA-sum-dmin}
\end{figure}

Figs.~\ref{SIfig-FA-sum-COM} and \ref{SIfig-FA-sum-dmin} show the distributions of Koide--XDM dispersion energies against the center-of-mass separation and minimum intermonomer distance, respectively, with and without the $C_{10}$ contribution.
Here, $E_{10(1,3)}^{\mathrm K}$ denotes the total $C_{10}$ contribution damped by $f_{10(1,3)}^{\mathrm K}$.
Hexagon colors indicate the number of configurations per hexagon on a logarithmic scale.

\clearpage

\subsubsection{Individual Koide--XDM components}

\begin{figure}[H]
\centering
\includegraphics[width=1\linewidth]{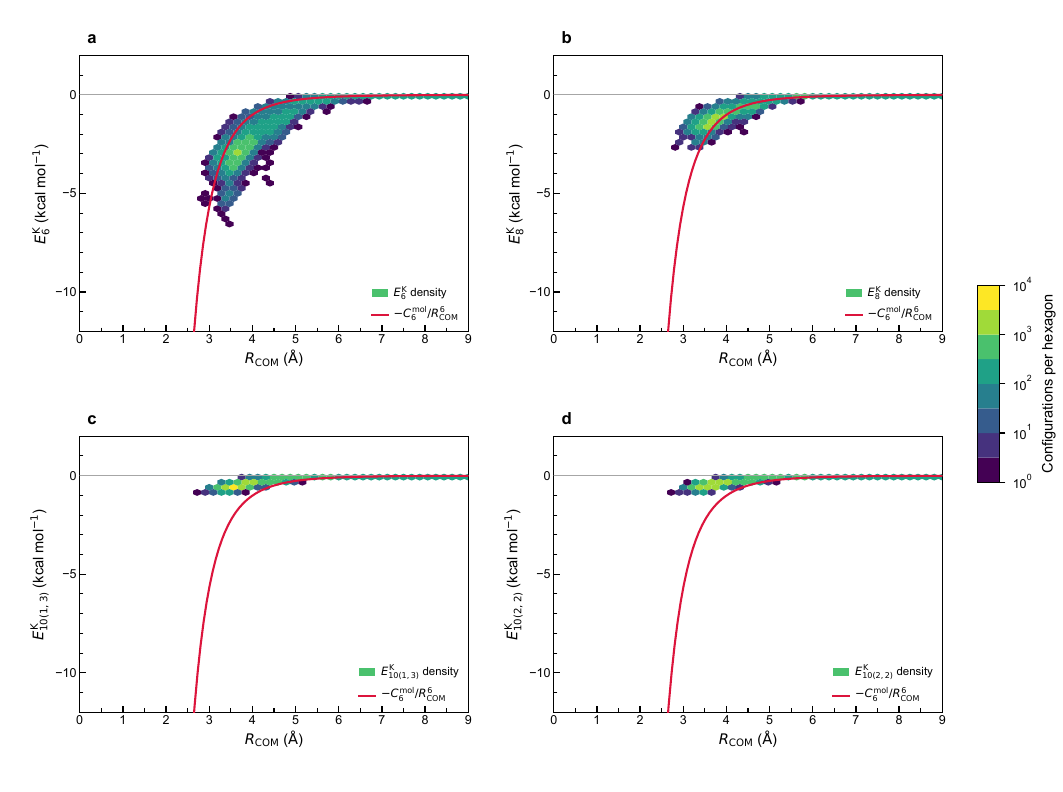}
\caption{\textbf{Individual Koide--XDM dispersion contributions versus center-of-mass separation.}
Distributions of individual Koide--XDM dispersion energies plotted against the center-of-mass separation, $R_{\mathrm{COM}}$, for 31,012 formamide dimer configurations:
\textbf{a}, $E_6^{\mathrm K}$;
\textbf{b}, $E_8^{\mathrm K}$;
\textbf{c}, $E_{10(1,3)}^{\mathrm K}$;
\textbf{d}, $E_{10(2,2)}^{\mathrm K}$.
The two $n=10$ contributions use the same total $C_{10}$ coefficient, damped by the dipole--octupole $(1,3)$ and quadrupole--quadrupole $(2,2)$ Koide functions, respectively.
Red curves represent the undamped molecular dipole--dipole approximation, $-C_6^{\mathrm{mol}}/R_{\mathrm{COM}}^6$.
Hexagon colors indicate the number of configurations per hexagon on a logarithmic scale.
}
\label{SIfig-FA-components-COM}
\end{figure}

\begin{figure}[H]
\centering
\includegraphics[width=1\linewidth]{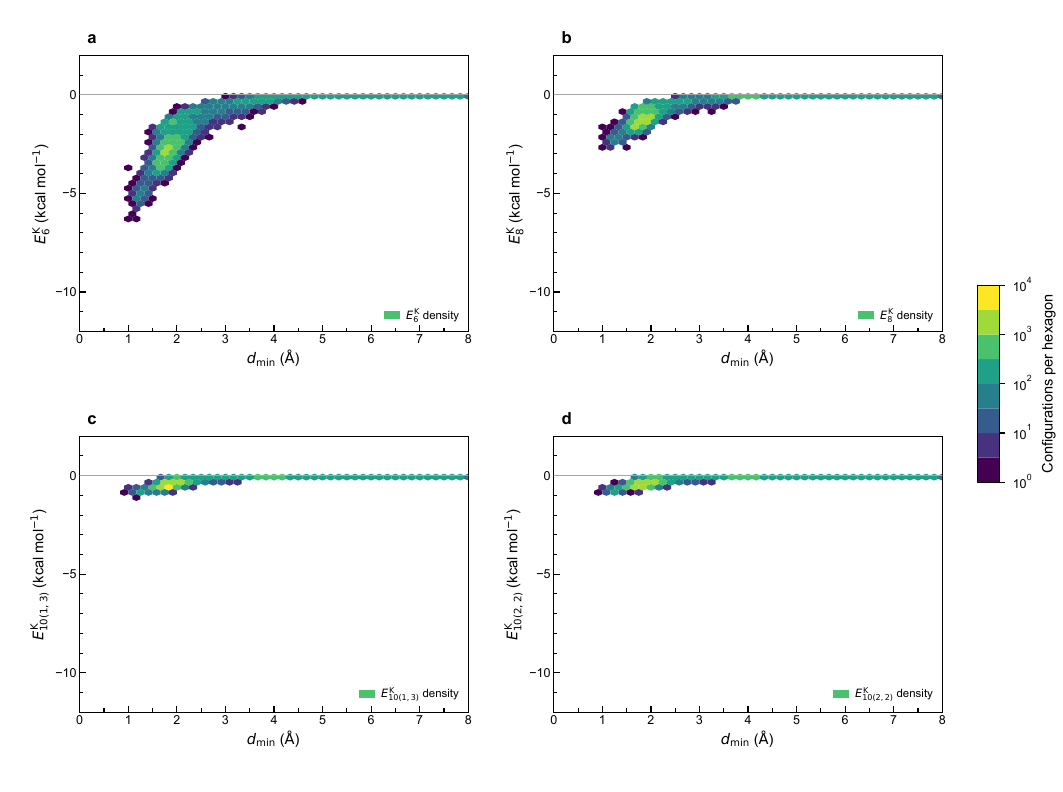}
\caption{\textbf{Individual Koide--XDM dispersion contributions
versus minimum intermonomer distance.}
Distributions of individual Koide--XDM dispersion energies
plotted against the minimum intermonomer distance,
$d_{\mathrm{min}}$, for 31,012 formamide dimer configurations:
\textbf{a}, $E_6^{\mathrm K}$;
\textbf{b}, $E_8^{\mathrm K}$;
\textbf{c}, $E_{10(1,3)}^{\mathrm K}$;
\textbf{d}, $E_{10(2,2)}^{\mathrm K}$.
The two $n=10$ contributions use the same total $C_{10}$
coefficient, damped by the dipole--octupole $(1,3)$ and
quadrupole--quadrupole $(2,2)$ Koide functions, respectively.
Hexagon colors indicate the number of configurations
per hexagon on a logarithmic scale.
}
\label{SIfig-FA-components-Rmin}
\end{figure}
\clearpage


\pagestyle{plain}
\gdef\thepage{S\arabic{page}}

\putbib[SI_references]
\end{bibunit}

%% file: manuscript.bbl
\providecommand{\latin}[1]{#1}
\makeatletter
\providecommand{\doi}
  {\begingroup\let\do\@makeother\dospecials
  \catcode`\{=1 \catcode`\}=2 \doi@aux}
\providecommand{\doi@aux}[1]{\endgroup\texttt{#1}}
\makeatother
\providecommand*\mcitethebibliography{\thebibliography}
\csname @ifundefined\endcsname{endmcitethebibliography}  {\let\endmcitethebibliography\endthebibliography}{}
\begin{mcitethebibliography}{60}
\providecommand*\natexlab[1]{#1}
\providecommand*\mciteSetBstSublistMode[1]{}
\providecommand*\mciteSetBstMaxWidthForm[2]{}
\providecommand*\mciteBstWouldAddEndPuncttrue
  {\def\EndOfBibitem{\unskip.}}
\providecommand*\mciteBstWouldAddEndPunctfalse
  {\let\EndOfBibitem\relax}
\providecommand*\mciteSetBstMidEndSepPunct[3]{}
\providecommand*\mciteSetBstSublistLabelBeginEnd[3]{}
\providecommand*\EndOfBibitem{}
\mciteSetBstSublistMode{f}
\mciteSetBstMaxWidthForm{subitem}{(\alph{mcitesubitemcount})}
\mciteSetBstSublistLabelBeginEnd
  {\mcitemaxwidthsubitemform\space}
  {\relax}
  {\relax}

\bibitem[Stone(2013)]{stone2013theory}
Stone,~A.~J. \emph{The theory of intermolecular forces}, 2nd ed.; Oxford University Press: Oxford, 2013\relax
\mciteBstWouldAddEndPuncttrue
\mciteSetBstMidEndSepPunct{\mcitedefaultmidpunct}
{\mcitedefaultendpunct}{\mcitedefaultseppunct}\relax
\EndOfBibitem
\bibitem[Dalgarno and Davison(1966)Dalgarno, and Davison]{dalgarno1966calculation}
Dalgarno,~A.; Davison,~W.~D. \emph{{Adv. At. Mol. Phys.}}; Elsevier, 1966; Vol.~2; pp 1--32\relax
\mciteBstWouldAddEndPuncttrue
\mciteSetBstMidEndSepPunct{\mcitedefaultmidpunct}
{\mcitedefaultendpunct}{\mcitedefaultseppunct}\relax
\EndOfBibitem
\bibitem[Atkins and Friedman(2011)Atkins, and Friedman]{atkins2011molecular}
Atkins,~P.~W.; Friedman,~R.~S. \emph{Molecular quantum mechanics}, 5th ed.; Oxford University Press, 2011\relax
\mciteBstWouldAddEndPuncttrue
\mciteSetBstMidEndSepPunct{\mcitedefaultmidpunct}
{\mcitedefaultendpunct}{\mcitedefaultseppunct}\relax
\EndOfBibitem
\bibitem[Tang and Toennies(1984)Tang, and Toennies]{tang1984improved}
Tang,~K.~T.; Toennies,~J.~P. An improved simple model for the {van der Waals} potential based on universal damping functions for the dispersion coefficients. \emph{J. Chem. Phys.} \textbf{1984}, \emph{80}, 3726--3741\relax
\mciteBstWouldAddEndPuncttrue
\mciteSetBstMidEndSepPunct{\mcitedefaultmidpunct}
{\mcitedefaultendpunct}{\mcitedefaultseppunct}\relax
\EndOfBibitem
\bibitem[Wu and Yang(2002)Wu, and Yang]{wu2002empirical}
Wu,~Q.; Yang,~W. Empirical correction to density functional theory for van der {Waals} interactions. \emph{J. Chem. Phys.} \textbf{2002}, \emph{116}, 515--524\relax
\mciteBstWouldAddEndPuncttrue
\mciteSetBstMidEndSepPunct{\mcitedefaultmidpunct}
{\mcitedefaultendpunct}{\mcitedefaultseppunct}\relax
\EndOfBibitem
\bibitem[Ahlrichs \latin{et~al.}(1977)Ahlrichs, Penco, and Scoles]{ahlrichs1977intermolecular}
Ahlrichs,~R.; Penco,~R.; Scoles,~G. Intermolecular forces in simple systems. \emph{Chem. Phys.} \textbf{1977}, \emph{19}, 119--130\relax
\mciteBstWouldAddEndPuncttrue
\mciteSetBstMidEndSepPunct{\mcitedefaultmidpunct}
{\mcitedefaultendpunct}{\mcitedefaultseppunct}\relax
\EndOfBibitem
\bibitem[Mooij \latin{et~al.}(1999)Mooij, van Duijneveldt, van Duijneveldt-van~de Rijdt, and van Eijck]{mooij1999transferable}
Mooij,~W. T.~M.; van Duijneveldt,~F.~B.; van Duijneveldt-van~de Rijdt,~J. G. C.~M.; van Eijck,~B.~P. Transferable ab initio intermolecular potentials. 1. {Derivation} from methanol dimer and trimer calculations. \emph{J. Phys. Chem. A} \textbf{1999}, \emph{103}, 9872--9882\relax
\mciteBstWouldAddEndPuncttrue
\mciteSetBstMidEndSepPunct{\mcitedefaultmidpunct}
{\mcitedefaultendpunct}{\mcitedefaultseppunct}\relax
\EndOfBibitem
\bibitem[Tkatchenko and Scheffler(2009)Tkatchenko, and Scheffler]{tkatchenko2009accurate}
Tkatchenko,~A.; Scheffler,~M. Accurate molecular {van der Waals} interactions from ground-state electron density and free-atom reference data. \emph{Phys. Rev. Lett.} \textbf{2009}, \emph{102}, 073005\relax
\mciteBstWouldAddEndPuncttrue
\mciteSetBstMidEndSepPunct{\mcitedefaultmidpunct}
{\mcitedefaultendpunct}{\mcitedefaultseppunct}\relax
\EndOfBibitem
\bibitem[Burnham \latin{et~al.}(2008)Burnham, Anick, Mankoo, and Reiter]{burnham2008vibrational}
Burnham,~C.~J.; Anick,~D.~J.; Mankoo,~P.~K.; Reiter,~G.~F. The vibrational proton potential in bulk liquid water and ice. \emph{J. Chem. Phys.} \textbf{2008}, \emph{128}, 154519\relax
\mciteBstWouldAddEndPuncttrue
\mciteSetBstMidEndSepPunct{\mcitedefaultmidpunct}
{\mcitedefaultendpunct}{\mcitedefaultseppunct}\relax
\EndOfBibitem
\bibitem[Metz and Szalewicz(2020)Metz, and Szalewicz]{metz2020automatic}
Metz,~M.~P.; Szalewicz,~K. Automatic generation of flexible-monomer intermolecular potential energy surfaces. \emph{J. Chem. Theory Comput.} \textbf{2020}, \emph{16}, 2317--2339\relax
\mciteBstWouldAddEndPuncttrue
\mciteSetBstMidEndSepPunct{\mcitedefaultmidpunct}
{\mcitedefaultendpunct}{\mcitedefaultseppunct}\relax
\EndOfBibitem
\bibitem[Paesani \latin{et~al.}(2026)Paesani, Rashmi, Agnew, Zhu, Bull-Vulpe, and Zhou]{paesani2026potentials}
Paesani,~F.; Rashmi,~R.; Agnew,~H.; Zhu,~X.; Bull-Vulpe,~E.~F.; Zhou,~R. From potentials to properties: {D}ata-driven many-body simulations of water and aqueous systems. \emph{Annu. Rev. Phys. Chem.} \textbf{2026}, \emph{77}, 321--343\relax
\mciteBstWouldAddEndPuncttrue
\mciteSetBstMidEndSepPunct{\mcitedefaultmidpunct}
{\mcitedefaultendpunct}{\mcitedefaultseppunct}\relax
\EndOfBibitem
\bibitem[Tang and Toennies(2003)Tang, and Toennies]{tang2003van}
Tang,~K.~T.; Toennies,~J.~P. The van der {Waals} potentials between all the rare gas atoms from {He} to {Rn}. \emph{J. Chem. Phys.} \textbf{2003}, \emph{118}, 4976--4983\relax
\mciteBstWouldAddEndPuncttrue
\mciteSetBstMidEndSepPunct{\mcitedefaultmidpunct}
{\mcitedefaultendpunct}{\mcitedefaultseppunct}\relax
\EndOfBibitem
\bibitem[Grimme \latin{et~al.}(2011)Grimme, Ehrlich, and Goerigk]{grimme2011effect}
Grimme,~S.; Ehrlich,~S.; Goerigk,~L. Effect of the damping function in dispersion corrected density functional theory. \emph{J. Comput. Chem.} \textbf{2011}, \emph{32}, 1456--1465\relax
\mciteBstWouldAddEndPuncttrue
\mciteSetBstMidEndSepPunct{\mcitedefaultmidpunct}
{\mcitedefaultendpunct}{\mcitedefaultseppunct}\relax
\EndOfBibitem
\bibitem[Witte \latin{et~al.}(2017)Witte, Mardirossian, Neaton, and Head-Gordon]{witte2017assessing}
Witte,~J.; Mardirossian,~N.; Neaton,~J.~B.; Head-Gordon,~M. Assessing {DFT-D3} damping functions across widely used density functionals: Can we do better? \emph{J. Chem. Theory Comput.} \textbf{2017}, \emph{13}, 2043--2052\relax
\mciteBstWouldAddEndPuncttrue
\mciteSetBstMidEndSepPunct{\mcitedefaultmidpunct}
{\mcitedefaultendpunct}{\mcitedefaultseppunct}\relax
\EndOfBibitem
\bibitem[Dasgupta \latin{et~al.}(2024)Dasgupta, Palos, Pan, and Paesani]{dasgupta2024balance}
Dasgupta,~S.; Palos,~E.; Pan,~Y.; Paesani,~F. Balance between physical interpretability and energetic predictability in widely used dispersion-corrected density functionals. \emph{J. Chem. Theory Comput.} \textbf{2024}, \emph{20}, 49--67\relax
\mciteBstWouldAddEndPuncttrue
\mciteSetBstMidEndSepPunct{\mcitedefaultmidpunct}
{\mcitedefaultendpunct}{\mcitedefaultseppunct}\relax
\EndOfBibitem
\bibitem[Bistoni(2020)]{bistoni2020finding}
Bistoni,~G. Finding chemical concepts in the {Hilbert} space: Coupled cluster analyses of noncovalent interactions. \emph{Wiley Interdiscip. Rev.: Comput. Mol. Sci.} \textbf{2020}, \emph{10}, e1442\relax
\mciteBstWouldAddEndPuncttrue
\mciteSetBstMidEndSepPunct{\mcitedefaultmidpunct}
{\mcitedefaultendpunct}{\mcitedefaultseppunct}\relax
\EndOfBibitem
\bibitem[Koide(1976)]{koide1976new}
Koide,~A. A new expansion for dispersion forces and its application. \emph{J. Phys. B: At. Mol. Phys.} \textbf{1976}, \emph{9}, 3173--3183\relax
\mciteBstWouldAddEndPuncttrue
\mciteSetBstMidEndSepPunct{\mcitedefaultmidpunct}
{\mcitedefaultendpunct}{\mcitedefaultseppunct}\relax
\EndOfBibitem
\bibitem[Vydrov and Van~Voorhis(2010)Vydrov, and Van~Voorhis]{vydrov2010nonlocal}
Vydrov,~O.~A.; Van~Voorhis,~T. Nonlocal van der {Waals} density functional: The simpler the better. \emph{J. Chem. Phys.} \textbf{2010}, \emph{133}, 244103\relax
\mciteBstWouldAddEndPuncttrue
\mciteSetBstMidEndSepPunct{\mcitedefaultmidpunct}
{\mcitedefaultendpunct}{\mcitedefaultseppunct}\relax
\EndOfBibitem
\bibitem[Mardirossian and Head-Gordon(2016)Mardirossian, and Head-Gordon]{mardirossian2016omegab97m}
Mardirossian,~N.; Head-Gordon,~M. {$\omega$B97M-V}: {A} combinatorially optimized, range-separated hybrid, meta-{GGA} density functional with {VV10} nonlocal correlation. \emph{J. Chem. Phys.} \textbf{2016}, \emph{144}, 214110\relax
\mciteBstWouldAddEndPuncttrue
\mciteSetBstMidEndSepPunct{\mcitedefaultmidpunct}
{\mcitedefaultendpunct}{\mcitedefaultseppunct}\relax
\EndOfBibitem
\bibitem[Mardirossian and Head-Gordon(2017)Mardirossian, and Head-Gordon]{mardirossian2017thirty}
Mardirossian,~N.; Head-Gordon,~M. Thirty years of density functional theory in computational chemistry: An overview and extensive assessment of 200 density functionals. \emph{Mol. Phys.} \textbf{2017}, \emph{115}, 2315--2372\relax
\mciteBstWouldAddEndPuncttrue
\mciteSetBstMidEndSepPunct{\mcitedefaultmidpunct}
{\mcitedefaultendpunct}{\mcitedefaultseppunct}\relax
\EndOfBibitem
\bibitem[Hait and Head-Gordon(2018)Hait, and Head-Gordon]{hait2018accurate}
Hait,~D.; Head-Gordon,~M. How accurate is density functional theory at predicting dipole moments? {A}n assessment using a new database of 200 benchmark values. \emph{J. Chem. Theory Comput.} \textbf{2018}, \emph{14}, 1969--1981\relax
\mciteBstWouldAddEndPuncttrue
\mciteSetBstMidEndSepPunct{\mcitedefaultmidpunct}
{\mcitedefaultendpunct}{\mcitedefaultseppunct}\relax
\EndOfBibitem
\bibitem[Dahl \latin{et~al.}(2026)Dahl, M{\"u}ller, Kniebes, Werner, Grimme, and Hansen]{dahl2026element}
Dahl,~R.; M{\"u}ller,~M.; Kniebes,~V.; Werner,~H.-J.; Grimme,~S.; Hansen,~A. An element-resolved coupled cluster atomization energy data set ranging across the periodic table. \emph{Phys. Chem. Chem. Phys.} \textbf{2026}, \relax
\mciteBstWouldAddEndPunctfalse
\mciteSetBstMidEndSepPunct{\mcitedefaultmidpunct}
{}{\mcitedefaultseppunct}\relax
\EndOfBibitem
\bibitem[Becke and Johnson(2005)Becke, and Johnson]{becke2005exchange}
Becke,~A.~D.; Johnson,~E.~R. Exchange-hole dipole moment and the dispersion interaction. \emph{J. Chem. Phys.} \textbf{2005}, \emph{122}, 154104\relax
\mciteBstWouldAddEndPuncttrue
\mciteSetBstMidEndSepPunct{\mcitedefaultmidpunct}
{\mcitedefaultendpunct}{\mcitedefaultseppunct}\relax
\EndOfBibitem
\bibitem[Becke and Johnson(2005)Becke, and Johnson]{becke2005density}
Becke,~A.~D.; Johnson,~E.~R. A density-functional model of the dispersion interaction. \emph{J. Chem. Phys.} \textbf{2005}, \emph{123}, 154101\relax
\mciteBstWouldAddEndPuncttrue
\mciteSetBstMidEndSepPunct{\mcitedefaultmidpunct}
{\mcitedefaultendpunct}{\mcitedefaultseppunct}\relax
\EndOfBibitem
\bibitem[Becke and Johnson(2006)Becke, and Johnson]{becke2006exchange}
Becke,~A.~D.; Johnson,~E.~R. Exchange-hole dipole moment and the dispersion interaction: High-order dispersion coefficients. \emph{J. Chem. Phys.} \textbf{2006}, \emph{124}, 014104\relax
\mciteBstWouldAddEndPuncttrue
\mciteSetBstMidEndSepPunct{\mcitedefaultmidpunct}
{\mcitedefaultendpunct}{\mcitedefaultseppunct}\relax
\EndOfBibitem
\bibitem[Becke and Johnson(2007)Becke, and Johnson]{becke2007exchange}
Becke,~A.~D.; Johnson,~E.~R. Exchange-hole dipole moment and the dispersion interaction revisited. \emph{J. Chem. Phys.} \textbf{2007}, \emph{127}, 154108\relax
\mciteBstWouldAddEndPuncttrue
\mciteSetBstMidEndSepPunct{\mcitedefaultmidpunct}
{\mcitedefaultendpunct}{\mcitedefaultseppunct}\relax
\EndOfBibitem
\bibitem[Schneider \latin{et~al.}(2016)Schneider, Bistoni, Sparta, Saitow, Riplinger, Auer, and Neese]{schneider2016decomposition}
Schneider,~W.~B.; Bistoni,~G.; Sparta,~M.; Saitow,~M.; Riplinger,~C.; Auer,~A.~A.; Neese,~F. Decomposition of intermolecular interaction energies within the local pair natural orbital coupled cluster framework. \emph{J. Chem. Theory Comput.} \textbf{2016}, \emph{12}, 4778--4792\relax
\mciteBstWouldAddEndPuncttrue
\mciteSetBstMidEndSepPunct{\mcitedefaultmidpunct}
{\mcitedefaultendpunct}{\mcitedefaultseppunct}\relax
\EndOfBibitem
\bibitem[{\v{R}}ez{\'a}{\v{c}} \latin{et~al.}(2011){\v{R}}ez{\'a}{\v{c}}, Riley, and Hobza]{rezac2011s66}
{\v{R}}ez{\'a}{\v{c}},~J.; Riley,~K.~E.; Hobza,~P. {S66}: A well-balanced database of benchmark interaction energies relevant to biomolecular structures. \emph{J. Chem. Theory Comput.} \textbf{2011}, \emph{7}, 2427--2438\relax
\mciteBstWouldAddEndPuncttrue
\mciteSetBstMidEndSepPunct{\mcitedefaultmidpunct}
{\mcitedefaultendpunct}{\mcitedefaultseppunct}\relax
\EndOfBibitem
\bibitem[{Psi4 Developers}()]{psi4_s66_database}
{Psi4 Developers} {S66.py}: {S66} database geometries. \url{https://github.com/psi4/psi4/blob/master/psi4/share/psi4/databases/S66.py}, Accessed 29 January 2026\relax
\mciteBstWouldAddEndPuncttrue
\mciteSetBstMidEndSepPunct{\mcitedefaultmidpunct}
{\mcitedefaultendpunct}{\mcitedefaultseppunct}\relax
\EndOfBibitem
\bibitem[Bull-Vulpe \latin{et~al.}(2021)Bull-Vulpe, Riera, G\"otz, and Paesani]{bull2021mb}
Bull-Vulpe,~E.~F.; Riera,~M.; G\"otz,~A.~W.; Paesani,~F. {MB-Fit}: {S}oftware infrastructure for data-driven many-body potential energy functions. \emph{J. Chem. Phys.} \textbf{2021}, \emph{155}, 124801\relax
\mciteBstWouldAddEndPuncttrue
\mciteSetBstMidEndSepPunct{\mcitedefaultmidpunct}
{\mcitedefaultendpunct}{\mcitedefaultseppunct}\relax
\EndOfBibitem
\bibitem[Epifanovsky \latin{et~al.}(2021)Epifanovsky, Gilbert, Feng, Lee, Mao, Mardirossian, Pokhilko, White, Coons, Dempwolff, Gan, Hait, Horn, Jacobson, Kaliman, Kussmann, Lange, Lao, Levine, Liu, McKenzie, Morrison, Nanda, Plasser, Rehn, Vidal, You, Zhu, Alam, Albrecht, Aldossary, Alguire, Andersen, Athavale, Barton, Begam, Behn, Bellonzi, Bernard, Berquist, Burton, Carreras, Carter-Fenk, Chakraborty, Chien, Closser, Cofer-Shabica, Dasgupta, de~Wergifosse, Deng, Diedenhofen, Do, Ehlert, Fang, Fatehi, Feng, Friedhoff, Gayvert, Ge, Gidofalvi, Goldey, Gomes, Gonz\'alez-Espinoza, Gulania, Gunina, Hanson-Heine, Harbach, Hauser, Herbst, Hern\'andez~Vera, Hodecker, Holden, Houck, Huang, Hui, Huynh, Ivanov, J\'asz, Ji, Jiang, Kaduk, K\"ahler, Khistyaev, Kim, Kis, Klunzinger, Koczor-Benda, Koh, Kosenkov, Koulias, Kowalczyk, Krauter, Kue, Kunitsa, Kus, Ladj\'anszki, Landau, Lawler, Lefrancois, Lehtola, Li, Li, Liang, Liebenthal, Lin, Lin, Liu, Liu, Loipersberger, Luenser, Manjanath, Manohar, Mansoor, Manzer, Mao,
  Marenich, Markovich, Mason, Maurer, McLaughlin, Menger, Mewes, Mewes, Morgante, Mullinax, Oosterbaan, Paran, Paul, Paul, Pavo\v{s}evi\'c, Pei, Prager, Proynov, R\'ak, Ramos-Cordoba, Rana, Rask, Rettig, Richard, Rob, Rossomme, Scheele, Scheurer, Schneider, Sergueev, Sharada, Skomorowski, Small, Stein, Su, Sundstrom, Tao, Thirman, Tornai, Tsuchimochi, Tubman, Veccham, Vydrov, Wenzel, Witte, Yamada, Yao, Yeganeh, Yost, Zech, Zhang, Zhang, Zhang, Zuev, Aspuru-Guzik, Bell, Besley, Bravaya, Brooks, Casanova, Chai, Coriani, Cramer, Cserey, DePrince, DiStasio, Dreuw, Dunietz, Furlani, Goddard, Hammes-Schiffer, Head-Gordon, Hehre, Hsu, Jagau, Jung, Klamt, Kong, Lambrecht, Liang, Mayhall, McCurdy, Neaton, Ochsenfeld, Parkhill, Peverati, Rassolov, Shao, Slipchenko, Stauch, Steele, Subotnik, Thom, Tkatchenko, Truhlar, Van~Voorhis, Wesolowski, Whaley, Woodcock, Zimmerman, Faraji, Gill, Head-Gordon, Herbert, and Krylov]{epifanovsky2021software}
Epifanovsky,~E. \latin{et~al.}  Software for the frontiers of quantum chemistry: {A}n overview of developments in the {Q-Chem 5} package. \emph{J. Chem. Phys.} \textbf{2021}, \emph{155}, 084801\relax
\mciteBstWouldAddEndPuncttrue
\mciteSetBstMidEndSepPunct{\mcitedefaultmidpunct}
{\mcitedefaultendpunct}{\mcitedefaultseppunct}\relax
\EndOfBibitem
\bibitem[Kong \latin{et~al.}(2009)Kong, Gan, Proynov, Freindorf, and Furlani]{kong2009efficient}
Kong,~J.; Gan,~Z.; Proynov,~E.; Freindorf,~M.; Furlani,~T.~R. Efficient computation of the dispersion interaction with density-functional theory. \emph{Phys. Rev. A} \textbf{2009}, \emph{79}, 042510\relax
\mciteBstWouldAddEndPuncttrue
\mciteSetBstMidEndSepPunct{\mcitedefaultmidpunct}
{\mcitedefaultendpunct}{\mcitedefaultseppunct}\relax
\EndOfBibitem
\bibitem[Neese(2025)]{neese2025software}
Neese,~F. Software update: {T}he {ORCA} program system---version 6.0. \emph{Wiley Interdiscip. Rev.: Comput. Mol. Sci.} \textbf{2025}, \emph{15}, e70019\relax
\mciteBstWouldAddEndPuncttrue
\mciteSetBstMidEndSepPunct{\mcitedefaultmidpunct}
{\mcitedefaultendpunct}{\mcitedefaultseppunct}\relax
\EndOfBibitem
\bibitem[Neese \latin{et~al.}(2009)Neese, Hansen, and Liakos]{neesehansen2009efficient}
Neese,~F.; Hansen,~A.; Liakos,~D.~G. Efficient and accurate approximations to the local coupled cluster singles doubles method using a truncated pair natural orbital basis. \emph{J. Chem. Phys.} \textbf{2009}, \emph{131}, 064103\relax
\mciteBstWouldAddEndPuncttrue
\mciteSetBstMidEndSepPunct{\mcitedefaultmidpunct}
{\mcitedefaultendpunct}{\mcitedefaultseppunct}\relax
\EndOfBibitem
\bibitem[Neese \latin{et~al.}(2009)Neese, Wennmohs, and Hansen]{neesewennmohs2009efficient}
Neese,~F.; Wennmohs,~F.; Hansen,~A. Efficient and accurate local approximations to coupled-electron pair approaches: An attempt to revive the pair natural orbital method. \emph{J. Chem. Phys.} \textbf{2009}, \emph{130}, 114108\relax
\mciteBstWouldAddEndPuncttrue
\mciteSetBstMidEndSepPunct{\mcitedefaultmidpunct}
{\mcitedefaultendpunct}{\mcitedefaultseppunct}\relax
\EndOfBibitem
\bibitem[Guo \latin{et~al.}(2018)Guo, Riplinger, Becker, Liakos, Minenkov, Cavallo, and Neese]{guo2018communication}
Guo,~Y.; Riplinger,~C.; Becker,~U.; Liakos,~D.~G.; Minenkov,~Y.; Cavallo,~L.; Neese,~F. Communication: An improved linear scaling perturbative triples correction for the domain based local pair-natural orbital based singles and doubles coupled cluster method [{DLPNO-CCSD(T)}]. \emph{J. Chem. Phys.} \textbf{2018}, \emph{148}, 011101\relax
\mciteBstWouldAddEndPuncttrue
\mciteSetBstMidEndSepPunct{\mcitedefaultmidpunct}
{\mcitedefaultendpunct}{\mcitedefaultseppunct}\relax
\EndOfBibitem
\bibitem[Altun \latin{et~al.}(2021)Altun, Izs{\'a}k, and Bistoni]{altun2021local}
Altun,~A.; Izs{\'a}k,~R.; Bistoni,~G. Local energy decomposition of coupled-cluster interaction energies: Interpretation, benchmarks, and comparison with symmetry-adapted perturbation theory. \emph{Int. J. Quantum Chem.} \textbf{2021}, \emph{121}, e26339\relax
\mciteBstWouldAddEndPuncttrue
\mciteSetBstMidEndSepPunct{\mcitedefaultmidpunct}
{\mcitedefaultendpunct}{\mcitedefaultseppunct}\relax
\EndOfBibitem
\bibitem[Neese(2003)]{neese2003improvement}
Neese,~F. An improvement of the resolution of the identity approximation for the formation of the {Coulomb} matrix. \emph{J. Comput. Chem.} \textbf{2003}, \emph{24}, 1740--1747\relax
\mciteBstWouldAddEndPuncttrue
\mciteSetBstMidEndSepPunct{\mcitedefaultmidpunct}
{\mcitedefaultendpunct}{\mcitedefaultseppunct}\relax
\EndOfBibitem
\bibitem[Neese \latin{et~al.}(2009)Neese, Wennmohs, Hansen, and Becker]{neesecosx2009efficient}
Neese,~F.; Wennmohs,~F.; Hansen,~A.; Becker,~U. Efficient, approximate and parallel {Hartree--Fock} and hybrid {DFT} calculations. {A} `chain-of-spheres' algorithm for the {Hartree--Fock} exchange. \emph{Chem. Phys.} \textbf{2009}, \emph{356}, 98--109\relax
\mciteBstWouldAddEndPuncttrue
\mciteSetBstMidEndSepPunct{\mcitedefaultmidpunct}
{\mcitedefaultendpunct}{\mcitedefaultseppunct}\relax
\EndOfBibitem
\bibitem[Helmich-Paris \latin{et~al.}(2021)Helmich-Paris, de~Souza, Neese, and Izs{\'a}k]{helmich2021improved}
Helmich-Paris,~B.; de~Souza,~B.; Neese,~F.; Izs{\'a}k,~R. An improved chain of spheres for exchange algorithm. \emph{J. Chem. Phys.} \textbf{2021}, \emph{155}, 104109\relax
\mciteBstWouldAddEndPuncttrue
\mciteSetBstMidEndSepPunct{\mcitedefaultmidpunct}
{\mcitedefaultendpunct}{\mcitedefaultseppunct}\relax
\EndOfBibitem
\bibitem[Riplinger \latin{et~al.}(2013)Riplinger, Sandhoefer, Hansen, and Neese]{riplinger2013natural}
Riplinger,~C.; Sandhoefer,~B.; Hansen,~A.; Neese,~F. Natural triple excitations in local coupled cluster calculations with pair natural orbitals. \emph{J. Chem. Phys.} \textbf{2013}, \emph{139}, 134101\relax
\mciteBstWouldAddEndPuncttrue
\mciteSetBstMidEndSepPunct{\mcitedefaultmidpunct}
{\mcitedefaultendpunct}{\mcitedefaultseppunct}\relax
\EndOfBibitem
\bibitem[Riplinger \latin{et~al.}(2016)Riplinger, Pinski, Becker, Valeev, and Neese]{riplinger2016sparse}
Riplinger,~C.; Pinski,~P.; Becker,~U.; Valeev,~E.~F.; Neese,~F. Sparse maps---a systematic infrastructure for reduced-scaling electronic structure methods. {II}. {Linear} scaling domain based pair natural orbital coupled cluster theory. \emph{J. Chem. Phys.} \textbf{2016}, \emph{144}, 024109\relax
\mciteBstWouldAddEndPuncttrue
\mciteSetBstMidEndSepPunct{\mcitedefaultmidpunct}
{\mcitedefaultendpunct}{\mcitedefaultseppunct}\relax
\EndOfBibitem
\bibitem[Pavo{\v{s}}evi{\'c} \latin{et~al.}(2014)Pavo{\v{s}}evi{\'c}, Neese, and Valeev]{pavovsevic2014geminal}
Pavo{\v{s}}evi{\'c},~F.; Neese,~F.; Valeev,~E.~F. Geminal-spanning orbitals make explicitly correlated reduced-scaling coupled-cluster methods robust, yet simple. \emph{J. Chem. Phys.} \textbf{2014}, \emph{141}, 054106\relax
\mciteBstWouldAddEndPuncttrue
\mciteSetBstMidEndSepPunct{\mcitedefaultmidpunct}
{\mcitedefaultendpunct}{\mcitedefaultseppunct}\relax
\EndOfBibitem
\bibitem[Lu \latin{et~al.}(2019)Lu, Neese, and Bistoni]{lu2019london}
Lu,~Q.; Neese,~F.; Bistoni,~G. {London} dispersion effects in the coordination and activation of alkanes in $\sigma$-complexes: A local energy decomposition study. \emph{Phys. Chem. Chem. Phys.} \textbf{2019}, \emph{21}, 11569--11577\relax
\mciteBstWouldAddEndPuncttrue
\mciteSetBstMidEndSepPunct{\mcitedefaultmidpunct}
{\mcitedefaultendpunct}{\mcitedefaultseppunct}\relax
\EndOfBibitem
\bibitem[{Wolfram Research, Inc.}(2025)]{Mathematica14.2}
{Wolfram Research, Inc.} {Mathematica}, version 14.2. 2025; Commercial computer algebra system\relax
\mciteBstWouldAddEndPuncttrue
\mciteSetBstMidEndSepPunct{\mcitedefaultmidpunct}
{\mcitedefaultendpunct}{\mcitedefaultseppunct}\relax
\EndOfBibitem
\bibitem[Karplus and Kolker(1963)Karplus, and Kolker]{karplus1963variation}
Karplus,~M.; Kolker,~H.~J. A variation-perturbation approach to the interaction of radiation with atoms and molecules. \emph{J. Chem. Phys.} \textbf{1963}, \emph{39}, 1493--1506\relax
\mciteBstWouldAddEndPuncttrue
\mciteSetBstMidEndSepPunct{\mcitedefaultmidpunct}
{\mcitedefaultendpunct}{\mcitedefaultseppunct}\relax
\EndOfBibitem
\bibitem[McWeeny(1967)]{mcweeny1967nature}
McWeeny,~R. The nature of electron correlation in molecules. \emph{Int. J. Quantum Chem.} \textbf{1967}, \emph{1}, 351--359\relax
\mciteBstWouldAddEndPuncttrue
\mciteSetBstMidEndSepPunct{\mcitedefaultmidpunct}
{\mcitedefaultendpunct}{\mcitedefaultseppunct}\relax
\EndOfBibitem
\bibitem[Hirshfeld(1977)]{hirshfeld1977bonded}
Hirshfeld,~F.~L. Bonded-atom fragments for describing molecular charge densities. \emph{Theor. Chim. Acta} \textbf{1977}, \emph{44}, 129--138\relax
\mciteBstWouldAddEndPuncttrue
\mciteSetBstMidEndSepPunct{\mcitedefaultmidpunct}
{\mcitedefaultendpunct}{\mcitedefaultseppunct}\relax
\EndOfBibitem
\bibitem[Johnson(2017)]{johnson2017exchange}
Johnson,~E.~R. In \emph{Non-covalent interactions in quantum chemistry and physics: Theory and applications}; Otero de~la Roza,~A., DiLabio,~G.~A., Eds.; Elsevier, 2017; Chapter 5, pp 169--194\relax
\mciteBstWouldAddEndPuncttrue
\mciteSetBstMidEndSepPunct{\mcitedefaultmidpunct}
{\mcitedefaultendpunct}{\mcitedefaultseppunct}\relax
\EndOfBibitem
\bibitem[Smith \latin{et~al.}(2016)Smith, Burns, Patkowski, and Sherrill]{smith2016revised}
Smith,~D. G.~A.; Burns,~L.~A.; Patkowski,~K.; Sherrill,~C.~D. Revised damping parameters for the {D3} dispersion correction to density functional theory. \emph{J. Phys. Chem. Lett.} \textbf{2016}, \emph{7}, 2197--2203\relax
\mciteBstWouldAddEndPuncttrue
\mciteSetBstMidEndSepPunct{\mcitedefaultmidpunct}
{\mcitedefaultendpunct}{\mcitedefaultseppunct}\relax
\EndOfBibitem
\bibitem[Hohenstein and Sherrill(2010)Hohenstein, and Sherrill]{hohenstein2010density}
Hohenstein,~E.~G.; Sherrill,~C.~D. Density fitting of intramonomer correlation effects in symmetry-adapted perturbation theory. \emph{J. Chem. Phys.} \textbf{2010}, \emph{133}, 014101\relax
\mciteBstWouldAddEndPuncttrue
\mciteSetBstMidEndSepPunct{\mcitedefaultmidpunct}
{\mcitedefaultendpunct}{\mcitedefaultseppunct}\relax
\EndOfBibitem
\bibitem[Hohenstein and Sherrill(2010)Hohenstein, and Sherrill]{hohenstein2010efficient}
Hohenstein,~E.~G.; Sherrill,~C.~D. Efficient evaluation of triple excitations in symmetry-adapted perturbation theory via second-order {M{\o}ller--Plesset} perturbation theory natural orbitals. \emph{J. Chem. Phys.} \textbf{2010}, \emph{133}, 104107\relax
\mciteBstWouldAddEndPuncttrue
\mciteSetBstMidEndSepPunct{\mcitedefaultmidpunct}
{\mcitedefaultendpunct}{\mcitedefaultseppunct}\relax
\EndOfBibitem
\bibitem[Mohebifar \latin{et~al.}(2017)Mohebifar, Johnson, and Rowley]{mohebifar2017evaluating}
Mohebifar,~M.; Johnson,~E.~R.; Rowley,~C.~N. Evaluating force-field {London} dispersion coefficients using the exchange-hole dipole moment model. \emph{J. Chem. Theory Comput.} \textbf{2017}, \emph{13}, 6146--6157\relax
\mciteBstWouldAddEndPuncttrue
\mciteSetBstMidEndSepPunct{\mcitedefaultmidpunct}
{\mcitedefaultendpunct}{\mcitedefaultseppunct}\relax
\EndOfBibitem
\bibitem[Zhu and Paesani(2025)Zhu, and Paesani]{zhu2025permutationally}
Zhu,~X.; Paesani,~F. Permutationally invariant {Fourier} series for accurate and robust data-driven many-body potentials. \emph{J. Chem. Theory Comput.} \textbf{2025}, \emph{21}, 6950--6963\relax
\mciteBstWouldAddEndPuncttrue
\mciteSetBstMidEndSepPunct{\mcitedefaultmidpunct}
{\mcitedefaultendpunct}{\mcitedefaultseppunct}\relax
\EndOfBibitem
\bibitem[Koide \latin{et~al.}(1981)Koide, Meath, and Allnatt]{koide1981second}
Koide,~A.; Meath,~W.~J.; Allnatt,~A.~R. Second order charge overlap effects and damping functions for isotropic atomic and molecular interactions. \emph{Chem. Phys.} \textbf{1981}, \emph{58}, 105--119\relax
\mciteBstWouldAddEndPuncttrue
\mciteSetBstMidEndSepPunct{\mcitedefaultmidpunct}
{\mcitedefaultendpunct}{\mcitedefaultseppunct}\relax
\EndOfBibitem
\bibitem[Klime{\v{s}} and Michaelides(2012)Klime{\v{s}}, and Michaelides]{klimevs2012perspective}
Klime{\v{s}},~J.; Michaelides,~A. Perspective: Advances and challenges in treating van der {Waals} dispersion forces in density functional theory. \emph{J. Chem. Phys.} \textbf{2012}, \emph{137}, 120901\relax
\mciteBstWouldAddEndPuncttrue
\mciteSetBstMidEndSepPunct{\mcitedefaultmidpunct}
{\mcitedefaultendpunct}{\mcitedefaultseppunct}\relax
\EndOfBibitem
\bibitem[Grimme \latin{et~al.}(2010)Grimme, Antony, Ehrlich, and Krieg]{grimme2010consistent}
Grimme,~S.; Antony,~J.; Ehrlich,~S.; Krieg,~H. A consistent and accurate ab initio parametrization of density functional dispersion correction ({DFT-D}) for the 94 elements {H}-{Pu}. \emph{J. Chem. Phys.} \textbf{2010}, \emph{132}, 154104\relax
\mciteBstWouldAddEndPuncttrue
\mciteSetBstMidEndSepPunct{\mcitedefaultmidpunct}
{\mcitedefaultendpunct}{\mcitedefaultseppunct}\relax
\EndOfBibitem
\bibitem[Becke and Roussel(1989)Becke, and Roussel]{becke1989exchange}
Becke,~A.~D.; Roussel,~M.~R. Exchange holes in inhomogeneous systems: A coordinate-space model. \emph{Phys. Rev. A} \textbf{1989}, \emph{39}, 3761--3767\relax
\mciteBstWouldAddEndPuncttrue
\mciteSetBstMidEndSepPunct{\mcitedefaultmidpunct}
{\mcitedefaultendpunct}{\mcitedefaultseppunct}\relax
\EndOfBibitem
\bibitem[Bryenton and Johnson(2025)Bryenton, and Johnson]{bryenton2025exchange}
Bryenton,~K.~R.; Johnson,~E.~R. The exchange-correlation dipole moment dispersion method. 2025; \url{https://arxiv.org/abs/2506.02352}, Preprint\relax
\mciteBstWouldAddEndPuncttrue
\mciteSetBstMidEndSepPunct{\mcitedefaultmidpunct}
{\mcitedefaultendpunct}{\mcitedefaultseppunct}\relax
\EndOfBibitem
\bibitem[Rehman \latin{et~al.}(2026)Rehman, Shahbaz, and Szalewicz]{rehman2026dispersion}
Rehman,~A.~U.; Shahbaz,~M.; Szalewicz,~K. Dispersion from polarizabilities of atoms in molecule: {DPAIM}. \emph{J. Chem. Theory Comput.} \textbf{2026}, \emph{22}, 8368--8389\relax
\mciteBstWouldAddEndPuncttrue
\mciteSetBstMidEndSepPunct{\mcitedefaultmidpunct}
{\mcitedefaultendpunct}{\mcitedefaultseppunct}\relax
\EndOfBibitem
\end{mcitethebibliography}


\providecommand{\latin}[1]{#1}
\makeatletter
\providecommand{\doi}
  {\begingroup\let\do\@makeother\dospecials
  \catcode`\{=1 \catcode`\}=2 \doi@aux}
\providecommand{\doi@aux}[1]{\endgroup\texttt{#1}}
\makeatother
\providecommand*\mcitethebibliography{\thebibliography}
\csname @ifundefined\endcsname{endmcitethebibliography}  {\let\endmcitethebibliography\endthebibliography}{}
\begin{mcitethebibliography}{11}
\providecommand*\natexlab[1]{#1}
\providecommand*\mciteSetBstSublistMode[1]{}
\providecommand*\mciteSetBstMaxWidthForm[2]{}
\providecommand*\mciteBstWouldAddEndPuncttrue
  {\def\EndOfBibitem{\unskip.}}
\providecommand*\mciteBstWouldAddEndPunctfalse
  {\let\EndOfBibitem\relax}
\providecommand*\mciteSetBstMidEndSepPunct[3]{}
\providecommand*\mciteSetBstSublistLabelBeginEnd[3]{}
\providecommand*\EndOfBibitem{}
\mciteSetBstSublistMode{f}
\mciteSetBstMaxWidthForm{subitem}{(\alph{mcitesubitemcount})}
\mciteSetBstSublistLabelBeginEnd
  {\mcitemaxwidthsubitemform\space}
  {\relax}
  {\relax}

\bibitem[Koide(1976)]{koide1976new}
Koide,~A. A new expansion for dispersion forces and its application. \emph{J. Phys. B: At. Mol. Phys.} \textbf{1976}, \emph{9}, 3173--3183\relax
\mciteBstWouldAddEndPuncttrue
\mciteSetBstMidEndSepPunct{\mcitedefaultmidpunct}
{\mcitedefaultendpunct}{\mcitedefaultseppunct}\relax
\EndOfBibitem
\bibitem[Koide \latin{et~al.}(1981)Koide, Meath, and Allnatt]{koide1981second}
Koide,~A.; Meath,~W.~J.; Allnatt,~A. Second order charge overlap effects and damping functions for isotropic atomic and molecular interactions. \emph{Chem. Phys.} \textbf{1981}, \emph{58}, 105--119\relax
\mciteBstWouldAddEndPuncttrue
\mciteSetBstMidEndSepPunct{\mcitedefaultmidpunct}
{\mcitedefaultendpunct}{\mcitedefaultseppunct}\relax
\EndOfBibitem
\bibitem[Grimme \latin{et~al.}(2016)Grimme, Hansen, Brandenburg, and Bannwarth]{grimme2016dispersion}
Grimme,~S.; Hansen,~A.; Brandenburg,~J.~G.; Bannwarth,~C. Dispersion-corrected mean-field electronic structure methods. \emph{Chem. Rev.} \textbf{2016}, \emph{116}, 5105--5154\relax
\mciteBstWouldAddEndPuncttrue
\mciteSetBstMidEndSepPunct{\mcitedefaultmidpunct}
{\mcitedefaultendpunct}{\mcitedefaultseppunct}\relax
\EndOfBibitem
\bibitem[Schneider \latin{et~al.}(2016)Schneider, Bistoni, Sparta, Saitow, Riplinger, Auer, and Neese]{schneider2016decomposition}
Schneider,~W.~B.; Bistoni,~G.; Sparta,~M.; Saitow,~M.; Riplinger,~C.; Auer,~A.~A.; Neese,~F. Decomposition of intermolecular interaction energies within the local pair natural orbital coupled cluster framework. \emph{J. Chem. Theory Comput.} \textbf{2016}, \emph{12}, 4778--4792\relax
\mciteBstWouldAddEndPuncttrue
\mciteSetBstMidEndSepPunct{\mcitedefaultmidpunct}
{\mcitedefaultendpunct}{\mcitedefaultseppunct}\relax
\EndOfBibitem
\bibitem[Altun \latin{et~al.}(2021)Altun, Izs{\'a}k, and Bistoni]{altun2021local}
Altun,~A.; Izs{\'a}k,~R.; Bistoni,~G. Local energy decomposition of coupled-cluster interaction energies: interpretation, benchmarks, and comparison with symmetry-adapted perturbation theory. \emph{Int. J. Quant. Chem.} \textbf{2021}, \emph{121}, e26339\relax
\mciteBstWouldAddEndPuncttrue
\mciteSetBstMidEndSepPunct{\mcitedefaultmidpunct}
{\mcitedefaultendpunct}{\mcitedefaultseppunct}\relax
\EndOfBibitem
\bibitem[orc()]{orca61manualLED}
{ORCA} 6.1 Manual: Section 5.36, Local Energy Decomposition. \url{https://www.faccts.de/docs/orca/6.1/manual/contents/spectroscopyproperties/led.html}, Accessed November 9, 2026\relax
\mciteBstWouldAddEndPuncttrue
\mciteSetBstMidEndSepPunct{\mcitedefaultmidpunct}
{\mcitedefaultendpunct}{\mcitedefaultseppunct}\relax
\EndOfBibitem
\bibitem[Lu \latin{et~al.}(2019)Lu, Neese, and Bistoni]{lu2019london}
Lu,~Q.; Neese,~F.; Bistoni,~G. London dispersion effects in the coordination and activation of alkanes in $\sigma$-complexes: {A} local energy decomposition study. \emph{Phys. Chem. Chem. Phys.} \textbf{2019}, \emph{21}, 11569--11577\relax
\mciteBstWouldAddEndPuncttrue
\mciteSetBstMidEndSepPunct{\mcitedefaultmidpunct}
{\mcitedefaultendpunct}{\mcitedefaultseppunct}\relax
\EndOfBibitem
\bibitem[Dalgarno and Davison(1966)Dalgarno, and Davison]{dalgarno1966calculation}
Dalgarno,~A.; Davison,~W. \emph{Adv. At. Mol. Phys.}; Elsevier, 1966; Vol.~2; pp 1--32\relax
\mciteBstWouldAddEndPuncttrue
\mciteSetBstMidEndSepPunct{\mcitedefaultmidpunct}
{\mcitedefaultendpunct}{\mcitedefaultseppunct}\relax
\EndOfBibitem
\bibitem[Tang and Toennies(1984)Tang, and Toennies]{tang1984improved}
Tang,~K.-T.; Toennies,~J.~P. An improved simple model for the van der {W}aals potential based on universal damping functions for the dispersion coefficients. \emph{J. Chem. Phys.} \textbf{1984}, \emph{80}, 3726--3741\relax
\mciteBstWouldAddEndPuncttrue
\mciteSetBstMidEndSepPunct{\mcitedefaultmidpunct}
{\mcitedefaultendpunct}{\mcitedefaultseppunct}\relax
\EndOfBibitem
\bibitem[Tang and Toennies(2003)Tang, and Toennies]{tang2003van}
Tang,~K.~T.; Toennies,~J.~P. The van der {W}aals potentials between all the rare gas atoms from {He} to {Rn}. \emph{J. Chem. Phys.} \textbf{2003}, \emph{118}, 4976\relax
\mciteBstWouldAddEndPuncttrue
\mciteSetBstMidEndSepPunct{\mcitedefaultmidpunct}
{\mcitedefaultendpunct}{\mcitedefaultseppunct}\relax
\EndOfBibitem
\bibitem[Smith \latin{et~al.}(2016)Smith, Burns, Patkowski, and Sherrill]{smith2016revised}
Smith,~D.~G.; Burns,~L.~A.; Patkowski,~K.; Sherrill,~C.~D. Revised damping parameters for the {D3} dispersion correction to density functional theory. \emph{J. Phys. Chem. Lett.} \textbf{2016}, \emph{7}, 2197--2203\relax
\mciteBstWouldAddEndPuncttrue
\mciteSetBstMidEndSepPunct{\mcitedefaultmidpunct}
{\mcitedefaultendpunct}{\mcitedefaultseppunct}\relax
\EndOfBibitem
\end{mcitethebibliography}
